\documentclass[
    reprint,
    amsmath,
    amssymb,
    aps,
    prx
]{revtex4-2}

\usepackage{graphicx}
\usepackage{xcolor}
\usepackage{bm}

\usepackage[
    colorlinks=true,
    citecolor=blue,
    urlcolor=blue,
    linkcolor=blue
]{hyperref}

\makeatletter
\newcommand{\tochidemain}{\let\sv@sec\l@section\let\sv@sub\l@subsection\let\sv@ssub\l@subsubsection
  \let\l@section\@gobbletwo\let\l@subsection\@gobbletwo\let\l@subsubsection\@gobbletwo}
\newcommand{\tocshowsm}{\let\l@section\sv@sec\let\l@subsection\sv@sub\let\l@subsubsection\sv@ssub}
\makeatother

\begin{document}
\title{Universality and Equivalence Classes in Machine Learning Dynamics}
\author{Chan Li}
\affiliation{Department of Physics, University of California San Diego, 9500 Gilman Drive, La Jolla, California 92093, USA}
\author{Nigel Goldenfeld}
\email{nigelg@ucsd.edu}
\affiliation{Department of Physics, University of California San Diego, 9500 Gilman Drive, La Jolla, California 92093, USA}
\affiliation{Hal\i c\i o\u{g}lu Data Science Institute, University of California San Diego, 9500 Gilman Drive, La Jolla, California 92093, USA}
\begin{abstract}

The law of corresponding states and critical universality represent two distinct organizing principles in statistical physics, yet their manifestations and interplay in learning dynamics remain largely unexplored. By analyzing the effective dynamical partition function of nonlinear random feature models, we establish a dynamical law of corresponding states, where microscopically distinct learning systems with the same dimensionless control parameters follow identical reduced dynamical trajectories, thus elucidating the dynamical origin of the Gaussian equivalence theorem. Whereas corresponding-state equivalence reflects an exact equivalence of the full reduced dynamics, critical universality emerges from the asymptotic irrelevance of microscopic differences to the leading singular behavior near a critical point. Using a renormalization-group-style analysis, we demonstrate this distinction near the double-descent transition, where random feature models and isotropic linear regression belong to the same critical universality class despite their distinct corresponding-state dynamics, as evidenced by identical critical exponents, a scaling function, and a universal amplitude ratio for the generalization error. Our results reveal a hierarchy of universality in learning dynamics, providing a framework for understanding how microscopic complexity gives rise to universal macroscopic behavior.
\end{abstract}

\maketitle
\addtocontents{toc}{\string\tochidemain}

\section{Introduction}
The laws of corresponding states provide a classic example of how scaling
principles organize collective behavior in statistical physics. In the van der
Waals theory of fluids, different substances can be described by the same
reduced equation of state once pressure, volume, and temperature are measured in
units of their critical values~\cite{vanderwaals1873,guggenheim1945}. The
material-dependent parameters are thereby absorbed into natural scales, leaving
a dimensionless description that is common across fluids. This idea is important
not merely because it relates the thermodynamics of different substances, but
because it reveals a broader principle: macroscopic behavior is often controlled
by the reduced variables that remain meaningful after rescaling, rather than by
the microscopic parameters themselves. This perspective provides a natural connection to the broader ideas of universality and renormalization in statistical physics~\cite{stanley1971,wilson1975,goldenfeld2018lectures}.

The equivalence underlying the laws of corresponding states is distinct from universality at a critical point. Fluids near their liquid--vapor critical points share the same critical exponents and, up to nonuniversal metric factors, the same scaling functions not only with one another but also with physically distinct systems, such as binary liquid mixtures and uniaxial magnets, all belonging to the three-dimensional Ising universality class~\cite{stanley1971,wilson1975,goldenfeld2018lectures}. In the language of the renormalization group, this universality arises because differences in microscopic details become irrelevant to the leading singular behavior, which is governed by a common fixed point. Thus, whereas the laws of corresponding states relate systems through a common reduced description, critical universality can emerge even when no such correspondence exists away from criticality.

While the distinction between corresponding states and critical universality is well established in statistical physics, how these concepts apply to learning systems remains less understood. A striking example of macroscopic equivalence in machine learning is the Gaussian equivalence theorem for random feature models (RFMs). Introduced as scalable approximations to kernel methods~\cite{rahimi2007random}, RFMs are two-layer networks whose first-layer weights are fixed at random values, and serve as models of neural networks in the lazy or kernel regime~\cite{jacot2018neural,chizat2019lazy,bordelon2024dynamical}. The theorem shows that nonlinear random features can be replaced by appropriately constructed Gaussian covariates while preserving asymptotic training and generalization errors~\cite{mei2022generalization,hu2023universality,goldt2022gaussian}. This equivalence illustrates that certain macroscopic properties of learning systems can be insensitive to differences in their microscopic structure. Recent advances in the analytical description of high-dimensional learning dynamics, including dynamical mean-field and self-consistent field theories~\cite{advani2020high,bodin2021model,goldt2020modeling,mignacco2020dynamical,bordelon2022self,li2026broken}, now make it possible to study such equivalences from a dynamical perspective. For nonlinear RFMs, gradient flow has been solved by assuming Gaussian equivalence~\cite{bodin2021model}. Dynamical mean-field theory has been applied to linear random projections of Gaussian features~\cite{bordelon2024dynamical}. These studies compute the learning curves of a given model, but they do not ask which combinations of microscopic parameters render distinct models dynamically identical.

Machine learning systems also exhibit singular behavior reminiscent of critical phenomena in statistical physics. A prominent example is the double-descent phenomenon, in which the generalization error peaks at the interpolation threshold, marking the onset of exact fitting of the training data. In the absence of regularization, this peak can become a true divergence~\cite{Belkin_2019,advani2020high,spigler2019jamming}. The static double-descent asymptotics of random features are well characterized~\cite{mei2022generalization,hastie2022surprises,adlam2020neural,rocks2022memorizing}. Early work on linear perceptrons showed that, near this threshold, learning slows down and the generalization error diverges~\cite{lecun1991eigenvalues,krogh1992generalization}. In a recent Letter, we analyzed the learning dynamics of the isotropic linear regression model (ILRM) near this threshold~\cite{li2026broken}. These results characterize the singularity model by model.

Three questions remain open. First, can a law of corresponding states be formulated for learning dynamics? That is, which combinations of microscopic parameters make distinct models follow the same reduced trajectory throughout training, not merely reach the same asymptotic errors? Second, is there critical universality at the interpolation threshold? From a dynamical perspective, such universality would manifest itself not only in common critical exponents but also in common scaling functions describing the development of the singularity during learning. Third, can such universality connect models that do not share a reduced description away from the threshold, as it connects fluids and uniaxial magnets? Random feature models provide a natural setting in which to address these questions, combining a nontrivial microscopic structure with analytically tractable learning dynamics. Their many microscopic parameters, such as width, sample size, activation function, and label noise, make the search for reduced variables nontrivial. Gaussian equivalence in the equilibrium case and double descent are already established for them, so a dynamical theory can be checked against known results. Their nonlinear features also set them apart from linear models such as the ILRM. A comparison of the two is therefore a nontrivial test of critical universality.

\begin{figure*}[t]
\centering
\includegraphics[width=0.68\textwidth]{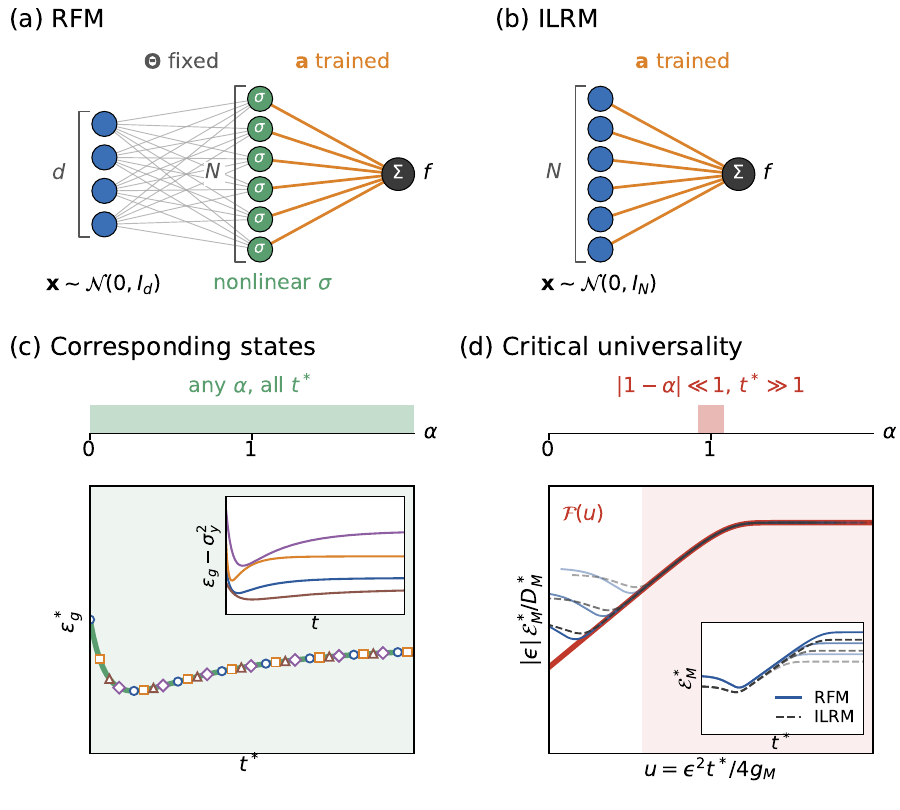}
\caption{Two learning models and two levels of equivalence.
(a) Random feature model (RFM): Gaussian inputs $\mathbf x\sim\mathcal N(0,I_d)$ pass through fixed random directions $\boldsymbol\Theta$ and a nonlinear activation $\sigma$ to $N$ features; the output $f$ is a weighted sum of the features, and only the readout weights $\mathbf a$ are trained.
(b) Isotropic linear regression model (ILRM)~\cite{li2026broken}: the output is a weighted sum of isotropic Gaussian inputs $\mathbf x\sim\mathcal N(0,I_N)$.
(c) Corresponding-state equivalence (schematic, not real data). Inset: raw learning curves of microscopically distinct models with the same reduced parameters. Main panel: in reduced units, all follow one trajectory. The equivalence is exact for any $\alpha$ (top bar) and at all times (shaded) (Sec.~\ref{sec:corresponding_states}).
(d) Critical universality (schematic, not real data). Inset: reduced errors of the RFM and the ILRM, which belong to different corresponding-state classes, for decreasing $|\epsilon|=|1-\alpha|$ (darker). Main panel: after absorbing the nonuniversal factors $g_M$ and $D_M^*$, both collapse onto the scaling function $\mathcal F(u)$ [Eq.~\eqref{eq:critical_similarity_function_main}]. The equivalence holds only near the interpolation threshold, $|1-\alpha|\ll1$, and at long times (top bar), in the scaling regime (shaded), with model-dependent corrections at short times (Sec.~\ref{sec:critical_universality}). The schematic was drawn with plotting code written with the assistance of Claude (see AI Use Disclosure).}
\label{fig:schematic}
\end{figure*}

In this work, we study teacher--student regression with a nonlinear random feature model (RFM) [Fig.~\ref{fig:schematic}(a)] trained by stochastic gradient descent on a fixed dataset, in the high-dimensional limit where the number of features, training samples, and input dimensions grow proportionally. We compare its behavior with that of the isotropic linear regression model (ILRM) [Fig.~\ref{fig:schematic}(b)]. We answer all three questions in this setting. Starting from the dynamical partition function~\cite{martin1973statistical,janssen1976lagrangean}, we derive a closed dynamical mean-field theory (DMFT) that self-consistently determines the response functions, correlations, teacher alignment, and training and generalization errors. Unlike earlier dynamical studies, which either assume Gaussian equivalence~\cite{bodin2021model} or use linear random features~\cite{bordelon2024dynamical}, we treat the nonlinear features directly. Our goal also differs. Rather than computing the learning curves of a given model, we use the DMFT to find when distinct models share the same reduced dynamics. We first show that Gaussian equivalence need not be assumed. At the level of the dynamical partition function, it emerges as an equivalence of the underlying learning dynamics, extending across the entire multi-pass training trajectory rather than being restricted to asymptotic errors. More generally, the partition function reveals the natural scales of time, correlation, and error. In these units, the microscopic parameters enter only through a small set of dimensionless combinations, yielding a reduced set of corresponding-state equations. Consequently, models with different widths, sample sizes, activation functions, label noise, sampling rates, and regularization strengths follow identical reduced learning trajectories whenever these combinations coincide [Fig.~\ref{fig:schematic}(c)]. This answers the first question. A particularly instructive consequence of these equations is that, in the limit where the number of random features is small compared with the input dimension, the random feature model approaches the corresponding-state class of the ILRM, as the teacher signal becomes indistinguishable from noise.

Away from this limit, RFMs and the ILRM belong to different corresponding-state classes, and their full learning trajectories cannot be mapped onto one another by rescaling. Near the interpolation threshold, however, we show that their distinct dynamical equations reduce to the same critical scaling equation. In the language of the renormalization group, the distance from the interpolation threshold and the regularization strength act as relevant perturbations controlling the crossover, while model-dependent terms become irrelevant in the critical scaling limit. The microscopic differences survive only in nonuniversal amplitudes and characteristic time scales, leaving the same critical exponents, a common time-dependent scaling function, and a universal amplitude ratio across the transition. Thus, much like fluids and uniaxial magnets in statistical physics, machine learning systems that belong to different corresponding-state classes can nevertheless belong to the same critical universality class [Fig.~\ref{fig:schematic}(d)]. This answers the second and third questions.

The way we use renormalization group (RG) reasoning in this paper deserves some comment.  All of our calculations are performed using dynamical mean-field theory, which is exact in the asymptotic limits explained in the calculations below.  In essence, DMFT ends up deriving coupled differential equations for certain time-dependent correlation and response functions.  These involve a small parameter $\epsilon$, which characterizes how far away the machine learning model is from its interpolation threshold.  Near the interpolation threshold, the generalization error during training can be expressed as a function of time $t$ and $\epsilon$, as well as other variables such as regularization, and takes the form of a generalized homogeneity relation, which leads to a self-similar form in $t$, $\epsilon$ and other variables.  As is well-known in the theory of renormalization group (see Ref.~\cite{goldenfeld2018lectures}, Chapter 10, especially Sec. 10.6.1), similarity solutions of differential equations are the fixed points of RG transformations, mappings that involve a finite forward evolution in time, which, when repeated an infinite number of times, converge to a fixed point. Structural perturbations to the {\it form} of the governing differential equation itself may lead to time-dependent corrections to the approach to the fixed point.  If their magnitude relative to the similarity solution grows in time, and eventually dominates the similarity solution, they are known as relevant operators.  Relevant operators thus control the long time asymptotics, and may have a qualitative effect on the behavior.  In fact,  relevant operators may cause the singularity characteristic of the interpolation threshold to vanish altogether --- and below we identify regularization as being in this category. On the other hand, if the magnitude of the structural perturbation relative to the similarity solution/RG fixed point vanishes in time, it is  known as an irrelevant operator.   Surprisingly, we found that terms expressing the nonlinearity of certain machine learning models can be irrelevant at the fixed point governing the interpolation threshold of a simple linear regression model. This means that the linear and nonlinear machine learning models behave identically, asymptotically close to the interpolation threshold.

Our results thus reveal two distinct levels of organization in learning dynamics, which differ in both scope and mechanism. Corresponding-state equivalence is exact and global: it holds along the entire learning trajectory, but only between models whose reduced dynamical equations coincide, and Gaussian equivalence is one instance of it. Critical universality is asymptotic and local: it holds only near the interpolation threshold, but requires only that the differences between the reduced equations be irrelevant to the leading singular behavior. Its classes are therefore coarser, each containing distinct corresponding-state classes. To our knowledge, this is the first demonstration of critical universality between machine learning models that are not equivalent away from criticality. These results suggest a broader physical picture of learning, in which microscopically distinct models can be understood through common effective dynamical theories whose domains of validity are determined by scaling and criticality.

The paper is organized as follows. Section~\ref{sec:model} introduces the teacher--student setting and the random feature model. Section~\ref{sec:effective_theory} derives the DMFT from the dynamical partition function and obtains the self-consistency equations for the response functions, correlations, teacher alignment, and errors. Section~\ref{sec:gaussian_equivalence} shows that Gaussian equivalence holds at the level of the learning dynamics. Section~\ref{sec:corresponding_states} identifies the natural scales of the dynamics, derives the reduced corresponding-state equations, and shows how the ILRM emerges in the small-$\psi_1$ limit. Section~\ref{sec:critical_universality} analyzes the critical dynamics near the interpolation threshold in the spirit of the renormalization group. It identifies the relevant perturbations, namely the distance from the interpolation threshold and the regularization strength, and shows that the remaining model-dependent terms are irrelevant. It then derives the common critical exponents, scaling function, and amplitude ratio, and tests these predictions numerically. Section~\ref{sec:discussion} discusses the implications of these results.

\section{Model}
\label{sec:model}

Motivated by the role of random feature models as analytically tractable
surrogates of neural networks in the lazy or kernel regime~\cite{rahimi2007random,jacot2018neural,chizat2019lazy,bordelon2024dynamical}, we study a teacher--student regression problem in high dimensions. We first specify the data distribution and the teacher that generates the labels, and then introduce the nonlinear random feature model used as the student. This model retains the nonlinear random representation of neural networks while removing the additional complexity of feature learning. As a result, its high-dimensional training dynamics can be reduced to a closed set of macroscopic observables.

The input vectors are sampled independently from the standard Gaussian distribution,
\begin{equation}
\mathbf x^\mu \sim \mathcal{N}(0,I_d),
\qquad
\mu=1,\ldots,n .
\end{equation}
For each input $\mathbf x^\mu$, the label consists of a deterministic target value and an independent noise term,
\begin{equation}
y^\mu
=
f^{\mathrm{tar}}(\mathbf x^\mu)
+
\zeta^\mu,
\qquad
\mathbb E[\zeta^\mu]=0,
\qquad
\mathbb E[(\zeta^\mu)^2]=\tau^2 .
\label{eq:observed_labels}
\end{equation}
The target function is decomposed into a linear signal and a nonlinear residual component,
\begin{equation}
f^{\mathrm{tar}}(\mathbf x)
=
\frac{1}{\sqrt d}
\langle\boldsymbol\beta_\star,\mathbf x\rangle
+
f^{\mathrm{NL}}(\mathbf x).
\label{eq:teacher_function}
\end{equation}
The first term defines the linear teacher signal, whose strength $F_1^2$ is defined by
\begin{equation}
\frac{1}{d}\|\boldsymbol\beta_\star\|^2\to F_1^2.
\label{eq:linear_signal_strength}
\end{equation}
The remaining term $f^{\mathrm{NL}}(\mathbf x)$ is the nonlinear
component of the target function. It is centered and orthogonal to
all linear observables, with nonlinear signal strength $F_\star^2$,
\begin{equation}
\mathbb E_{\mathbf x}
\left[f^{\mathrm{NL}}(\mathbf x)^2\right]
\to F_\star^2.
\end{equation}
We take the nonlinear residual to be isotropic, i.e., its covariance
$\mathbb E[f^{\mathrm{NL}}(\mathbf x)f^{\mathrm{NL}}(\mathbf x')]$ depends only on the
overlap $\langle\mathbf x,\mathbf x'\rangle/d$. We further assume that, in the
high-dimensional limit, the model outputs and labels on the training samples
(the local fields introduced in Sec.~\ref{sec:effective_theory}) are jointly
Gaussian; details are given in the Supplemental Material~\cite{SM}, Sec.~S2.A.1. Together with the label-noise variance
$\tau^2$, the nonlinear residual acts as an effective noise source
for the linear signal. The total label variance in the
high-dimensional limit is
\begin{equation}
\sigma_y^2=F_1^2+F_\star^2+\tau^2.
\end{equation}

We now introduce the student model used to learn this teacher. The student is a random feature model with output
\begin{equation}
f(\mathbf{x},t)
=
\frac{1}{\sqrt N}
\sum_{k=1}^{N}a_k(t)\phi_k(\mathbf{x}),
\end{equation}
where
\begin{equation}
\phi_k(\mathbf{x})
=
\sigma\left(
\frac{\langle\boldsymbol{\theta}_k,\mathbf{x}\rangle}{\sqrt d}
\right)
\end{equation}
defines the $k$th random feature, with $\sigma(\cdot)$
denoting the nonlinear activation function. The random-feature
directions $\{\boldsymbol{\theta}_k\}_{k=1}^{N}$ are drawn
independently from $\mathcal{N}(0,I_d)$ and held fixed
throughout training, so that only the readout weights
$a_k(t)$ evolve during learning. The matrix $\boldsymbol\Theta\in\mathbb R^{N\times d}$
has rows $\boldsymbol\theta_k^\top$. The model thus learns a time-dependent linear combination of fixed nonlinear random features. This structure preserves nontrivial feature correlations induced by the nonlinear activation, while the quenched random features make the high-dimensional dynamics amenable to a closed mean-field description.
We work in the proportional
high-dimensional limit $N,n,d\to\infty$, with
\begin{equation}
\psi_1=\frac{N}{d},\qquad
\psi_2=\frac{n}{d},\qquad
\alpha=\frac{\psi_1}{\psi_2}=\frac{N}{n}
\end{equation}
held fixed. We characterize the activation function by its Gaussian components.
For simplicity we take centered activations, $\mathbb E[\sigma(z)]=0$ for
$z\sim\mathcal N(0,1)$, and define
\begin{equation}
\mu_1=\mathbb E[z\sigma(z)],
\qquad
\mu_\star^2
=
\mathbb E[\sigma(z)^2]
-
\mu_1^2,
\end{equation}
together with the activation variance
\begin{equation}
\kappa=\mu_1^2+\mu_\star^2.
\end{equation}
Thus
$\mu_1$ measures the linear component of the activation, while
$\mu_\star^2$ measures the variance of the nonlinear component orthogonal to
the linear Gaussian mode. Here $\mu_1$ is the first Hermite coefficient of the activation under a Gaussian input, and $\mu_\star^2$ is the total weight of all higher Hermite components; this is the natural parametrization entering Gaussian equivalence results for random features~\cite{hu2023universality,goldt2022gaussian}.

The readout weights are trained by stochastic gradient descent
(SGD) with an $\ell_2$ penalty of strength $\lambda$.
To describe stochastic sampling, we introduce binary variables
$\gamma^\mu(t)\in\{0,1\}$ indicating whether training example
$\mu$ is selected at time $t$. The sampling process is
independent of the training data, with mean sampling rate
$\mathbb E[\gamma^\mu(t)]=\gamma$.
The loss associated with each SGD step is
\begin{equation}
\mathcal L_t(a)
=
\frac{1}{2}
\sum_{\mu=1}^{n}
\gamma^\mu(t)
\left[
f(\mathbf x^\mu,t)-y^\mu
\right]^2
+
\frac{\lambda}{2}
\sum_{k=1}^{N} a_k(t)^2 .
\label{eq:empirical_loss}
\end{equation}
The readout weights are updated according to
\begin{equation}
a_k(t+\eta)
=
a_k(t)
-
\eta\frac{\partial\mathcal L_t(a)}{\partial a_k(t)},
\label{eq:sgd_update}
\end{equation}
where $\eta$ is the learning rate and $t=\ell\eta$ denotes
the elapsed training time after $\ell$ updates.
Full-batch gradient descent is recovered when
$\gamma^\mu(t)=1$ for all $\mu$ and $t$.

For small $\eta$, we approximate the discrete updates by
a continuous-time dynamics, retaining the stochastic sampling
process on the time scale of individual SGD steps
\begin{equation}
\frac{d a_k(t)}{dt}
=
\frac{1}{\sqrt N}
\sum_{\mu=1}^{n}
\gamma^\mu(t)
\left[
y^\mu-f(\mathbf x^\mu,t)
\right]
\phi_k(\mathbf x^\mu)
-
\lambda a_k(t).
\label{eq:continuous_weight_dynamics}
\end{equation}
The sampling variables are renewed on the time scale $\eta$,
so that their fluctuations average out in the limit
$\eta\to0$ at fixed $\gamma$.

For the DMFT equations below, we take, for simplicity, centered initial
readout weights $a_k(0)$, independent of the training data and the
random-feature directions, with a finite second moment $\mathbb E[a_k(0)^2]$
[denoted $C(0,0)$ in Sec.~\ref{sec:effective_theory}].
Our setup follows the proportional-limit random feature models
studied in Refs.~\cite{mei2022generalization,hu2023universality},
but our focus is on the full training dynamics rather than
the asymptotic estimator.
\section{Effective Dynamical Theory}
\label{sec:effective_theory}
\subsection{DMFT Formulation and the Effective Dynamics}

We now derive an effective dynamical description of the training process. 
The microscopic dynamics in Eq.~\eqref{eq:continuous_weight_dynamics} depend on the entire realization of the training set, the random features, and the stochastic sampling process. The goal of the dynamical mean-field theory is to replace this high-dimensional random dynamics by a deterministic effective theory for a small set of macroscopic observables~\cite{mignacco2020dynamical,bordelon2024dynamical}.

To construct such an effective theory, we use the
Martin--Siggia--Rose dynamical functional
formalism~\cite{martin1973statistical,janssen1976lagrangean},
which provides a path-integral representation of the
microscopic learning dynamics.
For a given realization of the disorder and stochastic
sampling history, the evolution of the readout weights
is determined by Eq.~\eqref{eq:continuous_weight_dynamics},
together with the initial conditions.
Rather than solving the microscopic equations of motion
directly, we integrate over all possible weight
trajectories and impose the equations of motion through
functional Dirac delta constraints,
\begin{equation}
\prod_{k,t}
\delta\left(
\partial_t a_k(t)
+
\frac{\partial \mathcal L_t(a)}{\partial a_k(t)}
\right).
\label{eq:dynamical_constraint}
\end{equation}
Using the Fourier representation of the delta functions,
we introduce an auxiliary response field $\hat a_k(t)$
conjugate to each dynamical constraint.
The constrained trajectory integral can then be written
as a dynamical partition function,
\begin{equation}
Z_{\mathrm{dyn}}
=
\int
\mathcal D\mathbf a\,
\mathcal D\hat{\mathbf a}\,
e^{S_{\mathrm{dyn}}},
\label{eq:dyn_partition_function}
\end{equation}
with the dynamical action
\begin{equation}
\begin{aligned}
S_{\mathrm{dyn}}
&=
-i\sum_{k=1}^{N}
\int_0^\infty dt\,
\hat a_k(t)
\left[
\partial_t a_k(t)
+
\frac{\partial \mathcal L_t(a)}{\partial a_k(t)}
\right].
\end{aligned}
\label{eq:msr_action_compact}
\end{equation}

To generate dynamical observables, we couple external
sources $\hat j_k(t)$ and $j_k(t)$ to the readout and
response fields, respectively,
\begin{equation}
S_{\mathrm{src}}
=
\sum_{k=1}^{N}
\int_0^\infty dt\,
\left[
\hat j_k(t)a_k(t)
+
j_k(t)\,i\hat a_k(t)
\right].
\label{eq:msr_source}
\end{equation}
The two sources play different roles: $j_k(t)$ is a physical
external force, which enters the equation of motion as
$\partial_t a_k=-\partial\mathcal L_t/\partial a_k+j_k(t)$, whereas
$\hat j_k(t)$ leaves the dynamics unchanged and only marks
the observable $a_k(t)$. Averaging over the disorder and
stochastic sampling histories yields the dynamical
generating functional
\begin{equation}
Z[\mathbf j,\hat{\mathbf j}]
=
\left\langle
\int
\mathcal D\mathbf a\,
\mathcal D\hat{\mathbf a}\,
e^{S_{\mathrm{dyn}}+S_{\mathrm{src}}}
\right\rangle_{\mathrm{data},\boldsymbol\Theta}.
\label{eq:msr_partition_function}
\end{equation}
Here ``data'' denotes the training inputs, label noise, and
sampling histories.
All dynamical observables follow by functional
differentiation with respect to the sources at zero sources.
For example, the correlation and response functions are
\begin{equation}
\begin{aligned}
\langle a_k(t)a_k(t')\rangle
&=
\left.
\frac{\delta^2 Z}{\delta\hat j_k(t)\,\delta\hat j_k(t')}
\right|_{\mathbf j=\hat{\mathbf j}=0},
\\
\langle a_k(t)\,i\hat a_k(t')\rangle
&=
\left.
\frac{\delta^2 Z}{\delta\hat j_k(t)\,\delta j_k(t')}
\right|_{\mathbf j=\hat{\mathbf j}=0}
=
\left.
\frac{\delta\langle a_k(t)\rangle}{\delta j_k(t')}
\right|_{\mathbf j=0}.
\end{aligned}
\label{eq:msr_response}
\end{equation}
Here $\langle\cdot\rangle$ denotes the average over the
disorder-averaged dynamical measure of
Eq.~\eqref{eq:msr_partition_function}.
The second line gives the response function a simple
physical meaning: it is the linear response of a readout
weight to an infinitesimal external force.
Because the action at $\hat{\mathbf j}=0$ merely enforces
the (forced) equation of motion, the generating functional
is normalized,
$Z[\mathbf j,\mathbf 0]=1$ for every $\mathbf j$ and every
realization of the disorder and sampling history, given
fixed initial conditions and a causal (It\^o)
discretization. Consequently, correlations of response
fields alone vanish,
$\delta^2 Z/\delta j_k(t)\delta j_k(t')|_{0}
=\langle i\hat a_k(t)\,i\hat a_k(t')\rangle=0$,
and the disorder average can be taken directly at the level
of the generating functional, without replicas.

We evaluate the disorder average in two stages, separating
the data-dependent fluctuations from the quenched
random-feature disorder. In the first stage, we keep the
random-feature matrix $\boldsymbol\Theta$ fixed and average over the
training inputs, labels, and stochastic sampling histories.

\textit{Data average.---}
To isolate the dependence of the dynamical action on individual
training samples, we introduce two local fields,
\begin{equation}
\begin{aligned}
h^\mu(t)
&=
\frac{1}{\sqrt{N}}
\sum_{k=1}^{N}
a_k(t)
\sigma\left(
\frac{\langle\boldsymbol{\theta}_k,
\mathbf x^\mu\rangle}{\sqrt d}
\right),
\\
\hat h^\mu(t)
&=
\frac{1}{\sqrt{N}}
\sum_{k=1}^{N}
i\hat a_k(t)
\sigma\left(
\frac{\langle\boldsymbol{\theta}_k,
\mathbf x^\mu\rangle}{\sqrt d}
\right).
\end{aligned}
\end{equation}
The field $h^\mu(t)$ is the model output on training sample
$\mu$, while $\hat h^\mu(t)$ is its response-field counterpart.
In terms of these fields, the dynamical action becomes
\begin{equation}
\begin{aligned}
S_{\mathrm{dyn}}
&=
-\sum_{k=1}^{N}
\int_0^\infty dt\,
i\hat a_k(t)
\left[
\partial_t a_k(t)+\lambda a_k(t)
\right]
\\
&\quad+
\sum_{\mu=1}^{n}
\int_0^\infty dt\,
\gamma^\mu(t)
\left[y^\mu-h^\mu(t)\right]
\hat h^\mu(t).
\end{aligned}
\label{eq:action_local_fields}
\end{equation}
Thus, the dependence of the dynamical action on the training
inputs and labels is entirely encoded in the joint statistics
of the local fields $h^\mu(t)$, $\hat h^\mu(t)$, and $y^\mu$.

To characterize these statistics, we hold the weight $a_k(t)$ and
response-field $\hat a_k(t)$ trajectories fixed and average over the
training data. We denote this average over a single training example $(\mathbf x^\mu,\zeta^\mu)$ at fixed trajectories by $\mathbb E[\cdot]$; since all local fields have zero mean, the resulting covariances are connected. Since $h^\mu(t)$ and $\hat h^\mu(t)$ are
linear combinations of the same random features, their
variances and mutual covariances involve the same statistical
quantity: the covariance between two random features,
\begin{equation}
\begin{aligned}
K_{kl}
&=
\mathbb E_{\mathbf{x}}
\left[
\sigma\left(
\frac{\langle\boldsymbol{\theta}_k,\mathbf{x}\rangle}{\sqrt d}
\right)
\sigma\left(
\frac{\langle\boldsymbol{\theta}_l,\mathbf{x}\rangle}{\sqrt d}
\right)
\right]
\\
&\simeq
\mu_\star^2\delta_{kl}
+
\mu_1^2G_{kl},
\end{aligned}
\end{equation}
where
\begin{equation}
G_{kl}
=
\frac{
\langle\boldsymbol{\theta}_k,\boldsymbol{\theta}_l\rangle
}{d}
\end{equation}
is the Gram matrix of the random-feature directions.
The covariance thus consists of two contributions:
an isotropic contribution from the residual nonlinear
component of the activation and a geometric contribution
from its linear component, which retains the correlations
between the random-feature directions.

Based on this, the covariance of the model output is
\begin{equation}
\begin{aligned}
\mathbb E[h^\mu(t)h^\mu(t')]
&=
\frac{1}{N}
\sum_{k,l=1}^{N}
a_k(t)K_{kl}a_l(t')
\\
&\simeq
\mu_\star^2 C(t,t')
+
\mu_1^2 C_\theta(t,t'),
\end{aligned}
\label{eq:output_covariance}
\end{equation}
where
\begin{equation}
\begin{aligned}
C(t,t')
&=
\frac{1}{N}
\sum_{k=1}^{N}
a_k(t)a_k(t'),
\\
C_\theta(t,t')
&=
\frac{1}{N}
\sum_{k,l=1}^{N}
a_k(t)G_{kl}a_l(t').
\end{aligned}
\end{equation}
The two contributions to the random-feature covariance
therefore give rise to two distinct correlation observables.
While the ordinary correlation $C(t, t^\prime)$ measures the temporal
overlap of the readout weights in parameter space, the
projected correlation $C_\theta(t,t')$ measures their overlap after mapping
onto the input space through the quenched random-feature
directions. The distinction reflects the different ways
in which the linear and nonlinear components of the
activation function contribute to the output correlations:
the nonlinear component couples to the ordinary readout
correlation, whereas the linear component retains the
geometry of the random-feature directions through the
projected correlation.
Similarly, the mixed covariance between the model output $h^{\mu}(t)$
and the response field $\hat{h}^{\mu}(t)$ is determined by
\begin{equation}
\mathbb E[h^\mu(t)\hat h^\mu(t')]
\simeq
\mu_\star^2 R(t,t')
+
\mu_1^2 R_\theta(t,t'),
\label{eq:output_response_covariance}
\end{equation}
through
\begin{equation}
\begin{aligned}
R(t,t')
&=
\frac{1}{N}
\sum_{k=1}^{N}
a_k(t)i\hat a_k(t'),
\\
R_\theta(t,t')
&=
\frac{1}{N}
\sum_{k,l=1}^{N}
a_k(t)G_{kl}i\hat a_l(t').
\end{aligned}
\end{equation}
By Eq.~\eqref{eq:msr_response}, $R(t,t')$ is the
average linear response of a readout weight.

The covariance between the model output $h^{\mu}(t)$ and the teacher
label $y^{\mu}$ introduces a further collective observable,
\begin{equation}
m(t)
=
\frac{1}{N}
\sum_{k=1}^{N}
a_k(t)s_k,
\qquad
s_k
=
\mu_1
\frac{
\langle\boldsymbol{\theta}_k,\boldsymbol\beta_\star\rangle
}{\sqrt d},
\end{equation}
such that
\begin{equation}
\mathbb E[h^\mu(t)y^\mu]
\simeq
\sqrt{\psi_1}\,m(t).
\label{eq:output_label_covariance}
\end{equation}
The quantity $m(t)$ measures the alignment of the readout
weights with the teacher signal projected onto the
random-feature space. The functional integral
also contains the corresponding overlaps built from response
fields, $W=N^{-1}\sum_k i\hat a_k\,i\hat a_k$, its projected
counterpart $W_\theta$ (with $G_{kl}$ inserted), and
$m_{\hat a}=N^{-1}\sum_k s_k\,i\hat a_k$.
They must be retained until the saddle point is taken, where
they vanish as a consequence of the normalization
$Z[\mathbf j,\mathbf 0]=1$ [Eq.~\eqref{eq:msr_response}; see
Supplemental Material, Sec.~S2.B.2].

Together, these observables provide a collective description
of the learning dynamics that distinguishes the intrinsic
dynamics of the readout weights, the geometry imposed by
the quenched random-feature directions, and the coupling
to the teacher signal. Their emergence from the covariance
structure of the local fields identifies the collective
degrees of freedom through which the training data
influence the learning dynamics.

We promote these observables to independent collective variables
by inserting functional delta constraints into the dynamical
partition function. This separates the local-field statistics
from the microscopic readout trajectories, while retaining
the dependence on the quenched random-feature disorder
through the Gram matrix $\mathbf G$ and the teacher
projection $\mathbf s$.

Within the asymptotically Gaussian local-field description
of the high-dimensional limit, the data average can be
performed explicitly. In the continuous-time sampling limit
specified above, the sample term of the action [second line of Eq.~\eqref{eq:action_local_fields}] involves the mean
sampling rate $\gamma$; finite-step sampling fluctuations are
not retained in this reduction. At fixed readout and response-field
trajectories, the contributions from independently drawn
training samples factorize, yielding
\begin{equation}
\begin{aligned}
&\left\langle e^{S_{\mathrm{dyn}}}\right\rangle_{\mathrm{data}}
\\
&\quad =
\exp\left\{
\sum_{k=1}^{N}
\int_0^\infty dt\,
i\hat a_k(t)
\left[-\partial_t a_k(t)-\lambda a_k(t)\right]
\right.
\\
&\qquad\qquad
\left.
-\frac{n}{2}\operatorname{Tr}\log\mathcal M
\right\},
\end{aligned}
\end{equation}
where $\mathcal M$ is a block operator whose entries are determined
by the covariance kernels of the prediction residual
$\left[y^\mu-h^\mu(t)\right]$ and the local response field
$\hat h^\mu(t)$, together with the mean sampling rate $\gamma$.
Its explicit form is
\begin{equation}
\mathcal M
=
\begin{pmatrix}
\delta-\gamma\,\mathbb E[\hat h\,(y-h)^\top]
&
\gamma^2\,\mathbb E[\hat h\,\hat h^\top]
\\[6pt]
\mathbb E[(y-h)(y-h)^\top]
&
\delta-\gamma\,\mathbb E[(y-h)\,\hat h^\top]
\end{pmatrix},
\label{eq:M_block}
\end{equation}
where $\delta(t,t')$ denotes the identity kernel in time and
$[XY^\top](t,t')=X(t)Y(t')$ for any two fields $X$ and $Y$. In evaluating $\operatorname{Tr}\log\mathcal M$, the scalar
factors of $\gamma$ can be redistributed between the two
off-diagonal blocks without affecting the result.
We therefore place both factors in the upper-right block,
so that the lower-left block is simply the residual covariance.
Through these covariance kernels, the collective observables
introduced above enter directly into the disorder-averaged
dynamical action. In particular, the lower-left block
is the two-time residual covariance of
an independent example at fixed weight trajectories,
which we denote by $\mathcal E$:
\begin{equation}
\begin{aligned}
\mathcal E(t,t')
&=\mathbb E_{\mathbf x^0,y^0}\big\{
[f(\mathbf x^0,t)-y^0]
[f(\mathbf x^0,t')-y^0]
\big\}\\
&=\mu_\star^2 C(t,t')
+\mu_1^2 C_\theta(t,t')\\
&\quad-\sqrt{\psi_1}\left[m(t)+m(t')\right]
+\sigma_y^2.
\end{aligned}
\label{eq:residual_covariance}
\end{equation}
Here $(\mathbf x^0,y^0)$ is independently drawn from the
same distribution as the training examples, and the second
equality holds within the high-dimensional local-field
description. At the physical saddle point this covariance
determines the generalization error.
The residual fluctuations thus depend not only on the
correlations of the readout weights themselves but also
on their projection onto the input space through the
quenched random-feature directions and their alignment
with the teacher signal.

The remaining blocks simplify at the physical saddle point.
There, averages and correlations involving only response
fields vanish as a consequence of the normalization
$Z[\mathbf j,\mathbf 0]=1$ [cf.\ Eq.~\eqref{eq:msr_response}],
so that $\mathbb E[\hat h(t)\hat h(t')]=
\mathbb E[\hat h(t)\,y]=0$, and $\mathcal M$ becomes
block triangular,
\begin{equation}
\mathcal M=
\begin{pmatrix}
\mathcal H^\top & 0\\
\mathcal E & \mathcal H
\end{pmatrix},
\qquad
\mathcal H=\delta+\gamma\left(\mu_1^2R_\theta+\mu_\star^2R\right).
\label{eq:M_saddle}
\end{equation}
Here products of two-time kernels denote time convolutions,
$[XY](t_1,t_2)=\int_0^\infty dt'\,X(t_1,t')Y(t',t_2)$, and
$X^\top(t,t')=X(t',t)$, with $X^{-\top}\equiv(X^{-1})^\top$.
The diagonal blocks define the memory kernel $\mathcal H$,
which encodes the feedback generated by repeated exposure
to the same training samples. The lower-left block of
$\mathcal M^{-1}$ is
$-\mathcal H^{-1}\mathcal E\mathcal H^{-\top}\equiv-\Omega$,
which, as shown below, is the residual covariance on a
training example. Both kernels reappear in the DMFT
equations below.

Substituting the result of the data average back into
the dynamical partition function, we obtain
\begin{equation}
\begin{aligned}
\left\langle Z_{\mathrm{dyn}}\right\rangle_{\mathrm{data}}
&=
\int
\mathcal D\mathbf a\,
\mathcal D\hat{\mathbf a}\,
\mathcal D\mathcal Q\,
\mathcal D\hat{\mathcal Q}
\left[\exp\left(
N\mathcal S
\right)\right],
\end{aligned}
\end{equation}
where $ \mathcal Q
=
\left\{
C,R,W,C_\theta,R_\theta,W_\theta,m,m_{\hat a}
\right\}$ denotes the set of collective dynamical observables,
including the ordinary and projected correlations,
response functions, teacher alignment $m$, and its response-field counterpart $m_{\hat a}$, and
$\hat{\mathcal Q}$ denotes the corresponding conjugate fields,
which arise from the functional delta constraints enforcing
these definitions. The action density
$\mathcal S$ takes the form
\begin{equation}
\begin{aligned}
\mathcal S
&=
\frac{1}{N}
\sum_{k=1}^{N}
\int_0^\infty dt\,
i\hat a_k(t)
\left[-\partial_t a_k(t)-\lambda a_k(t)\right]
\\
&\quad
-\frac{\psi_2}{2\psi_1}
\operatorname{Tr}\log
\mathcal M
[\mathcal Q;\mu_1,\mu_\star,\gamma,\psi_1,
F_1^2,F_\star^2,\tau^2]
\\
&\quad
+\,(\text{constraint terms}),
\end{aligned}
\end{equation}
where the constraint terms enforce the definitions
of the collective observables $\mathcal Q$ and depend on the
quenched disorder through the Gram matrix $\mathbf G$ and the
teacher projection $\mathbf s=(s_k)$ (see Supplemental Material, Sec.~S2.A.4).

The dependence on the microscopic training-data variables
has thus been eliminated from the dynamical partition
function, and their influence on the learning dynamics
is encoded in the trace-log term $\log
\mathcal M$. In particular, this
term couples the collective dynamical observables with
a strength controlled by the ratio $\psi_2/\psi_1=n/N=1/\alpha$ of
the number of training samples to the number of trainable
degrees of freedom. The two-time structure of $\mathcal M$
retains the temporal correlations associated with repeated
exposure to the same training dataset. At this stage, the dynamical partition function still
depends on the quenched random-feature disorder through
the Gram matrix $\mathbf G$ and the teacher projection
$\mathbf s$ appearing in these constraint terms.
This remaining disorder dependence is eliminated in the
second stage of the average.

\textit{Random-feature average.---}
In the second stage, we average over the quenched
random-feature directions $\boldsymbol\Theta$. To make the dependence
on $\boldsymbol\Theta$ explicit and facilitate this average, we
introduce the projected fields
\begin{equation}
\begin{aligned}
u_r(t)
&=
\frac{1}{\sqrt d}
\sum_{k=1}^{N}a_k(t)\theta_{kr},
\\
\hat u_r(t)
&=
\frac{1}{\sqrt d}
\sum_{k=1}^{N}i\hat a_k(t)\theta_{kr},
\end{aligned}
\end{equation}
which map the readout and response-field trajectories
from the $N$-dimensional feature space to the
$d$-dimensional input space. In terms of these fields,
the projected dynamical observables and teacher alignment
can be expressed without explicit reference to $\boldsymbol\Theta$.
For example,
\begin{equation}
\begin{aligned}
C_\theta(t,t')
&=
\frac{1}{N}
\sum_{r=1}^{d}u_r(t)u_r(t'),
\\
m(t)
&=
\frac{\mu_1}{N}
\sum_{r=1}^{d}\beta_{\star,r}u_r(t).
\end{aligned}
\end{equation}

We insert functional delta constraints enforcing the
definitions of $u_r(t)$ and $\hat u_r(t)$, which introduces
conjugate fields $\rho_r(t)$ and $\hat\rho_r(t)$. After this
step, the quenched directions $\boldsymbol\Theta$ enter the action only
through the bilinear coupling
\begin{equation}
-\frac{1}{\sqrt d}\sum_{k=1}^{N}\sum_{r=1}^{d}\theta_{kr}
\int dt\,\big[a_k(t)\rho_r(t)+i\hat a_k(t)\hat\rho_r(t)\big],
\end{equation}
while all remaining terms are at most quadratic either in
the readout-space fields $(a_k,i\hat a_k)$ or in the
input-space fields $(u_r,\hat u_r,\rho_r,\hat\rho_r)$, with
coefficients set by $\hat{\mathcal Q}$ (see Supplemental
Material, Secs.~S2.A.3 and S2.A.4).

Since this coupling is linear in the independent Gaussian
variables $\theta_{kr}$, the quenched average can be
performed exactly. Using the definitions of the
collective observables $\mathcal Q$, we obtain
\begin{equation}
\begin{aligned}
&\left\langle
\exp\left\{
-\frac{1}{\sqrt d}
\sum_{k,r}\theta_{kr}
\int dt\,
(a_k\rho_r+i\hat a_k\hat\rho_r)
\right\}
\right\rangle_{\boldsymbol\Theta}
\\
&=
\exp\Bigg\{
\frac{\psi_1}{2}
\sum_{r=1}^{d}
\int dt\,dt'\,
\big[
C(t,t')\rho_r(t)\rho_r(t')
\\
&\qquad+
2R(t,t')\rho_r(t)\hat\rho_r(t')
\\
&\qquad+
W(t,t')\hat\rho_r(t)\hat\rho_r(t')
\big]
\Bigg\}.
\end{aligned}
\end{equation}
The last term vanishes at the physical saddle
point, since $W=0$ there.
The explicit dependence on $\boldsymbol\Theta$ is thereby
eliminated, and the coupling between the readout
fields and the auxiliary fields is mediated entirely
by the collective observables $\mathcal Q$.

At fixed $\mathcal Q$ and $\hat{\mathcal Q}$ the input-space
fields appear only quadratically and can be integrated out
exactly. All remaining terms involving the readout fields are
additive over the feature index $k$ (see Supplemental
Material, Sec.~S2.A.4), so that the coupled dynamics decouple into $N$
identical single-site processes and the partition function
reduces to
\begin{equation}
\left\langle Z_{\mathrm{dyn}}
\right\rangle_{\mathrm{data},\boldsymbol\Theta}
=
\int
\mathcal D\mathcal Q\,
\mathcal D\hat{\mathcal Q}\,
e^{N\Phi[\mathcal Q,\hat{\mathcal Q}]},
\end{equation}
where $\Phi$ is the collective action density,
which incorporates the contribution from the
single-site dynamics. Its explicit expression
is given in the Supplemental Material, Sec.~S2.A.4. This reduction embodies the central idea of
dynamical mean-field theory: the dynamics of
a large number of interacting degrees of freedom
can be described by an effective single-site
process, with the effects of their mutual
interactions encoded in a set of self-consistently
determined collective dynamical observables.

\textit{Saddle point and effective process.---}
The collective observables are determined self-consistently
in the proportional high-dimensional limit defined in Sec.~\ref{sec:model}.
In this limit, the collective action density $\Phi$
remains of order unity, so that the functional
integral is dominated by the saddle point of the
extensive action $N\Phi$. Fluctuations of the
collective fields about their saddle-point values
are suppressed in the thermodynamic limit, while
the dynamical fluctuations of individual readout
weights are retained in the effective single-site
description. The saddle-point values are determined
by the stationarity conditions
\begin{equation}
\frac{\delta\Phi}{\delta\mathcal Q}=0,
\qquad
\frac{\delta\Phi}{\delta\hat{\mathcal Q}}=0.
\end{equation}
Variation with respect to the collective observables $\mathcal Q$
determines their conjugate fields, which in turn
specify the effective single-site action.
Variation with respect to the conjugate fields $\hat{\mathcal Q}$
ensures that the collective observables coincide
with those generated by the resulting effective
theory. The two sets of equations therefore
constitute a self-consistent dynamical mean-field
description.

At the saddle point, the single-site action is
quadratic in the readout and response fields
and can therefore be represented by an effective
stochastic process. The dynamics of a representative
readout weight $a(t)$ takes the form
\begin{equation}
\int dt'\,
\mathcal A(t,t')a(t')
=
\xi(t),
\label{motion}
\end{equation}
where $\mathcal A$ is a retarded dynamical
operator and $\xi(t)$ is a zero-mean Gaussian
process. Both the dynamical operator and the
noise covariance $\Sigma(t,t')=\langle\xi(t)\xi(t')\rangle_{\mathrm{eff}}$ depend on the collective
dynamical observables and must be determined
self-consistently. We denote averages over this effective process by $\langle\cdot\rangle_{\mathrm{eff}}$.

\subsection{Self-Consistency Equations}

The effective single-site dynamics derived above is
fully specified by the dynamical operator $\mathcal A$
and the covariance $\Sigma$ of the effective Gaussian
noise. Both quantities depend on the collective
dynamical observables, which must in turn be determined
from the effective theory. We now derive the resulting
self-consistency equations.

Evaluating the saddle-point equations for the conjugate
fields yields the effective dynamical operator
\begin{equation}
\begin{aligned}
\mathcal A
&=
(\partial_t+\lambda)\delta
+
\frac{\psi_2\gamma\kappa}{\psi_1}
\mathcal H^{-1}-
\frac{\psi_2^2\gamma^2\mu_1^4}{\psi_1}
\mathcal H^{-1}R_\theta\mathcal H^{-1},
\end{aligned}
\end{equation}
where $\mathcal H$ is the memory kernel
of Eq.~\eqref{eq:M_saddle}. The first term is the bare relaxation,
and the second describes the memory feedback from repeated exposure
to the same training samples. The last term in $\mathcal A$
accounts for the additional feedback associated with
the random-feature geometry. Products of two-time kernels are time convolutions, as defined after Eq.~\eqref{eq:M_saddle}.

\textit{Response function.---}
To determine the response function, we
let the source $j(t)$ of
Eq.~\eqref{eq:msr_source} act on the representative
weight,
\begin{equation}
\int dt'\,
\mathcal A(t,t')a(t')
=
\xi(t)+j(t).
\end{equation}
By Eq.~\eqref{eq:msr_response}, the response function is
$R(t_1,t_2)=\delta\langle a(t_1)\rangle_{\mathrm{eff}}/\delta j(t_2)|_{j=0}$.
Taking the functional derivative of the effective
equation of motion at fixed dynamical kernels gives
\begin{equation}
\mathcal A R=\delta,
\end{equation}
so that $R$ is the retarded Green's function of
the effective dynamics. Substituting the explicit
form of $\mathcal A$, we obtain
\begin{equation}
\begin{aligned}
\partial_{t_1}R(t_1,t_2)
&=
\delta(t_1,t_2)
-\lambda R(t_1,t_2)
\\
&\quad-
\frac{\psi_2\gamma\kappa}{\psi_1}
\left[\mathcal H^{-1}R\right](t_1,t_2)
\\
&\quad+
\frac{\psi_2^2\gamma^2\mu_1^4}{\psi_1}
\left[
\mathcal H^{-1}R_\theta
\mathcal H^{-1}R
\right](t_1,t_2).
\end{aligned}
\label{eq:dmft_response}
\end{equation}
Causality requires $R(t_1,t_2)=0$ for $t_1<t_2$; under the It\^o discretization $R(t,t)=0$, while $R(t^+,t)=1$.

\textit{Correlation function.---}
For a readout weight initialized at $a(0)$, the solution of
the effective equation of motion at $t>0$ is
\begin{equation}
a(t)
=
R(t,0)a(0)
+
\int_0^t ds\,R(t,s)\xi(s),
\end{equation}
where $R(t,0)$ is the response to a unit change in the
initial weight.

The two-time correlation
$C(t_1,t_2)=\langle a(t_1)a(t_2)\rangle_{\mathrm{eff}}$
follows by evaluating this solution at two times along
the same trajectory and averaging over the initial weight $a(0)$
and the effective noise $\xi$. Assuming
$\langle a(0)\xi(s)\rangle_{\mathrm{eff}}=0$ for all $s$,
we obtain, for $t_1,t_2>0$,
\begin{equation}
\begin{aligned}
C(t_1,t_2)
&=
C(0,0)R(t_1,0)R(t_2,0)
\\
&\quad+
[R\Sigma R^\top](t_1,t_2).
\end{aligned}
\label{eq:dmft_correlation}
\end{equation}
The two terms describe how the initial second moment
$C(0,0)=\langle a(0)^2\rangle_{\mathrm{eff}}$ and the
noise covariance $\Sigma$ contribute to the correlation.

To obtain the evolution equation for $C$, we multiply
Eq.~\eqref{motion} at time $t_1>0$ by $a(t_2)$ and
average. The noise term involves the correlation between
$\xi(t_1)$ and the noise history that drives $a(t_2)$,
\begin{equation}
\begin{aligned}
\langle \xi(t_1)a(t_2)\rangle_{\mathrm{eff}}
&=
\int_0^{t_2} ds\,\Sigma(t_1,s)R(t_2,s)
\\
&=[\Sigma R^\top](t_1,t_2).
\end{aligned}
\end{equation}
Substituting the drift terms then gives
\begin{equation}
\begin{aligned}
\partial_{t_1}C(t_1,t_2)
&=
-\lambda C(t_1,t_2)
-\frac{\psi_2\gamma\kappa}{\psi_1}
[\mathcal H^{-1}C](t_1,t_2)
\\
&\quad+
\frac{\psi_2^2\gamma^2\mu_1^4}{\psi_1}
[\mathcal H^{-1}R_\theta\mathcal H^{-1}C](t_1,t_2)
\\
&\quad+
[\Sigma R^\top](t_1,t_2).
\end{aligned}
\label{eq:dmft_correlation_dynamics}
\end{equation}
The boundary condition follows by averaging the solution
for $a(t)$ against its initial value,
\begin{equation}
C(t,0)=C(0,t)=C(0,0)R(t,0),
\qquad t>0.
\end{equation}

\textit{Projected response and teacher alignment.---}
While $R$ and $C$ follow directly from the effective
readout dynamics, the projected observables retain
information about the geometry of the random-feature
representation. To determine these quantities, we
return to the input-space fields $(u_r,\hat u_r)$
introduced in the second stage of the disorder
average.

The saddle-point equations obtained by varying
the conjugate fields associated with the projected
observables relate these observables to the first
and second moments of the input-space fields.
Since their effective action is Gaussian, these
moments can be evaluated analytically, as detailed
in the Supplemental Material, Sec.~S2.B.1; we denote averages over this Gaussian action by $\langle\cdot\rangle_u$.

In particular, the mixed covariance of the input-space
fields determines the projected response,
\begin{equation}
R_\theta(t_1,t_2)
=
\frac{1}{N}
\sum_{r=1}^{d}
\langle u_r(t_1)\hat u_r(t_2)\rangle_{u}.
\end{equation}
Evaluating this covariance at the saddle point
yields
\begin{equation}
R_\theta
=
R-
\psi_2\gamma\mu_1^2
R\mathcal H^{-1}R_\theta.
\label{eq:dmft_projected_response}
\end{equation}
The second term describes the feedback associated
with the correlations between random features.
Equivalently, $R_\theta=RP=PR$, with
\begin{equation}
P=\delta-\psi_2\gamma\mu_1^2\mathcal H^{-1}R_\theta .
\label{eq:projection_factors}
\end{equation}
The factor $P$ turns the ordinary response $R$ into the projected
response $R_\theta$. Since the response equations are time-translation invariant,
$R$, $R_\theta$, and $\mathcal H$ depend only on $t-t'$ and
therefore commute, so $P$ acts equally from the left
and from the right.

The alignment $m(t)$ measures how much of the teacher's linear
signal the model has learned by time $t$. Since the teacher signal enters
through the overlaps $s_k$ of the feature directions with
$\boldsymbol\beta_\star$, the alignment dynamics involves
the projected response $R_\theta(t,s)$. 
Combining the saddle-point equations for $m(t)$
and its response-field counterpart, as shown in the Supplemental Material, Sec.~S2.B.3,
gives
\begin{equation}
m(t)
=
\frac{\mu_1^2 F_1^2 \psi_2\gamma}{\sqrt{\psi_1}}
\int_0^t ds\, R_\theta(t,s)
\int_0^s ds'\,\mathcal H^{-1}(s,s').
\label{eq:dmft_alignment}
\end{equation}
No initial-condition term appears because $m(0)=N^{-1}\sum_k a_k(0)s_k$ vanishes in the high-dimensional limit, since the $s_k$ have zero mean and are independent of the initial weights.
Here $\mathcal H^{-1}$ is the inverse of the
memory kernel. The inner integral accounts for the history
of training on the same data up to time $s$, and
$R_\theta(t,s)$ propagates that contribution to time $t$.

\textit{Projected correlation.---}
To compute $C_\theta(t,t')$, we use the input-space fields
$u_r(t)$, which already contain the projections of the readout
weights along the random-feature directions. At the saddle point,
\begin{equation}
\begin{aligned}
C_\theta(t,t')
&= \frac{1}{N}\sum_{r=1}^{d}
   \langle u_r(t)u_r(t')\rangle_{u} \\
&= \frac{1}{N}\sum_{r=1}^{d}
   \Big\langle
   \big[u_r(t)-\langle u_r(t)\rangle_{u}\big] \\
&\qquad\times
   \big[u_r(t')-\langle u_r(t')\rangle_{u}\big]
   \Big\rangle_{u} \\
&\quad + \frac{1}{N}\sum_{r=1}^{d}
   \langle u_r(t)\rangle_{u}\langle u_r(t')\rangle_{u} .
\end{aligned}
\end{equation}
The first term measures how fluctuations of the projected
field at time $t$ are correlated with those at time $t'$.
The second term is fixed by the teacher alignment $m$. Since the
mean projected field lies along the teacher direction
$\boldsymbol\beta_\star$, this term equals
$\psi_1 m(t)m(t')/(\mu_1^2 F_1^2)$.
Evaluating the fluctuation term using the Gaussian integral
for the projected fields, as detailed in the Supplemental Material, Sec.~S2.B.3, gives
\begin{equation}
\begin{aligned}
C_\theta
={}&
P\,C\,P^\top
\\
&+
\psi_2\gamma^2\mu_1^2
R_\theta\Omega R_\theta^\top
+
\frac{\psi_1}{\mu_1^2F_1^2}\,mm^\top .
\end{aligned}
\end{equation}
The first two terms describe fluctuations of the projected
fields. In the first term, $P$ acts on
each time argument of the readout correlation $C$. In the
second term, $\Omega$ measures how the prediction errors on
the same training example are correlated at two times
[Eq.~\eqref{eq:M_saddle}; see also
Eq.~\eqref{eq:training_residual_covariance} below].
The projected response $R_\theta$ carries these fluctuations
forward to the two observation times $t$ and $t'$. The last term gives the contribution from the mean
along the teacher direction, with
$(mm^\top)(t,t')=m(t)m(t')$.

\textit{Effective noise covariance.---}
The zero-mean Gaussian force $\xi(t)$ reflects the
quenched disorder in the training data and random features.
Repeated exposure to the same disorder generates temporal
correlations even in the absence of SGD sampling fluctuations.
Its covariance
$\Sigma(t,t')=\langle\xi(t)\xi(t')\rangle_{\mathrm{eff}}$
is identified using the Gaussian identity
\begin{equation}
\begin{aligned}
&\left\langle
\exp\left(i\int dt\,\hat a(t)\xi(t)\right)
\right\rangle_{\xi}
\\
&=\exp\left[
-\frac{1}{2}\int dt\,dt'\,
\hat a(t)\Sigma(t,t')\hat a(t')
\right].
\end{aligned}
\label{eq:dmft_gaussian_noise_average}
\end{equation}
Evaluating the quadratic response-field term at the saddle
point yields (see Supplemental Material, Sec.~S2.B.4)
\begin{equation}
\begin{aligned}
\Sigma
={}&\frac{\psi_2\gamma^2\mu_\star^2}{\psi_1}\,\Omega
\\
&+\frac{\psi_2\gamma^2\mu_1^2}{\psi_1}\,P\Omega P^\top
\\
&+\frac{\psi_2^2\gamma^2\mu_1^4}{\psi_1}\,
P\mathcal H^{-1}C\mathcal H^{-\top}P^\top
\\
&+\frac{\psi_2^2\gamma^2\mu_1^2F_1^2}{\psi_1}\,
P\mathcal H^{-1}\mathbf 1\mathbf 1^\top
\mathcal H^{-\top}P^\top ,
\end{aligned}
\label{eq:dmft_noise_covariance}
\end{equation}
where $\mathbf 1(t)=1$ and
$P$ is given by Eq.~\eqref{eq:projection_factors}.
The covariance thus combines training residual fluctuations
$\Omega$ [Eq.~\eqref{eq:M_saddle}] with contributions from the readout
correlations $C$ and the teacher signal $F_1^2$, modified by
the random-feature geometry. Crucially, the noise is not
externally prescribed: it generates the correlations through
Eq.~\eqref{eq:dmft_correlation}, which in turn determine its
covariance self-consistently.

\textit{Training and generalization errors.---}
The test residual covariance $\mathcal E$ has already been
introduced in Eq.~\eqref{eq:residual_covariance}. Its training-set
counterpart is
\begin{equation}
\Omega(t,t')
=
\frac{1}{n}\sum_{\mu=1}^{n}
[f(\mathbf x^\mu,t)-y^\mu]
[f(\mathbf x^\mu,t')-y^\mu].
\end{equation}
At equal times and in the high-dimensional limit, these expressions give the generalization error
$\varepsilon_g(t)=\mathcal E(t,t)$ and the training error
$\varepsilon_{\mathrm{tr}}(t)=\Omega(t,t)$.

For the unseen example, independence from the training set
allows us to average over $(\mathbf x^0,y^0)$ at fixed
readout weights. At equal times, Eq.~\eqref{eq:residual_covariance} gives
\begin{equation}
\begin{aligned}
\varepsilon_g(t)
&= \mathcal E(t,t) \\
&= \mu_\star^2 C(t,t) + \mu_1^2 C_\theta(t,t)
   -2\sqrt{\psi_1}\,m(t)+\sigma_y^2.
\end{aligned}
\label{eq:generalization_error}
\end{equation}
For a training example, the readout weights are correlated with the
very sample on which the prediction is evaluated. The
dynamical mean-field equations account for this dependence
through the memory kernel $\mathcal H$, giving
\begin{equation}
\Omega=\mathcal H^{-1}\mathcal E\mathcal H^{-\top},
\label{eq:training_residual_covariance}
\end{equation}
which is the kernel already identified in the
lower-left block of $\mathcal M^{-1}$ in Eq.~\eqref{eq:M_saddle}.
See the Supplemental Material, Secs.~S2.B.2 and S3.C.1, for details.

Equations~\eqref{eq:dmft_response}--\eqref{eq:training_residual_covariance} form a closed system with a triangular structure. The response sector $(R,R_\theta,\mathcal H)$, Eqs.~\eqref{eq:dmft_response}, \eqref{eq:dmft_projected_response}, and \eqref{eq:M_saddle}, does not involve the correlations and can be solved first. The teacher alignment $m$ then follows from $R_\theta$ and $\mathcal H$. Finally, the correlation sector $(C,C_\theta,\Sigma,\mathcal E,\Omega)$ is determined self-consistently, with $\Sigma$ fed by the residual covariances, which are in turn fixed by $C$, $C_\theta$, and $m$.

\begin{figure}
    \centering
\includegraphics[width=\linewidth]{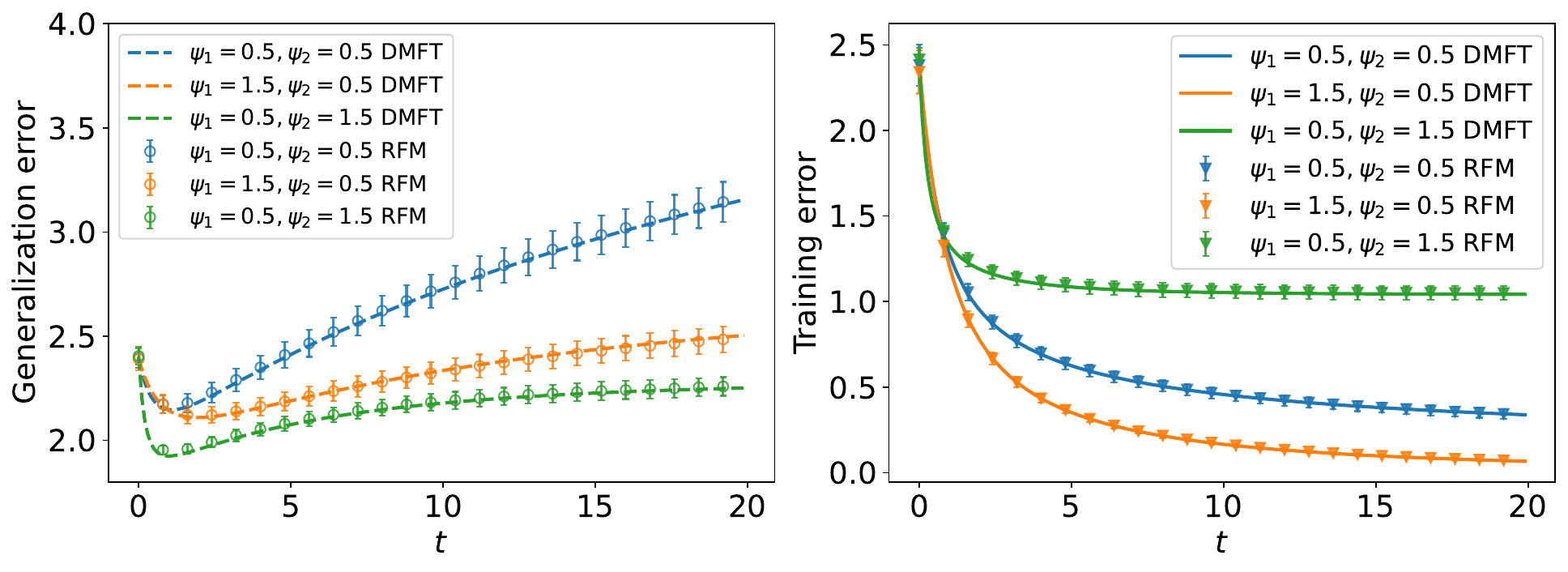}
    \caption{DMFT prediction and finite-dimensional RFM simulations for the generalization
error (left) and training error (right). Lines denote DMFT solutions, while
symbols with error bars denote simulations at $d=2000$ averaged over $20$ independent
realizations (error bars show one standard deviation). Different colors correspond to different feature and sample ratios
$(\psi_1,\psi_2)=(N/d,\,n/d)\in\{(0.5,0.5),(1.5,0.5),(0.5,1.5)\}$, i.e.\ $(N,n)\in\{(1000,1000),(3000,1000),(1000,3000)\}$.
The activation is $\sigma(z)=\tanh(z)$, inputs $\mathbf x$ and random-feature directions $\boldsymbol\theta_k$ are drawn from $\mathcal{N}(0,I_d)$, and the target
contains a quadratic nonlinear residual
$
f^{\mathrm{NL}}(\mathbf x)
=
F_\star\,\mathbf x^\top \mathbf V_{\mathrm{NL}}\mathbf x/d,
$
where $\mathbf V_{\mathrm{NL}}$ is a fixed symmetric, traceless Gaussian random matrix.
The normalization of the nonlinear teacher component is chosen so that
$2\operatorname{Tr}(\mathbf V_{\mathrm{NL}}^2)/d^2\to1$,
consistent with the definition of $F_\star^2$. Parameters are
$F_1^2=1.0$, $F_\star^2=0.5$, $\tau^2=0.5$,
$\lambda=0.01$, $\gamma=0.8$, and learning rate $\eta=0.1$, with training up to $t=20$ ($200$ SGD updates). Numerical details are given in the Supplemental Material, Sec.~S6.}
    \label{fig:dmft_validation}
\end{figure}

Numerical simulations confirm that the DMFT equations accurately describe the finite-dimensional random feature dynamics. Figure~\ref{fig:dmft_validation} compares the DMFT predictions with direct RFM simulations for three choices of $(\psi_1,\psi_2)$.

\section{Dynamical Gaussian Equivalence}
\label{sec:gaussian_equivalence}

The Gaussian equivalence theorem states that, in the high-dimensional
limit, a nonlinear random feature model can be replaced by a linear model
with Gaussian covariates of matched covariance, without changing its
asymptotic training and generalization errors~\cite{mei2022generalization,hu2023universality,goldt2022gaussian}. This equivalence is specifically in the context of the equilibrium distribution. However
the effective dynamical theory of Sec.~\ref{sec:effective_theory} shows that
this equivalence extends to the entire training trajectory. After the
disorder average, the data enter the dynamical action only through the
joint covariances of the local fields $h^\mu(t)$, $\hat h^\mu(t)$, and the
label $y^\mu$. Any model that reproduces these covariances therefore has
the same data-averaged action and obeys the same DMFT equations.

\textit{Matching conditions.---}
Consider a linear model, which we call the Gaussian covariates model (GCM), trained on input--label pairs
$\{(\boldsymbol\phi_{\mathrm G}^\mu,y_{\mathrm G}^\mu)\}_{\mu=1}^n$ with
$\boldsymbol\phi_{\mathrm G}^\mu\in\mathbb R^N$, prediction
$h_{\mathrm G}^\mu(t)=\mathbf a(t)^\top\boldsymbol\phi_{\mathrm G}^\mu/\sqrt N$,
and the same initialization, loss, and sampling protocol as the RFM.
At fixed readout trajectories,
\begin{equation}
\begin{aligned}
\mathbb E[h_{\mathrm G}^\mu(t)h_{\mathrm G}^\mu(t')]
&=\frac1N\mathbf a(t)^\top
\mathbb E[\boldsymbol\phi_{\mathrm G}\boldsymbol\phi_{\mathrm G}^\top]
\mathbf a(t'),\\
\mathbb E[h_{\mathrm G}^\mu(t)y_{\mathrm G}^\mu]
&=\frac{1}{\sqrt N}\mathbf a(t)^\top
\mathbb E[\boldsymbol\phi_{\mathrm G}y_{\mathrm G}],
\end{aligned}
\end{equation}
and similarly for the response field with $\mathbf a$ replaced by
$i\hat{\mathbf a}$. Comparing with Eqs.~\eqref{eq:output_covariance}, \eqref{eq:output_response_covariance}, and \eqref{eq:output_label_covariance} shows that the two actions coincide if,
at fixed $\boldsymbol\Theta$,
\begin{equation}
\begin{gathered}
\mathbb E[\boldsymbol\phi_{\mathrm G}\boldsymbol\phi_{\mathrm G}^\top]
=\mathbf K=\mu_1^2\mathbf G+\mu_\star^2I_N,\\
\mathbb E[\boldsymbol\phi_{\mathrm G}y_{\mathrm G}]
=\frac{\mathbf s}{\sqrt d},
\qquad
\mathbb E[y_{\mathrm G}^2]=\sigma_y^2 .
\end{gathered}
\label{eq:dge_matching_conditions}
\end{equation}
The first condition retains the geometry of the random-feature directions
through their Gram matrix $\mathbf G$, the second retains the projection of
the teacher onto those directions, and the third fixes the total label
variance. Crucially, because each sample is revisited with the same input
vector, the matched kernels hold for every pair of times $(t,t')$, not only
at equal times. This is why the equivalence extends to the full multi-pass
training trajectory rather than being restricted to asymptotic errors.

\textit{Choice of teacher signal and noise.---}
Once the inputs are changed, the last two conditions determine how the
labels must be chosen. For any inputs with covariance $\mathbf K$, for
example $\boldsymbol\phi_{\mathrm G}\sim\mathcal N(0,\mathbf K)$ drawn
independently of $\mathbf x$, we write
\begin{equation}
y_{\mathrm G}^\mu=\frac{1}{\sqrt N}\mathbf w_{\mathrm G}^\top
\boldsymbol\phi_{\mathrm G}^\mu+\zeta_{\mathrm G}^\mu,
\qquad
\mathbf w_{\mathrm G}=\sqrt{\frac{N}{d}}\,\mathbf K^{-1}\mathbf s,
\label{eq:dge_teacher}
\end{equation}
with $\zeta_{\mathrm G}^\mu$ zero-mean and independent of the inputs. The teacher then
carries the signal variance $\mathbf s^\top\mathbf K^{-1}\mathbf s/d$,
and the noise must supply the rest,
\begin{equation}
\begin{aligned}
\mathbb E[\zeta_{\mathrm G}^2]
&=\sigma_y^2-\frac{\mathbf s^\top\mathbf K^{-1}\mathbf s}{d}\\
&=\tau^2+F_\star^2
+\Big(F_1^2-\frac{\mathbf s^\top\mathbf K^{-1}\mathbf s}{d}\Big).
\end{aligned}
\label{eq:dge_noise}
\end{equation}
Since the student outputs linear combinations of the components of
$\boldsymbol\phi_{\mathrm G}$, the best it can do is the teacher term of
Eq.~\eqref{eq:dge_teacher}; its variance
$\mathbf s^\top\mathbf K^{-1}\mathbf s/d$ is thus the learnable part
of the linear signal, and the remainder of the label,
$\zeta_{\mathrm G}$, acts as noise. In the high-dimensional limit, this learnable part is
\begin{equation}
\frac{\mathbf s^\top\mathbf K^{-1}\mathbf s}{d}
=\psi_1F_1^2\left\langle\frac{\mu_1^2\nu}{\mu_1^2\nu+\mu_\star^2}
\right\rangle_{\mathbf G}
\le F_1^2,
\end{equation}
where the average is over the eigenvalues $\nu$ of $\mathbf G$.
Thus only part of the linear signal is learnable, and the noise in
Eq.~\eqref{eq:dge_noise} collects $\tau^2$, $F_\star^2$, and the unlearnable remainder.

\textit{Explicit construction.---}
A particularly simple choice, used in
Fig.~\ref{fig:corresponding_state_collapse}, reuses the inputs and labels
of the RFM. Each nonlinear feature is replaced by its linear Gaussian
component plus independent noise, while the labels are kept
unchanged,
\begin{equation}
\boldsymbol\phi_{\mathrm G}^\mu
=\frac{\mu_1}{\sqrt d}\,\boldsymbol\Theta\mathbf x^\mu+\mu_\star\mathbf e^\mu,
\qquad
y_{\mathrm G}^\mu=y^\mu,
\label{eq:gaussian_covariates}
\end{equation}
with $\mathbf e^\mu\sim\mathcal N(0,I_N)$ drawn independently for each
sample and held fixed during training. This choice satisfies
Eq.~\eqref{eq:dge_matching_conditions} directly, and the decomposition of
Eqs.~\eqref{eq:dge_teacher} and \eqref{eq:dge_noise} is realized
automatically: the component of $y^\mu$ linearly predictable from
$\boldsymbol\phi_{\mathrm G}^\mu$ plays the role of the teacher, and the
remainder acts as effective noise.

In both cases the GCM and the RFM have the same data-averaged
action at fixed $\boldsymbol\Theta$, and averaging over $\boldsymbol\Theta$ yields the same DMFT
equations. Their response, correlation, teacher alignment, and training and
generalization errors therefore agree throughout training, even when the
Gaussian data share no microscopic structure with the original inputs.
Gaussian equivalence is thus a dynamical law of corresponding states:
microscopically different models are equivalent because they reduce to the
same effective single-site theory.

\section{Laws of Corresponding States}
\label{sec:corresponding_states}

The dynamical Gaussian equivalence discussed in Sec.~\ref{sec:gaussian_equivalence}
is one example of a broader corresponding-state principle: microscopically
different models can share the same effective learning dynamics once their
effective dynamical actions coincide. Here we ask a more general question: when do random feature models with different microscopic parameters, e.g., activation statistics, noise levels, sampling rates, regularization strengths, and aspect ratios, share the same effective learning dynamics?

As in the laws of corresponding states in statistical physics, the answer is obtained by measuring time and observables in their natural units. After the appropriate rescaling, the DMFT equations depend only on a small set of dimensionless control parameters. Models with the same reduced parameters and the same reduced initial variance therefore obey the same reduced DMFT equations. This section derives these reduced variables and the corresponding universal form of the learning dynamics.
\subsection{Natural Scales of the Model Dynamics}

We now identify the natural variables in which the DMFT
equations take a dimensionless form. As in the laws of
corresponding states in statistical physics, we seek units
of time and field amplitude in which the effective action
depends on the microscopic parameters through a small set
of dimensionless combinations. Using the activation variance $\kappa$ and aspect ratio
$\alpha$ defined in Sec.~\ref{sec:model}, we introduce the fraction
of activation variance carried by the linear component,
\begin{equation}
\beta=\frac{\mu_1^2}{\kappa}.
\end{equation}
For the natural amplitude scales below we take
$\psi_1>0$, $\beta>0$, and $F_1^2>0$, so that these
scales are nonzero. The limiting cases in which a scale
vanishes require a different normalization.

The overall prefactor $\psi_2\gamma\kappa/\psi_1$ of the drift term in the effective equation of motion sets the bare rate of the learning dynamics. It is therefore natural to measure time in units of the inverse of this rate,
\begin{equation}
t_0=\frac{\psi_1}{\psi_2\gamma\kappa}
   =\frac{\alpha}{\gamma\kappa},
\qquad
t^*=\frac{t}{t_0}.
\end{equation}
This rescaling separates the bare time scale of learning from the nontrivial relaxation time scales emerging from the collective dynamics.
With this choice, the coefficient of the $(\mathcal H^*)^{-1}$ term in the reduced drift is unity. The sampling rate
$\gamma$, the activation variance $\kappa$, and the number
of samples per feature $1/\alpha$ thus set the time unit
together. If $\ell_2$ regularization is present, the kinetic
term transforms as
$\partial_t+\lambda=t_0^{-1}(\partial_{t^*}+\lambda^*)$,
giving
\begin{equation}
\lambda^*=\lambda t_0
=\frac{\psi_1\lambda}{\psi_2\gamma\kappa}
=\frac{\alpha\lambda}{\gamma\kappa}.
\end{equation}
Since $\lambda^*t^*=\lambda t$, regularization introduces
a time scale $1/\lambda^*$ in reduced units.

The response $R(t,t')$ is dimensionless because it gives the change
in a readout weight at time $t$ per unit change applied at time $t'$,
and the projected response $R_\theta(t,t')$ has the same units
because the Gram matrix $\mathbf G$ is dimensionless. Both are therefore unchanged by the rescaling,
\begin{equation}
R(t,t')=R^*(t^*,t^{\prime *}),
\qquad
R_\theta(t,t')=R_\theta^*(t^*,t^{\prime *}).
\end{equation}
To obtain the scaling of the memory kernel, we substitute
these expressions into
$\mathcal H=\delta+\gamma(\mu_1^2R_\theta+\mu_\star^2R)$.
The identity kernel transforms as
$\delta(t,t')=t_0^{-1}\delta(t^*,t^{\prime *})$.
Using $\gamma\kappa t_0=\alpha$, we obtain
\begin{equation}
\begin{aligned}
\mathcal H(t,t')
&=\frac{1}{t_0}\mathcal H^*(t^*,t^{\prime *}),
\\
\mathcal H^*
&=\delta+\alpha\left[\beta R_\theta^*+(1-\beta)R^*\right].
\end{aligned}
\end{equation}
Thus $\alpha$ sets the overall coefficient of the response
terms in $\mathcal H^*$, while $\beta$ sets their relative
weight.

The teacher-alignment scale follows from its self-consistency
equation [Eq.~\eqref{eq:dmft_alignment}],
\begin{equation}
m(t)
=
\frac{\mu_1^2F_1^2\psi_2\gamma}{\sqrt{\psi_1}}
\int_0^t ds\,R_\theta(t,s)
\int_0^s ds'\,\mathcal H^{-1}(s,s').
\end{equation}
The inverse kernel carries the same factor $t_0^{-1}$
as $\mathcal H$, since their convolution must give the
identity kernel. The two time integrals contribute $t_0^2$,
leaving one factor of $t_0$ in the alignment equation.
It follows that
\begin{equation}
m(t)=m_0m^*(t^*),
\qquad
m_0
=
\frac{\mu_1^2F_1^2\psi_2\gamma}{\sqrt{\psi_1}}\,t_0
=\sqrt{\psi_1}\beta F_1^2.
\end{equation}

The natural scales of the errors and correlations follow
from the generalization error. From Eq.~\eqref{eq:generalization_error}, its time-dependent part is
\begin{equation}
\varepsilon_g(t)-\sigma_y^2
=
\kappa\left[\beta C_\theta(t,t)+(1-\beta)C(t,t)\right]
-2\sqrt{\psi_1}\,m(t).
\end{equation}
The alignment term therefore fixes the error scale
\begin{equation}
\varepsilon_0
=\sqrt{\psi_1}\,m_0
=\psi_1\beta F_1^2 .
\end{equation}
To express the correlation terms in the same units, we
choose $\kappa C_0=\varepsilon_0$. Hence
\begin{equation}
C_0=\frac{\varepsilon_0}{\kappa},
\end{equation}
with
\begin{equation}
C(t,t')=C_0C^*(t^*,t^{\prime *}),
\qquad
C_\theta(t,t')=C_0C_\theta^*(t^*,t^{\prime *}).
\end{equation}
The total label variance in these error units is
\begin{equation}
\Delta_y
=\frac{\sigma_y^2}{\varepsilon_0}
=\frac{\sigma_y^2}{\psi_1\beta F_1^2}.
\label{eq:reduced_label_variance}
\end{equation}

With these definitions, the reduced DMFT equations depend
on the dimensionless parameters
\begin{equation}
\psi_1,\qquad \alpha,\qquad \beta,\qquad
\Delta_y,\qquad \lambda^* ,
\end{equation}
together with the reduced initial variance
$C^*(0,0)=\kappa C(0,0)/\varepsilon_0$.

\begin{figure*}[t]
    \centering
\includegraphics[width=0.8\textwidth]{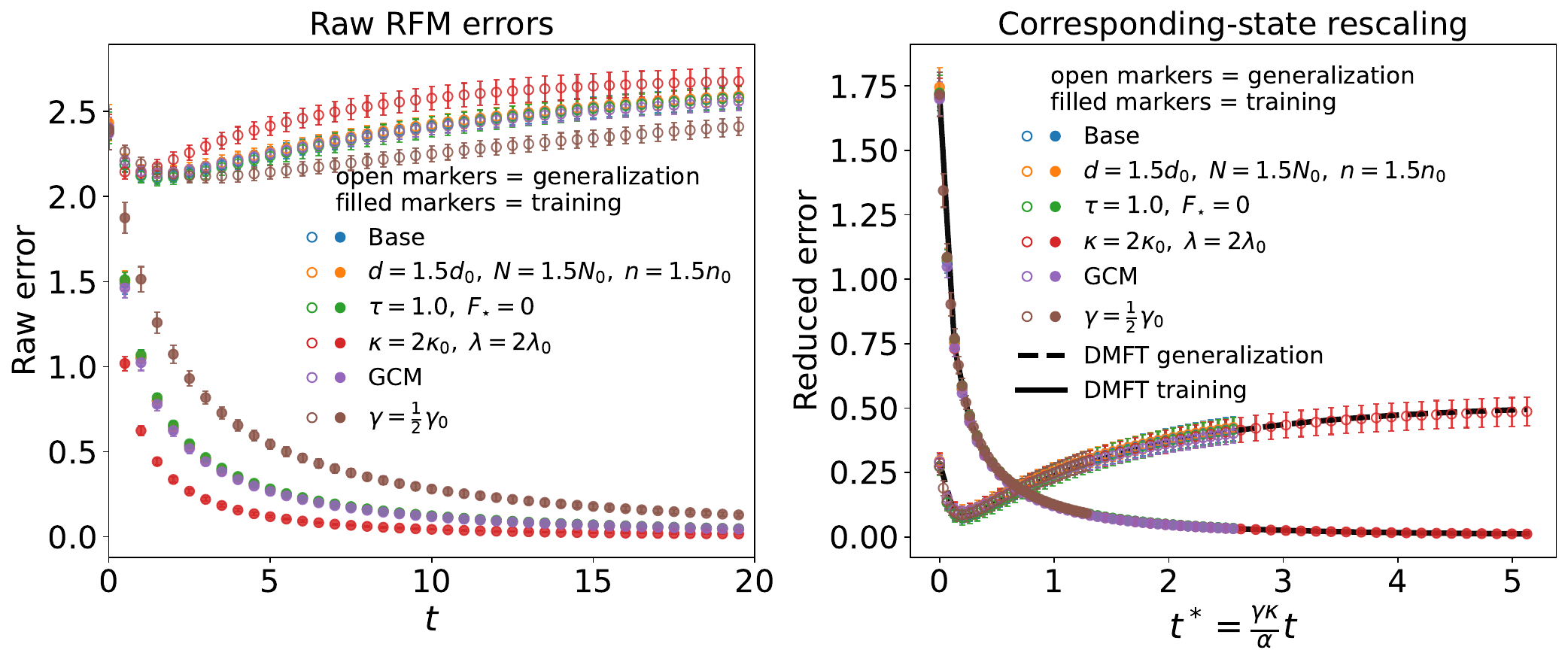}
    \caption{
Corresponding-state collapse of random feature learning dynamics.
Left: raw generalization (open markers) and training (filled markers) errors of RFM
simulations for microscopic models with different parameters. Right: the same
data in reduced variables, with time $t^*=\gamma\kappa t/\alpha$ and errors
$\varepsilon_g^*=(\varepsilon_g-\sigma_y^2)/\varepsilon_0$ and $\varepsilon_{\mathrm{tr}}^*=\varepsilon_{\mathrm{tr}}/\varepsilon_0$, where
$\sigma_y^2=F_1^2+\tau^2+F_\star^2$ and $\varepsilon_0=\psi_1\beta F_1^2$, with $\beta=\mu_1^2/\kappa$. Black
dashed and solid curves are the reduced DMFT predictions for the generalization and
training errors. Despite differences in model parameters, the training errors of all models collapse onto a single universal curve predicted by the theory, and the generalization errors collapse onto a separate one. The base model uses
$(d_0,N_0,n_0)=(2000,3000,1000)$, so $\psi_1=1.5$, $\psi_2=0.5$, $\alpha=3$,
and $\gamma_0=1$; all other parameters are as in Fig.~\ref{fig:dmft_validation}. Each remaining model
changes only the parameters listed in the legend. For $\kappa=2\kappa_0$, with $\kappa_0$ and $\lambda_0$ the base-model values, the
activation is chosen using linear and quadratic Hermite modes,
with $\mu_1^2$ and $\mu_\star^2$ both doubled. For $\gamma=\gamma_0/2$, $\lambda$ is also halved, so that $\lambda^*$ is unchanged. In each model the initial
weight variance is chosen such that the reduced initial variance $C^*(0,0)$
equals that of the base model.
The GCM is defined by
Eq.~\eqref{eq:gaussian_covariates}. Symbols are averages over 20 independent
realizations, and error bars show one standard deviation.
Numerical details are given in the Supplemental Material, Sec.~S6.
}
\label{fig:corresponding_state_collapse}
\end{figure*}

\subsection{Reduced Corresponding-State Equations}

We now write the DMFT equations in the reduced variables defined
above, with products of two-time kernels denoting convolutions over
the intermediate reduced time, as defined after Eq.~\eqref{eq:M_saddle}.

The response function obeys
\begin{equation}
\begin{aligned}
\frac{\partial R^*(t_1^*,t_2^*)}{\partial t_1^*}
&=
\delta(t_1^*,t_2^*)
-\lambda^*R^*(t_1^*,t_2^*)
\\
&\quad-
\left[(\mathcal H^*)^{-1}R^*\right](t_1^*,t_2^*)
\\
&\quad+
\psi_1\beta^2
\left[
(\mathcal H^*)^{-1}R_\theta^*
(\mathcal H^*)^{-1}R^*
\right](t_1^*,t_2^*),
\end{aligned}
\end{equation}
where $\mathcal H^*$ is the reduced memory kernel defined
above. The projected response satisfies
\begin{equation}
R_\theta^*
=
R^*
-
\psi_1\beta\,R^*(\mathcal H^*)^{-1}R_\theta^* .
\label{eq:reduced_projected_response}
\end{equation}
Both response functions obey the same causality condition and
equal-time It\^o convention as in the original dynamics.

The teacher alignment follows from the projected response $R_\theta^*$ and
the memory kernel $\mathcal H^*$,
\begin{equation}
m^*
=
R_\theta^*(\mathcal H^*)^{-1}\mathbf 1,
\end{equation}
where $\mathbf 1(t^*)=1$.

The correlation function evolves according to
\begin{equation}
\begin{aligned}
\frac{\partial C^*(t_1^*,t_2^*)}{\partial t_1^*}
&=
-\lambda^*C^*(t_1^*,t_2^*)
-
\left[(\mathcal H^*)^{-1}C^*\right](t_1^*,t_2^*)
\\
&\quad+
\psi_1\beta^2
\left[
(\mathcal H^*)^{-1}R_\theta^*
(\mathcal H^*)^{-1}C^*
\right](t_1^*,t_2^*)
\\
&\quad+
\left[\Sigma^*(R^*)^\top\right](t_1^*,t_2^*).
\end{aligned}
\end{equation}
Here $\Sigma^*$ is the reduced covariance of the effective noise,
\begin{equation}
\Sigma(t_1,t_2)
=
\frac{C_0}{t_0^2}\,\Sigma^*(t_1^*,t_2^*).
\end{equation}
Its explicit expression is given in the Supplemental Material, Sec.~S4.B.

The equation for the projected correlation $C_\theta^*$ involves
the reduced residual covariance $\Omega^*$ on a training example.
To obtain $\Omega^*$, we first express the residual covariance
$\mathcal E$ on an unseen example in units of $\varepsilon_0$,
\begin{equation}
\begin{aligned}
\mathcal E^*(t_1^*,t_2^*)
&\equiv \frac{\mathcal E(t_1,t_2)}{\varepsilon_0} \\
&= \beta C_\theta^*(t_1^*,t_2^*)
  +(1-\beta)C^*(t_1^*,t_2^*) \\
&\quad -m^*(t_1^*)-m^*(t_2^*)+\Delta_y .
\end{aligned}
\label{eq:reduced_residual_covariance}
\end{equation}
For a training example, the corresponding reduced covariance is
\begin{equation}
\Omega^*\equiv\frac{\Omega}{\varepsilon_0}
=
(\mathcal H^*)^{-1}\mathcal E^*
(\mathcal H^*)^{-\top} .
\end{equation}
Using $\Omega^*$, we can now write the equation for the projected
correlation $C_\theta^*$ entirely in reduced variables,
\begin{equation}
\begin{aligned}
C_\theta^*
={}&
P^*C^*(P^*)^\top
\\
&+
\psi_1\alpha\beta\,
R_\theta^*\Omega^*(R_\theta^*)^\top
+
\psi_1 m^*(m^*)^\top ,
\end{aligned}
\end{equation}
where $P^*=\delta-\psi_1\beta(\mathcal H^*)^{-1}R_\theta^*$ is the reduced form of $P$ in Eq.~\eqref{eq:projection_factors}.

At equal times, the residual covariances $\mathcal E^*$ and
$\Omega^*$ give the generalization and training errors in units
of $\varepsilon_0$, respectively. For the reduced generalization
error, we also subtract the reduced label variance $\Delta_y$ for simplicity, giving
\begin{equation}
\begin{aligned}
\varepsilon_g^*(t^*)
&\equiv
\frac{\varepsilon_g(t)-\sigma_y^2}{\varepsilon_0}
=
\mathcal E^*(t^*,t^*)-\Delta_y
\\
&=
\beta C_\theta^*(t^*,t^*)
+(1-\beta)C^*(t^*,t^*)
-2m^*(t^*).
\end{aligned}
\end{equation}
For the training error, we measure the full mean squared residual
in the same units,
\begin{equation}
\varepsilon_{\mathrm{tr}}^*(t^*)
\equiv
\frac{\varepsilon_{\mathrm{tr}}(t)}{\varepsilon_0}
=
\Omega^*(t^*,t^*).
\end{equation}

The reduced DMFT equations thus depend on the five dimensionless
parameters $\psi_1$, $\alpha$, $\beta$, $\Delta_y$, and
$\lambda^*$. Models with the same values of these parameters
and the same reduced initial variance $C^*(0,0)$ follow the same reduced
learning trajectories. We refer to the set of models
sharing the same reduced DMFT equations as a corresponding-state
class; it is an equivalence class of learning dynamics.
Figure~\ref{fig:corresponding_state_collapse}
tests this prediction for the training and generalization errors.
Although the original learning curves differ, the curves for
each error collapse when plotted in reduced units against $t^*$.

\subsection{Isotropic Gaussian Dynamics in the
Small-\texorpdfstring{$\psi_1$}{psi1} Limit}

We now examine the limit in which the nonlinear random feature
model and the ILRM belong to the same
corresponding-state class. Specifically, we
show that as $\psi_1=N/d\to0$ at fixed $\alpha=N/n$, the reduced
DMFT equations of the random feature model approach those of
the ILRM~\cite{li2026broken}, giving
the two models the same reduced dynamics throughout training.

To see how this reduction occurs, consider the projected-response equation, Eq.~\eqref{eq:reduced_projected_response}, written as $R_\theta^*-R^*=-\psi_1\beta R^*(\mathcal H^*)^{-1}R_\theta^*$.
At fixed finite reduced times, the right-hand side vanishes as
$\psi_1\to0$, so $R_\theta^*$ and $R^*$ coincide in this limit.
Their contributions to the memory kernel then combine to give
\begin{equation}
\mathcal H^*
=
\delta+\alpha\big[\beta R^*+(1-\beta)R^*\big]
=
\delta+\alpha R^* .
\end{equation}
The term proportional to $\psi_1\beta^2$ in the response
equation also vanishes. The remaining equation,
\begin{equation}
\begin{aligned}
\partial_{t_1^*}R^*(t_1^*,t_2^*)
={}&
\delta(t_1^*,t_2^*)
-\lambda^*R^*(t_1^*,t_2^*)
\\
&-\big[(\mathcal H^*)^{-1}R^*\big](t_1^*,t_2^*),
\end{aligned}
\end{equation}
is precisely the reduced response equation for isotropic
Gaussian linear regression~\cite{li2026broken}.

Similarly, the reduced correlation equations simplify in
this limit. Since $\Delta_y\propto\psi_1^{-1}$ at fixed
microscopic parameters, we divide the correlation equations
by $\Delta_y$ before taking the limit. The projected
correlation equation then gives
$(C_\theta^*-C^*)/\Delta_y\to0$. The self-consistency
relations for the residual covariances $\mathcal E^*$ and $\Omega^*$
and the effective noise covariance $\Sigma^*$,
together with the dynamical equation for $C^*/\Delta_y$,
reduce to those of the ILRM
whose effective signal-to-noise ratio vanishes: the linear teacher is fixed,
but the features span only a fraction $\psi_1$ of the input space, so almost the
entire label variance $\sigma_y^2$ acts as label noise (see Supplemental Material, Sec.~S4.C). Thus, for the same reduced initial variance $C^*(0,0)/\Delta_y$,
the two models share the same limiting reduced dynamics
when time and residual covariances are measured in units
of $t_0$ and $\sigma_y^2$, respectively.

The geometry of the random-feature matrix provides
a physical explanation for this reduction of the
DMFT equations. In the Gaussian representation,
the feature covariance at fixed $\boldsymbol\Theta$ is
$\mathbf K=\mu_1^2\mathbf G+\mu_\star^2 I_N$.
At finite $\psi_1=N/d$, the spectrum of $\mathbf G$
has a finite spread, and the input variance depends
on the direction in feature space. As $\psi_1\to0$,
the eigenvalues of $\mathbf G$ concentrate around unity,
and $\mathbf K$ approaches $\kappa I_N$. Since the
projected response $R_\theta$ and correlation $C_\theta$ are obtained by
inserting $\mathbf G$ into their ordinary counterparts,
this restoration of isotropy explains why separate
projected observables are no longer needed in the
limiting DMFT. The geometry that distinguishes the
two models is thereby lost, while the overall
activation variance $\kappa$ can be absorbed into
the natural units of the dynamics. Importantly, this
corresponding-state equivalence emerges at fixed
$\alpha$, without requiring proximity to the
interpolation threshold.

\section{Distinct Dynamics, Shared Critical Universality}
\label{sec:critical_universality}

The corresponding-state scaling developed above and the usual critical scaling
near a phase transition share a common organizing principle: both seek reduced
variables in which microscopic details are absorbed into a small number of
effective parameters. In both cases, systems that differ microscopically may
display the same behavior when expressed in appropriately rescaled variables.
The two notions of universality, however, are fundamentally different in their
domain of validity. Critical scaling is asymptotic, applying near a singular point where irrelevant microscopic details become subleading and the dynamics is governed by a small set of critical variables~\cite{stanley1971,wilson1975,goldenfeld2018lectures}. Corresponding-state scaling, by contrast, establishes a stronger form of equivalence: models governed by the same reduced DMFT equations, with the same reduced initial variance, exhibit identical reduced dynamics beyond the immediate vicinity of a critical point. This distinction raises a natural question: can models that do not admit a common corresponding-state description nevertheless belong to the same critical universality class?

Our calculation reveals a surprising answer.
Despite their distinct architectures and
dynamical mean-field equations, the ILRM and the RFM exhibit the same leading critical
behavior near the interpolation threshold
$\alpha_c=1$. In particular, the
architectural and nonlinear details that
prevent a complete corresponding-state
mapping become
irrelevant to the leading critical
singularity. These differences survive
only through model-dependent amplitude
and time scales, while the critical
exponents and the entire time-dependent
scaling function are identical for these two models.
Thus, the two models belong to the same
critical universality class, even though
their full learning dynamics are not
equivalent.
\subsection{Critical Scaling of the Response Functions}
\label{subsec:critical_response}

The response functions provide a natural starting point for
understanding how critical universality arises in learning
dynamics. We consider a generic RFM with $0<\beta<1$ and
finite $\psi_1>0$, for which the residual nonlinear feature
variance is nonzero. Degenerate cases with a rank-deficient
feature covariance or vanishing amplitude scales are not
covered by the following critical analysis. Away from the interpolation threshold, the response function
of the RFM depends explicitly on the geometry of the
random-feature representation, leading to dynamics that
cannot generally be mapped onto those of the ILRM.
We now examine how these differences manifest themselves
in the vicinity of the interpolation threshold and determine
which aspects of the response survive in the critical limit.

To analyze the critical behavior of the response functions,
we perform a Laplace transform of the reduced dynamical
equations derived above. The closed reduced response equations have no explicit
dependence on absolute time and impose a causal unit jump.
Their retarded solutions therefore depend only on the elapsed reduced time $t_1^*-t_2^*$, and we write $R^*(t^*)$ for $R^*(t_1^*,t_2^*)$ with $t^*=t_1^*-t_2^*$; they vanish for $t^*<0$.
We introduce the unilateral Laplace transform
\begin{equation}
\widetilde R^*(s)
=
\int_0^\infty dt^*\,e^{-st^*}R^*(t^*),
\label{eq:response_laplace_transform}
\end{equation}
and similarly define $\widetilde R_\theta^*(s)$
and $\widetilde{\mathcal H}^*(s)$ for the projected
response and the memory kernel, respectively.
Under the Laplace transform, temporal convolutions
become ordinary products: the transform of
$\int_0^{t^*} dt'\, X(t^*-t')Y(t')$ is
$\widetilde X(s)\widetilde Y(s)$.
The integro-differential equations governing the
response functions thus reduce to algebraic equations
in Laplace space.

For notational convenience, we introduce
\begin{equation}
\epsilon=1-\alpha,
\qquad
z=s+\lambda^*,
\end{equation}
and write
\begin{equation}
r_M(z)=\widetilde R_M^*(z-\lambda^*),
\end{equation}
where $M\in\{\mathrm L,\mathrm R\}$ labels the
ILRM and the RFM, respectively. The reduced time
and regularization strength refer to the natural
units of the corresponding model.

For the ILRM, the Laplace transform of the reduced
response equation yields
\begin{equation}
zr_{\mathrm L}
=
1-\frac{r_{\mathrm L}}
{1+\alpha r_{\mathrm L}},
\label{eq:ilrm_response_laplace}
\end{equation}
which gives a quadratic equation for $r_{\mathrm L}$,
\begin{equation}
\alpha z r_{\mathrm L}^2
+(z+\epsilon)r_{\mathrm L}-1=0.
\label{eq:ilrm_response_polynomial}
\end{equation}

For the RFM, the ordinary and projected response functions
remain coupled. Writing $r=r_{\mathrm R}(z)$, $r_\theta=\widetilde R_\theta^*(s)$, and $\chi=\widetilde{\mathcal H}^*(s)$, all evaluated at $s=z-\lambda^*$, the Laplace-transformed equations read
\begin{equation}
\begin{aligned}
zr
&=
1-\frac{r}{\chi}
+\psi_1\beta^2\frac{r_\theta r}{\chi^2},\\
r_\theta
&=
r-\psi_1\beta\frac{rr_\theta}{\chi},\\
\chi
&=
1+\alpha[\beta r_\theta+(1-\beta)r].
\end{aligned}
\label{eq:rfm_response_laplace}
\end{equation}
Eliminating $r_\theta$ and $\chi$ from
Eq.~\eqref{eq:rfm_response_laplace} gives
\begin{equation}
\frac{1}{\chi}=\epsilon+\alpha zr,
\qquad
\frac{r_\theta}{r}
=\frac{1}{1+\psi_1\beta r/\chi}.
\label{eq:rfm_response_identities}
\end{equation}
Substituting these identities into the memory-kernel
equation yields the closed quartic equation
\begin{equation}
\begin{aligned}
0={}&
\psi_1\beta(1-\beta)
(\alpha zr^2+\epsilon r)^2\\
&+(1-\psi_1\beta)(\alpha zr^2+\epsilon r)-1\\
&+zr\left[1+\psi_1\beta
(\alpha zr^2+\epsilon r)\right].
\end{aligned}
\label{eq:rfm_response_polynomial}
\end{equation}
The higher-order terms arise from the coupling
to the projected response and encode the geometry
of the random-feature representation. In the limit
$\psi_1\to0$, this equation reduces to the quadratic
equation of the ILRM. At finite $\psi_1$ and generic
$\beta$, however, the RFM equation has a distinct
algebraic structure.

We first consider the response at the interpolation
threshold, $\epsilon=0$. For the ILRM, the dominant
balance in Eq.~\eqref{eq:ilrm_response_polynomial}
as $z\to0^+$ is $zr_{\mathrm L}^2\sim1$.
For the RFM, at $\alpha=1$, the quartic equation
becomes
\begin{equation}
\begin{aligned}
0={}&\psi_1\beta(1-\beta)z^2r^4
+\psi_1\beta z^2r^3\\
&+(1-\psi_1\beta)zr^2+zr-1.
\end{aligned}
\end{equation}
For finite $\psi_1>0$ and $0<\beta<1$, the
constant term cannot be balanced if $zr^2\to0$,
whereas the positive quartic term dominates if
$zr^2\to\infty$. A consistent critical balance
therefore requires $zr^2=O(1)$, with a finite,
nonzero limit. Both models consequently exhibit
the same square-root singularity, $r_M\propto z^{-1/2}$.

We next consider the joint limit $\epsilon\to0$ and
$z\to0$, in which the departure from interpolation competes
with the critical frequency dependence.
The dominant balance in the ILRM equation requires
\begin{equation}
|\epsilon|r_{\mathrm L}=O(1),
\qquad
zr_{\mathrm L}^2=O(1).
\end{equation}
An analogous dominant-balance analysis of the RFM
equation yields the same critical crossover scales
(see Supplemental Material, Sec.~S5.A),
\begin{equation}
{
z=O(\epsilon^2),
\qquad
r_M=O(|\epsilon|^{-1}).
}
\label{eq:critical_response_scales}
\end{equation}
These scales define the joint critical limit in which
the crossover between critical and off-critical dynamics
is resolved.

In Eq.~\eqref{eq:rfm_response_polynomial},
the combination $\alpha zr^2+\epsilon r$ remains
of order unity under this scaling, whereas
$zr=O(|\epsilon|)$. Thus, the final line of the
quartic equation is asymptotically subleading,
and the leading equation becomes
\begin{equation}
\begin{aligned}
0\simeq{}&
\psi_1\beta(1-\beta)
\left(\alpha zr^2+\epsilon r\right)^2\\
&+(1-\psi_1\beta)
\left(\alpha zr^2+\epsilon r\right)-1.
\end{aligned}
\label{eq:rfm_critical_factorization}
\end{equation}
Thus, although several additional terms survive at
leading order, they enter only through the same
combination $\alpha zr^2+\epsilon r$ that governs
the critical response of the ILRM.
The physical branch of
Eq.~\eqref{eq:rfm_critical_factorization} consequently
satisfies
\begin{equation}
\alpha zr_{\mathrm R}^2
+\epsilon r_{\mathrm R}
\simeq g_{\mathrm R},
\label{eq:rfm_critical_response}
\end{equation}
where $g_{\mathrm R}$ is the positive solution of
\begin{equation}
\psi_1\beta(1-\beta)g_{\mathrm R}^2
+(1-\psi_1\beta)g_{\mathrm R}-1=0.
\label{eq:critical_response_amplitude}
\end{equation}
Explicitly,
\begin{equation}
g_{\mathrm R}=
\frac{2}{
1-\psi_1\beta+
\sqrt{(1-\psi_1\beta)^2+
4\psi_1\beta(1-\beta)}
}.
\label{eq:critical_response_amplitude_solution}
\end{equation}

The leading critical response equations of the two
models can therefore be expressed in the common form
\begin{equation}
\alpha zr_M^2+\epsilon r_M\simeq g_M,
\label{eq:common_critical_response}
\end{equation}
where $g_{\mathrm L}=1$ and $g_{\mathrm R}$ is given by
Eq.~\eqref{eq:critical_response_amplitude_solution}.
The dependence on the random-feature geometry and
activation statistics is now entirely contained in
the single model-dependent coefficient $g_M$, which we call the time metric factor, since it rescales the time of the critical response.

Selecting the physical branch of
Eq.~\eqref{eq:common_critical_response} gives
\begin{equation}
r_M(z)\simeq
\frac{\sqrt{\epsilon^2+4\alpha g_Mz}-\epsilon}
{2\alpha z}.
\label{eq:universal_critical_response_function}
\end{equation}
Equivalently, the critical response functions of the
two models are related by
\begin{equation}
r_{\mathrm R}(z,\epsilon)
\simeq
g_{\mathrm R}
r_{\mathrm L}(g_{\mathrm R}z,\epsilon).
\label{eq:critical_response_mapping}
\end{equation}
This mapping holds asymptotically in the joint critical
limit, with $z/\epsilon^2$ held fixed, even though no
such mapping exists between the full response equations
of the two models at generic finite $\psi_1$.

The common critical scaling of the response functions
illustrates how microscopic differences can cease to
distinguish dynamical systems at criticality.
Some of the additional terms generated by the
random-feature geometry vanish under critical
rescaling, while those that survive combine into
a model-dependent time metric factor $g_{\mathrm R}$ without introducing
a new scaling variable or modifying the universal
response function.
The critical limit thus establishes an equivalence
that is absent at the level of the full reduced
dynamics.

\subsection{Critical Scaling of the Generalization Error}
\label{subsec:critical_generalization_error}

The common critical scaling of the response functions does not, by
itself, establish universality of the generalization error. Whereas
the response describes the relaxation of perturbations, the
generalization error also depends on the fluctuations of the trained
weights, measured by the correlation $C^*$, and on their alignment
$m^*$ with the teacher. In particular, the RFM involves an additional
contribution from the projected correlation $C_\theta^*$. We now
examine how these contributions enter the leading critical behavior
of the generalization error.

Our strategy parallels the response analysis. We write the exact
Laplace-space error kernel of each model as a ratio,
$\widetilde{\mathcal E}_M^*=\mathcal N_M/\Lambda_M$. In the joint
critical limit, the denominators $\Lambda_M$ reduce to a common
response-dependent form, while the numerators reduce to
$D_M^*/(s_1s_2)$ with a single model-dependent amplitude $D_M^*$.
Consequently, the leading error kernels of the two models have the
same functional form and differ only by a rescaling of time and of
the error amplitude. This common form fixes the critical exponents and
the time-dependent scaling function of the generalization error for
both models, and, since it depends on $\epsilon$ only through
$\epsilon^2$, also implies the same behavior on both sides of the
interpolation threshold.

We work with the reduced residual covariance
$\mathcal E_M^*(t_1^*,t_2^*)$, whose equal-time value gives the
generalization error $\varepsilon_{g,M}$,
\begin{equation}
\varepsilon_{g,\mathrm L}(t)
=\tau_{\mathrm L}^2\mathcal E_{\mathrm L}^*(t^*,t^*),
\qquad
\varepsilon_{g,\mathrm R}(t)
=\varepsilon_0\mathcal E_{\mathrm R}^*(t^*,t^*).
\end{equation}
For the RFM, $\mathcal E_{\mathrm R}^*$ is given by
Eq.~\eqref{eq:reduced_residual_covariance}; for the ILRM, the error
unit is the label-noise variance $\tau_{\mathrm L}^2$. The finite subtraction $\Delta_y$ in the
reduced RFM error, $\varepsilon_{g,\mathrm R}^*=\mathcal E_{\mathrm R}^*
-\Delta_y$, does not affect the leading critical singularity.
Since the error kernels depend on both time arguments independently,
we use the double Laplace transform
\begin{equation}
\widetilde{\mathcal E}_M^*(s_1,s_2)
=\int_0^\infty\!\!dt_1^*\!\int_0^\infty\!\!dt_2^*\,
e^{-s_1t_1^*-s_2t_2^*}
\mathcal E_M^*(t_1^*,t_2^*),
\label{eq:generalization_error_double_laplace}
\end{equation}
and write $z_i=s_i+\lambda^*$ and
$r_i=r_M(z_i)=\widetilde R_M^*(s_i)$, $i=1,2$.

\textit{Exact error kernels.---}
For the ILRM, the double Laplace transform of the reduced error
equation (see Supplemental Material, Sec.~S5.B) gives
\begin{equation}
\widetilde{\mathcal E}_{\mathrm L}^*
=\frac{\mathcal N_{\mathrm L}}{\Lambda_{\mathrm L}},
\qquad
\mathcal N_{\mathrm L}
=\frac{1}{s_1s_2}
+\Big(v_0^*+v_{\mathrm T}^*\frac{z_1z_2}{s_1s_2}\Big)r_1r_2 .
\label{eq:ilrm_error_laplace_exact}
\end{equation}
The three terms of $\mathcal N_{\mathrm L}$ are, in order, the
label-noise term $1/(s_1s_2)$, the initial-weight term
$v_0^*r_1r_2$, and the teacher term
$v_{\mathrm T}^*z_1z_2r_1r_2/(s_1s_2)$, where $v_0^*$ and
$v_{\mathrm T}^*$ are the reduced variances of the initial student
weights and of the teacher weights. The label-noise term has unit
coefficient because $\tau_{\mathrm L}^2$ is the error unit. The denominator
$\Lambda_{\mathrm L}$ describes the self-consistent feedback of the
training residuals,
$\Lambda_{\mathrm L}=1-\alpha r_1r_2/[(1+\alpha r_1)(1+\alpha r_2)]$.
Since Eq.~\eqref{eq:ilrm_response_laplace} gives
$r_{\mathrm L}/(1+\alpha r_{\mathrm L})=1-zr_{\mathrm L}$, it equals
exactly
\begin{equation}
\Lambda_{\mathrm L}
=\epsilon+\alpha(z_1r_1+z_2r_2)-\alpha z_1z_2r_1r_2 .
\label{eq:ilrm_error_denominator}
\end{equation}

For the RFM, the readout correlation $C^*$ and the projected correlation $C_\theta^*$ remain coupled.
With the shorthand $\chi_i=\widetilde{\mathcal H}^*(s_i)$ and
$r_{\theta,i}=\widetilde R_\theta^*(s_i)$, the reduced teacher alignment
$m^*$ gives $\widetilde m_i^*=r_{\theta,i}/(s_i\chi_i)$. Transforming
the equations for $C^*$, $C_\theta^*$, and $\mathcal E_{\mathrm R}^*$
and eliminating the two correlations (see Supplemental Material,
Sec.~S5.B) yields
$\widetilde{\mathcal E}_{\mathrm R}^*
=\mathcal N_{\mathrm R}/\Lambda_{\mathrm R}$, with
\begin{equation}
\begin{aligned}
\mathcal N_{\mathrm R}
={}&\frac{\Delta_y}{s_1s_2}
-\frac{\widetilde m_1^*}{s_2}
-\frac{\widetilde m_2^*}{s_1}
+\psi_1\beta\widetilde m_1^*\widetilde m_2^*\\
&+\frac{\Gamma_{12}}{1-\Pi_{12}}
\left[C^*(0,0)r_1r_2+\widetilde m_1^*\widetilde m_2^*\right],\\
\Lambda_{\mathrm R}
={}&1-\alpha\Pi_{12}
-\frac{\alpha\Gamma_{12}^2r_1r_2}{(1-\Pi_{12})\chi_1\chi_2},
\end{aligned}
\label{eq:rfm_error_laplace_exact}
\end{equation}
where
\begin{equation}
\Gamma_{12}=1-\beta+\beta\frac{r_{\theta,1}r_{\theta,2}}{r_1r_2},
\qquad
\Pi_{12}=\psi_1\beta^2\frac{r_{\theta,1}r_{\theta,2}}{\chi_1\chi_2}.
\end{equation}
The response equations imply the exact identities
$1-\Pi_{12}-\Gamma_{12}r_i/\chi_i=z_ir_i$, with which the denominator
takes the same form as for the ILRM,
\begin{equation}
\Lambda_{\mathrm R}
=\epsilon+\alpha(z_1r_1+z_2r_2)
-\frac{\alpha z_1z_2r_1r_2}{1-\Pi_{12}} .
\label{eq:rfm_error_denominator}
\end{equation}
The random-feature geometry thus enters the denominator only through
the factor $(1-\Pi_{12})^{-1}$ in the final term. Although the RFM involves
the additional projected observables $C_\theta^*$ and $R_\theta^*$, its
error kernel is expressed in terms of the responses $r_i$,
$r_{\theta,i}$, the memory kernel $\chi_i$, and the reduced parameters
alone.

\textit{Critical limit.---}
In the joint critical limit of Sec.~\ref{subsec:critical_response},
$s_i,\lambda^*=O(\epsilon^2)$ and $r_i=O(|\epsilon|^{-1})$, with
$s_i/\epsilon^2$ fixed and positive, so that $z_ir_i=O(|\epsilon|)$.
By Eqs.~\eqref{eq:rfm_response_identities} and
\eqref{eq:rfm_critical_response},
$r_i/\chi_i=\epsilon r_i+\alpha z_ir_i^2\to g_{\mathrm R}$, and the RFM
building blocks approach finite limits,
\begin{equation}
\begin{aligned}
\frac{r_{\theta,i}}{r_i}
&\to\frac{1}{1+\psi_1\beta g_{\mathrm R}},
\qquad
s_i\widetilde m_i^*
\to\frac{g_{\mathrm R}}{1+\psi_1\beta g_{\mathrm R}},\\
1-\Pi_{12}
&\to g_{\mathrm R}\left[1-\beta
+\frac{\beta}{(1+\psi_1\beta g_{\mathrm R})^2}\right]>0,\\
\frac{\Gamma_{12}}{1-\Pi_{12}}
&\to\frac{1}{g_{\mathrm R}} .
\end{aligned}
\label{eq:rfm_critical_projected_quantities}
\end{equation}

Since $z_1z_2r_1r_2=O(\epsilon^2)$ while $1-\Pi_{12}$ remains finite,
the final terms of Eqs.~\eqref{eq:ilrm_error_denominator} and
\eqref{eq:rfm_error_denominator} are subleading compared with the
$O(|\epsilon|)$ terms. Both denominators reduce to
\begin{equation}
\Lambda_M\simeq\epsilon+\alpha(z_1r_1+z_2r_2).
\label{eq:common_critical_error_denominator}
\end{equation}

For the ILRM, the label-noise term $1/(s_1s_2)=O(\epsilon^{-4})$
dominates the initial-weight and teacher-weight contributions, which
are $O(\epsilon^{-2})$, so $\mathcal N_{\mathrm L}\simeq1/(s_1s_2)$.
For the RFM, the initial-correlation term $C^*(0,0)r_1r_2$ is
likewise $O(\epsilon^{-2})$, while the remaining terms are
$O(\epsilon^{-4})$. Substituting
Eq.~\eqref{eq:rfm_critical_projected_quantities} gives
\begin{equation}
\begin{aligned}
s_1s_2\mathcal N_{\mathrm R}
&\to\Delta_y
-\frac{2g_{\mathrm R}}{1+\psi_1\beta g_{\mathrm R}}
+\frac{\psi_1\beta g_{\mathrm R}^2+g_{\mathrm R}}
{(1+\psi_1\beta g_{\mathrm R})^2}\\
&=\Delta_y-\frac{g_{\mathrm R}}{1+\psi_1\beta g_{\mathrm R}}
\equiv D_{\mathrm R}^* ,
\end{aligned}
\label{eq:critical_effective_noise}
\end{equation}
which we call the error amplitude. Using Eq.~\eqref{eq:reduced_label_variance} and
$\sigma_y^2=F_1^2+F_\star^2+\tau^2$ gives
\begin{equation}
\begin{aligned}
D_{\mathrm R}^*
&=\frac{1}{\psi_1\beta F_1^2}
\left[\sigma_y^2-F_1^2\frac{\psi_1\beta g_{\mathrm R}}
{1+\psi_1\beta g_{\mathrm R}}\right]\\
&=\frac{1}{\psi_1\beta F_1^2}
\left[\tau^2+F_\star^2+\frac{F_1^2}{1+\psi_1\beta g_{\mathrm R}}\right],
\end{aligned}
\label{eq:critical_effective_noise_physical}
\end{equation}
which is manifestly positive. Both
numerators thus take the form
$\mathcal N_M\simeq D_M^*/(s_1s_2)$, with $D_{\mathrm L}^*=1$. In the
critical limit, the projected correlation $C_\theta^*$ and the teacher
alignment $m^*$ therefore change only the value of
$D_{\mathrm R}^*$, not the dependence on $s_1$ and $s_2$; they set the
height of the critical error curve but not its shape.

\textit{Common critical kernel.---}
Combining the leading numerators and denominators, and substituting
the critical response of
Eq.~\eqref{eq:universal_critical_response_function},
$\alpha z_ir_i=(\sqrt{\epsilon^2+4\alpha g_Mz_i}-\epsilon)/2$, we obtain
\begin{equation}
\widetilde{\mathcal E}_M^*(s_1,s_2)
\simeq
\frac{2D_M^*}{
s_1s_2\left[\sqrt{\epsilon^2+4\alpha g_Mz_1}
+\sqrt{\epsilon^2+4\alpha g_Mz_2}\right]}.
\label{eq:common_critical_error_kernel}
\end{equation}
The microscopic model now enters only through the time metric factor
$g_M$ and the error amplitude $D_M^*$. Moreover, the explicit $\epsilon$ in $\Lambda_M$
cancels against the $-\epsilon$ in each response, so the leading
kernel depends on $\epsilon$ only through $\epsilon^2$. Thus, although
the critical response $r_M$ distinguishes the two sides of the
threshold through the sign of $\epsilon$, the leading error kernel
$\widetilde{\mathcal E}_M^*$ does not; this is the origin of the
identical scaling on both sides of interpolation. The double inverse
Laplace transform of Eq.~\eqref{eq:common_critical_error_kernel},
carried out below, yields a universal time-dependent scaling function
shared by both models.

\subsection{Universal Scaling Function and Critical Exponents}
\label{subsec:universal_critical_scaling}

Having established the common critical form of the
generalization-error kernels, we now derive their
time dependence and characterize the resulting
critical behavior. We first consider the unregularized
case, $\lambda^*=0$, and set $\alpha=\alpha_c=1$
in nonsingular prefactors, while retaining the
dependence on $\epsilon=1-\alpha$.

\textit{Scaling function.---}
Equation~\eqref{eq:common_critical_error_kernel}
then becomes
\begin{equation}
\widetilde{\mathcal E}_M^*(s_1,s_2)
\simeq
\frac{2D_M^*}{
s_1s_2
\left[
\sqrt{\epsilon^2+4g_Ms_1}
+
\sqrt{\epsilon^2+4g_Ms_2}
\right]
}.
\label{eq:unregularized_critical_error_kernel}
\end{equation}
Here $g_M$ and $D_M^*$ are the time metric factor and the error amplitude
determined in the preceding subsections.
To express the critical dynamics in a model-independent
form, we use the characteristic crossover time
\begin{equation}
t_{\mathrm c,M}^*=\frac{4g_M}{\epsilon^2},
\label{eq:critical_crossover_time}
\end{equation}
to define the dimensionless Laplace variables and
their conjugate times,
\begin{equation}
\bar s_i=t_{\mathrm c,M}^*s_i,
\qquad
u_i=\frac{t_i^*}{t_{\mathrm c,M}^*},
\qquad i=1,2.
\label{eq:critical_similarity_variables}
\end{equation}
Substituting these variables into
Eq.~\eqref{eq:unregularized_critical_error_kernel},
we obtain
\begin{equation}
\widetilde{\mathcal E}_M^*(s_1,s_2)
\simeq
\frac{D_M^*}{|\epsilon|}
(t_{\mathrm c,M}^*)^2
\widetilde{\mathcal F}(\bar s_1,\bar s_2),
\end{equation}
where
\begin{equation}
\widetilde{\mathcal F}(\bar s_1,\bar s_2)
=
\frac{2}{
\bar s_1\bar s_2
\left[
\sqrt{1+\bar s_1}+\sqrt{1+\bar s_2}
\right]
}.
\label{eq:universal_two_time_scaling_kernel}
\end{equation}
All explicit dependence on the model parameters
has been absorbed into the amplitude and time
scales. The remaining dimensionless kernel is
identical for the two models.

The time-domain scaling function can be obtained
analytically by inverting
Eq.~\eqref{eq:universal_two_time_scaling_kernel}.
Using the double Laplace transform identity
\begin{equation}
\begin{aligned}
&\int_0^\infty\!\!du_1\!\int_0^\infty\!\!du_2\,
e^{-\bar s_1u_1-\bar s_2u_2}\,
\frac{e^{-(u_1+u_2)}}{\sqrt{\pi}(u_1+u_2)^{3/2}}\\
&\qquad=\frac{2}{\sqrt{1+\bar s_1}+\sqrt{1+\bar s_2}},
\end{aligned}
\label{eq:critical_inverse_laplace_identity}
\end{equation}
and noting that multiplication by
$1/(\bar s_1\bar s_2)$ in Laplace space corresponds
to integration over both time variables, we find
\begin{equation}
\mathcal F(u_1,u_2)
=
\frac{1}{\sqrt{\pi}}
\int_0^{u_1}dv_1
\int_0^{u_2}dv_2\,
\frac{
e^{-(v_1+v_2)}
}{
(v_1+v_2)^{3/2}
}.
\label{eq:universal_two_time_scaling_function}
\end{equation}
The two-time error kernel therefore satisfies
\begin{equation}
\mathcal E_M^*(t_1^*,t_2^*)
\simeq
\frac{D_M^*}{|\epsilon|}
\mathcal F\left(
\frac{t_1^*}{t_{\mathrm c,M}^*},
\frac{t_2^*}{t_{\mathrm c,M}^*}
\right).
\label{eq:universal_two_time_error_scaling}
\end{equation}

Taking the equal-time limit gives the universal
scaling function for the generalization error,
\begin{equation}
\mathcal F(u)
\equiv
\mathcal F(u,u)
=
\frac{1}{\sqrt{\pi}}
\int_0^u dv_1
\int_0^u dv_2\,
\frac{
e^{-(v_1+v_2)}
}{
(v_1+v_2)^{3/2}
}.
\end{equation}
Introducing $v=v_1+v_2$ allows us to reduce
the double integral to
\begin{equation}
\begin{aligned}
\mathcal F(u)
={}&
\frac{1}{\sqrt{\pi}}
\int_0^u dv\,\frac{e^{-v}}{\sqrt v}\\
&+
\frac{1}{\sqrt{\pi}}
\int_u^{2u}dv\,
\frac{(2u-v)e^{-v}}{v^{3/2}}.
\end{aligned}
\end{equation}
Evaluating these integrals, we obtain
\begin{equation}
\begin{aligned}
\mathcal F(u)
={}&
\frac{
4\sqrt{u}e^{-u}
-2\sqrt{2u}e^{-2u}
}{\sqrt{\pi}}\\
&+2(1+2u)\operatorname{erf}(\sqrt u)\\
&-(1+4u)\operatorname{erf}(\sqrt{2u}).
\end{aligned}
\label{eq:critical_similarity_function_main}
\end{equation}
Its limiting behaviors are
\begin{equation}
\mathcal F(u)\sim
\begin{cases}
\displaystyle
\frac{4(2-\sqrt{2})}{\sqrt{\pi}}\sqrt{u},
&u\to0,\\[6pt]
1,&u\to\infty.
\end{cases}
\label{eq:critical_similarity_asymptotics}
\end{equation}

Consequently, the full reduced residual covariances
at equal times obey the same leading scaling form,
\begin{equation}
{
\mathcal E_M^*(t^*,t^*)
\simeq
\frac{D_M^*}{|\epsilon|}
\mathcal F\left(
\frac{\epsilon^2t^*}{4g_M}
\right).
}
\label{eq:unregularized_critical_scaling}
\end{equation}
Importantly, this scaling form is not introduced
as a phenomenological ansatz but follows directly
from the asymptotic reduction of the distinct
dynamical mean-field equations. Both the scaling
function and the model-dependent metric factors
are determined analytically.
In the language of intermediate asymptotics,
Eq.~\eqref{eq:unregularized_critical_scaling} is a similarity
solution of the DMFT equations, and $\mathcal F$ is the
corresponding scaling function~\cite{barenblatt1996scaling,goldenfeld2018lectures}.

\textit{Critical exponents.---}
The asymptotic behavior of $\mathcal F$ determines
three critical exponents, defined by
\begin{equation}
\begin{aligned}
\mathcal E_M^*(\infty,\infty)
&\sim|\epsilon|^{-p},\\
t_{\mathrm c,M}^*
&\sim|\epsilon|^{-q},\\
\left.\mathcal E_M^*(t^*,t^*)\right|_{\alpha=1}
&\sim(t^*)^\omega.
\end{aligned}
\label{eq:critical_exponent_definitions}
\end{equation}
Here $p$ characterizes the divergence of the
stationary generalization error, $q$ describes
the divergence of the characteristic crossover
time, and $\omega$ governs the temporal growth
of the generalization error at criticality.

Taking the small-$u$ limit within the long-time
critical scaling regime, Eq.~\eqref{eq:critical_similarity_asymptotics}
gives
\begin{equation}
\begin{aligned}
\mathcal E_M^*(t^*,t^*)
&\sim
\frac{D_M^*}{|\epsilon|}
\frac{4(2-\sqrt{2})}{\sqrt{\pi}}
\sqrt{\frac{\epsilon^2t^*}{4g_M}}\\
&=
\frac{2(2-\sqrt{2})D_M^*}
{\sqrt{\pi g_M}}
\sqrt{t^*}.
\end{aligned}
\label{eq:critical_error_growth}
\end{equation}
The generalization error thus grows algebraically
at criticality, with exponent $\omega=1/2$.
Although the growth exponent is universal,
the coefficient of $\sqrt{t^*}$ depends on both
the error amplitude $D_M^*$ and the time metric factor $g_M$.

Away from the interpolation threshold, the
crossover from algebraic growth to the stationary
regime occurs when $u=O(1)$.
Equation~\eqref{eq:critical_crossover_time} then
gives $q=2$.
In the long-time limit, $\mathcal F(u)\to1$,
and the generalization error approaches
\begin{equation}
\mathcal E_M^*(\infty,\infty)
\simeq
\frac{D_M^*}{|\epsilon|},
\label{eq:critical_stationary_error}
\end{equation}
yielding the stationary divergence exponent $p=1$.
The two models thus share the critical exponents
\begin{equation}
p=1,\qquad
q=2,\qquad
\omega=\frac12.
\label{eq:critical_exponents_common}
\end{equation}
These exponents have a transparent spectral origin. In both
models the dynamics near interpolation is controlled by the
lower edge of the empirical feature covariance spectrum,
which for Marchenko--Pastur-type spectra~\cite{marchenko1967distribution} closes as
$\epsilon^2/4$. The slowest relaxation
time therefore diverges as $\epsilon^{-2}$
($q=2$), while the noise variance amplified by the near-zero
modes diverges as $|\epsilon|^{-1}$ ($p=1$). The symmetry of
the leading behavior under $\epsilon\to-\epsilon$ reflects the
duality between the nonzero spectra of the feature Gram matrix
and the sample Gram matrix under the exchange of features and
samples. The random-feature geometry reshapes the bulk of the
spectrum but not the structure of this edge, which is why it
enters only through the time metric factor $g_M$ and the error amplitude $D_M^*$.
Conversely, models whose feature spectra extend to zero, such
as those with power-law spectra, or whose feature covariance
is rank-deficient ($\beta=1$ with $\psi_1\ge1$), are not expected to belong to
this class.

These exponents are not independent.
More generally, suppressing the finite model-dependent
metric factors, a dynamical scaling form
\begin{equation}
\mathcal E_M^*(t^*,t^*;\epsilon)
\sim
|\epsilon|^{-p}
\mathcal F(|\epsilon|^qt^*)
\end{equation}
with $\mathcal F(u)\sim u^\omega$ as $u\to0$
implies
\begin{equation}
\mathcal E_M^*(t^*,t^*;\epsilon)
\sim
|\epsilon|^{q\omega-p}(t^*)^\omega.
\end{equation}
The existence of a finite, nonzero amplitude
for the critical growth law therefore requires
the scaling relation
\begin{equation}
{p=q\omega.}
\label{eq:critical_exponent_scaling_relation}
\end{equation}
Our analytically determined exponents satisfy
this relation.

\textit{Amplitude ratio.---}
Universality extends beyond the critical exponents
to the amplitude ratio across the interpolation
threshold. In physical error units, we define the
stationary amplitudes $D_-$ and $D_+$ for either
model by
\begin{equation}
\varepsilon_{g,M}(\infty)
\sim
\begin{cases}
D_-|\epsilon|^{-p},&\alpha<1,\\
D_+|\epsilon|^{-p},&\alpha>1.
\end{cases}
\label{eq:critical_amplitude_definition}
\end{equation}
Since the leading reduced error kernel is invariant
under $\epsilon\to-\epsilon$, both branches have
the same limiting reduced amplitude. Restoring the physical error unit multiplies both amplitudes by the same factor, provided the remaining control parameters approach the same limiting values and the leading amplitudes are nonzero. We thus obtain
\begin{equation}
\left(\frac{D_+}{D_-}\right)_{\mathrm L}
=
\left(\frac{D_+}{D_-}\right)_{\mathrm R}
=1.
\label{eq:critical_amplitude_ratio}
\end{equation}
The leading time-dependent scaling function
$\mathcal F$ is likewise identical on both sides of the
interpolation threshold.

The critical equivalence between the ILRM and
the RFM is therefore considerably stronger than
the equality of their critical exponents alone.
Despite their distinct reduced dynamical
equations, the two models share the entire
leading time-dependent scaling function and
the amplitude ratio across the interpolation
threshold. Their microscopic differences
determine the nonuniversal metric factors
$D_M^*$ and $g_M$, but do not alter the
leading critical scaling function.
\subsection{Regularization as a Relevant Perturbation}
\label{subsec:critical_regularization}

We now examine how regularization modifies the
critical dynamics established above.
In the absence of regularization, the distance
from the interpolation threshold determines both
the divergence of the stationary generalization
error $\mathcal E_M^*(\infty,\infty)$ and the characteristic crossover time $t_{\mathrm c,M}^*$.
A nonzero regularization strength introduces
an additional relaxation scale that competes
with the intrinsic critical dynamics.

Returning to Eq.~\eqref{eq:common_critical_error_kernel}
and retaining $\lambda^*$ in the joint critical
limit, with $\alpha=1$ in nonsingular prefactors,
we find that regularization enters the
leading error kernel through the replacement
$\epsilon^2\to\epsilon^2+4g_M\lambda^*$.
It therefore changes the characteristic crossover
time in Eq.~\eqref{eq:critical_crossover_time} to
\begin{equation}
t_{\mathrm c,M}^*
=\frac{4g_M}{\epsilon^2+4g_M\lambda^*}.
\label{eq:regularized_critical_crossover_time}
\end{equation}
Equivalently,
\begin{equation}
\frac{1}{t_{\mathrm c,M}^*}
=\frac{\epsilon^2}{4g_M}+\lambda^*.
\label{eq:critical_additive_relaxation_rate}
\end{equation}
Regularization thus introduces an additive
relaxation rate that limits the divergence of
the critical time scale.

Using the same rescaled Laplace and time variables
as in Eq.~\eqref{eq:critical_similarity_variables},
now with the regularized crossover time,
we recover precisely the same dimensionless
kernel in Eq.~\eqref{eq:universal_two_time_scaling_kernel}.
Consequently,
\begin{equation}
\begin{aligned}
\mathcal E_M^*(t^*,t^*)
&\simeq
\frac{D_M^*}{\sqrt{\epsilon^2+4g_M\lambda^*}}
\mathcal F\left(\frac{t^*}{t_{\mathrm c,M}^*}\right).
\end{aligned}
\label{eq:critical_common_ge_time}
\end{equation}
Weak regularization modifies the characteristic
amplitude and time scales without introducing
a new time-dependent scaling function. The dominant
balance extends to the regularization-dominated limit:
when $s_i=O(\epsilon^2+4g_M\lambda^*)$ and
$\epsilon^2+4g_M\lambda^*\to0$, the responses scale
as $(\epsilon^2+4g_M\lambda^*)^{-1/2}$ for fixed positive
rescaled frequencies. The previously discarded terms
remain subleading, including at $\epsilon=0$.

The two perturbations are compared through the
dimensionless ratio $4g_M\lambda^*/\epsilon^2$.
For $4g_M\lambda^*\ll\epsilon^2$, the departure
from interpolation dominates and the unregularized
scaling solution is recovered. For
$4g_M\lambda^*\gg\epsilon^2$, regularization
dominates and cuts off the critical singularity.
In particular, for $\epsilon\ne0$, the stationary
error satisfies the universal crossover law
\begin{equation}
\frac{|\epsilon|\mathcal E_M^*(\infty,\infty)}{D_M^*}
\simeq
\left(1+\frac{4g_M\lambda^*}{\epsilon^2}\right)^{-1/2}.
\label{eq:stationary_regularization_scaling}
\end{equation}
The right-hand side approaches unity in the first
regime and decreases as
$(4g_M\lambda^*/\epsilon^2)^{-1/2}$ in the second.

At the interpolation threshold, $\epsilon=0$,
Eq.~\eqref{eq:critical_common_ge_time} reduces to
\begin{equation}
\mathcal E_M^*(t^*,t^*)
\simeq
\frac{D_M^*}{2\sqrt{g_M\lambda^*}}
\mathcal F(\lambda^*t^*).
\label{eq:regularized_dynamics_at_criticality}
\end{equation}
Within the long-time critical scaling regime,
for $\lambda^*t^*\ll1$, the error retains
the unregularized $\sqrt{t^*}$ growth law
in Eq.~\eqref{eq:critical_error_growth}.
For $\lambda^*t^*\gg1$, this algebraic growth
is cut off, and the generalization error
approaches a finite stationary value.
The corresponding time and error scales are
\begin{equation}
\begin{aligned}
t_{\mathrm c,M}^*
&=(\lambda^*)^{-1},\\
\mathcal E_M^*(\infty,\infty)
&\simeq
\frac{D_M^*}{2\sqrt{g_M\lambda^*}}.
\end{aligned}
\label{eq:regularization_cutoff_at_criticality}
\end{equation}
Hence, at the interpolation threshold,
regularization controls both the saturation
time and the magnitude of the stationary
generalization error.

The scaling solution also reveals the relative
scaling dimensions of the two perturbations
away from criticality.
Specifically, Eq.~\eqref{eq:critical_common_ge_time}
satisfies the generalized homogeneity relation
\begin{equation}
\begin{aligned}
&\mathcal E_M^*(bt^*,bt^*;b^{-1/2}\epsilon,b^{-1}\lambda^*)\\
&\qquad\simeq
b^{1/2}
\mathcal E_M^*(t^*,t^*;\epsilon,\lambda^*).
\end{aligned}
\label{eq:critical_generalized_homogeneity}
\end{equation}
Thus, relative to the time rescaling, the
distance from interpolation and regularization
have scaling dimensions $1/2$ and $1$,
respectively. Their ratio gives the crossover
exponent $1/(1/2)=2$,
consistent with the crossover variable
$\lambda^*/\epsilon^2$ identified above.

In the language of renormalization-group
scaling, both the distance from interpolation
and regularization act as relevant perturbations
that drive the dynamics away from criticality.
The random-feature geometry, by contrast,
does not introduce an additional independent
scaling variable into the leading critical
generalization-error dynamics.
Its effects are absorbed into the nonuniversal
metric factors.

The common critical behavior of the ILRM and
the RFM therefore extends beyond the
unregularized singularity to the entire
weak-regularization crossover described by
Eqs.~\eqref{eq:critical_common_ge_time}
and \eqref{eq:stationary_regularization_scaling}.
\subsection{Numerical Tests of Critical Universality}
\label{subsec:numerical_critical_universality}

We now test the analytical predictions through
numerical simulations of the RFM near the
interpolation threshold.
To connect the critical scaling solutions
with the simulations, we first restore the
physical time and generalization-error scales.
We use the natural time unit $t_0$
defined above, with $t^*=t/t_0$ and
$\lambda^*=\lambda t_0$. For the ILRM,
$t_0=\alpha/\gamma$, whereas for the RFM,
$t_0=\alpha/(\gamma\kappa)$.
The physical errors follow from the equal-time residual
covariances in units of $\tau_{\mathrm L}^2$ and $\varepsilon_0$
for the ILRM and RFM, respectively.

\begin{figure*}[t]
    \centering
\includegraphics[width=0.70\textwidth]{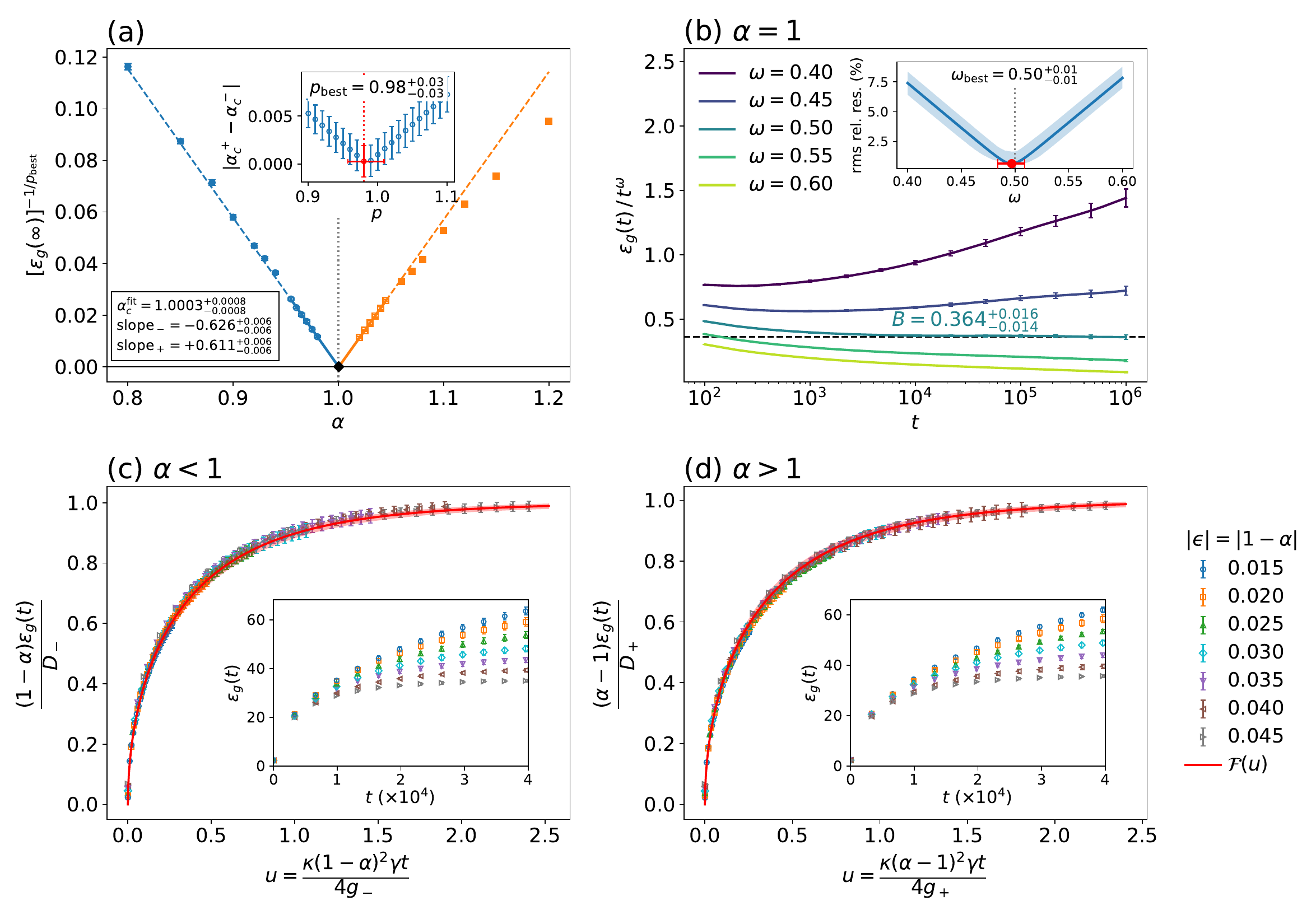}
    \caption{
\textbf{Critical behavior of the RFM near the interpolation threshold $\alpha_c=N/n=1$.}
(a) $[\varepsilon_g(\infty)]^{-1/p_{\rm best}}$ versus $\alpha$, with linear fits on both sides of the transition (open symbols: $0.955\le\alpha\le0.98$ and $1.02\le\alpha\le1.045$; filled symbols are excluded from the fits). The extrapolated critical point is $\alpha_c^{\rm fit}=1.0003\pm0.0008$. The listed slopes are from separate fits of $1/\varepsilon_g(\infty)$ versus $|\alpha-1|$ through the origin, over the same windows, and give $D_\pm=1/|\mathrm{slope}_\pm|$. Inset: $|\alpha_c^+-\alpha_c^-|$ (the difference between the extrapolated critical points on the two branches) versus $p$, minimized at $p_{\rm best}=0.98\pm0.03$.
For $\alpha\neq1$, simulations terminate upon reaching stationarity, defined by two consecutive relative changes below $2\times10^{-4}$ between windows of length $2\times10^4$. The stationary error $\varepsilon_g(\infty)$ is averaged over the final two windows.
(b) $\varepsilon_g(t)/t^\omega$ at $\alpha=1$ up to $t=10^6$, with $\omega_{\rm best}=0.50\pm0.01$ and critical growth coefficient $B=0.364^{+0.016}_{-0.014}$ for $\varepsilon_g(t)\sim B\sqrt{t}$ (dashed line). Inset: Root-mean-square relative residual from fitting $\varepsilon_g(t)$ to $c_0+c_1t^\omega$ over $10^3\le t\le10^6$. The shaded band denotes the 68\% bootstrap interval from 20 independent runs. The red point marks the minimum, and the dotted line marks $\omega=1/2$.
(c), (d) Scaling collapse for $\alpha<1$ and $\alpha>1$, respectively, for the values of $|\epsilon|=|1-\alpha|$ listed in the legend, compared with the scaling function $\mathcal F(u)$ (red curve; shaded band: $68\%$ bootstrap confidence interval).  The band reflects the
statistical uncertainty of the fitted constants $D_\pm$ and $g_\pm$,
estimated by resampling the independent runs. The scaling factors are $D_- = 1.597^{+0.014}_{-0.015}$, $D_+ = 1.636^{+0.016}_{-0.015}$. $g_\pm=4(2-\sqrt2)^2D_\pm^2\gamma\kappa/(\pi B^2)$, giving
$g_- = 1.661^{+0.147}_{-0.138}$ and $g_+ = 1.742^{+0.149}_{-0.149}$. Insets: unscaled $\varepsilon_g(t)$.
Parameters: $d=10^4$, $n=5000$, $N=\alpha n$, $\sigma=\tanh$, $F_1^2=1$, $F_\star^2=\tau^2=0.5$, $\gamma=0.5$, learning rate $\eta=0.1$, and $\lambda=0$; the nonlinear residual of the target is the same as in Fig.~\ref{fig:dmft_validation}. The generalization error is evaluated on $10^4$ test samples and averaged over $20$ independent realizations. Error bars indicate bootstrap standard deviations across realizations.
The fitting procedures are described in the Supplemental Material, Sec.~S6.
}
    \label{fig:rfm_critical_scaling}
\end{figure*}

For the unregularized dynamics considered in
the simulations, setting $\alpha=1$ in
nonsingular prefactors gives
\begin{equation}
\begin{aligned}
\varepsilon_{g,\mathrm L}(t)
&\simeq
\frac{\tau_{\mathrm L}^2}{|\epsilon|}
\mathcal F\left(
\frac{\gamma\epsilon^2t}{4}
\right),\\
\varepsilon_{g,\mathrm R}(t)
&\simeq
\frac{\varepsilon_0D_{\mathrm R}^*}{|\epsilon|}
\mathcal F\left(
\frac{\gamma\kappa\epsilon^2t}
{4g_{\mathrm R}}
\right).
\end{aligned}
\label{eq:physical_critical_scaling}
\end{equation}
These expressions provide quantitative predictions
for the critical exponents, the full temporal
crossover, and the nonuniversal metric factors
in physical units.

\textit{Stationary divergence.---}
We first examine the divergence of the stationary
generalization error as the interpolation threshold
is approached.
Figure~\ref{fig:rfm_critical_scaling}(a) shows
the stationary error on both sides of the
transition.
Fitting the critical behavior gives
\begin{equation}
p=0.98\pm0.03,
\end{equation}
with an extrapolated critical point
\begin{equation}
\alpha_c^{\rm fit}=1.0003\pm0.0008.
\end{equation}
Both estimates are consistent with the analytical
predictions $p=1$ and $\alpha_c=1$.
Deviations from the leading critical scaling
become apparent farther from the interpolation
threshold, particularly on the over-parameterized
side, where the asymptotic scaling regime
is noticeably narrower.

\textit{Critical growth.---}
An independent test of the critical dynamics
is provided by the temporal growth of the
generalization error at $\alpha=1$.
As shown in Fig.~\ref{fig:rfm_critical_scaling}(b),
the generalization error follows an algebraic
growth law over several decades in training time,
with the measured exponent
\begin{equation}
\omega=0.50\pm0.01,
\end{equation}
in agreement with the theoretical prediction
$\omega=1/2$.

Beyond the growth exponent, the theory also
determines the coefficient of the critical
growth law.
From Eq.~\eqref{eq:physical_critical_scaling}
and the small-argument behavior of $\mathcal F$,
we obtain
\begin{equation}
\varepsilon_{g,\mathrm R}(t)
\sim B^{\rm th}\sqrt{t},
\end{equation}
where
\begin{equation}
B^{\rm th}
=
\frac{4(2-\sqrt{2})}{\sqrt{\pi}}
\varepsilon_0D_{\mathrm R}^*
\sqrt{\frac{\gamma\kappa}{4g_{\mathrm R}}}
\simeq 0.351.
\label{eq:critical_growth_amplitude_prediction}
\end{equation}
The numerical estimate,
\begin{equation}
B=0.364^{+0.016}_{-0.014},
\end{equation}
agrees with the analytical prediction within
the reported uncertainty.
This agreement tests not only the universal
growth exponent but also the combination of
nonuniversal metric factors that determines
the critical temporal growth.

\textit{Scaling collapse.---}
A more stringent test of critical universality
is provided by the full time-dependent
generalization error away from the
interpolation threshold.
Using the stationary amplitudes $D_\pm$
defined in Eq.~\eqref{eq:critical_amplitude_definition}
and the corresponding estimates $g_\pm$ of
the RFM time metric factor $g_{\mathrm R}$,
we examine
the scaling collapse
\begin{equation}
\frac{|\epsilon|\varepsilon_{g,\mathrm R}(t)}{D_\pm}
\simeq
\mathcal F\left(
\frac{\gamma\kappa\epsilon^2t}{4g_\pm}
\right).
\label{eq:rfm_critical_collapse}
\end{equation}
Here the subscripts $-$ and $+$ refer to
the under- and over-parameterized regimes,
respectively.

Figures~\ref{fig:rfm_critical_scaling}(c)
and \ref{fig:rfm_critical_scaling}(d) show
the rescaled learning trajectories on both
sides of the interpolation threshold.
Although the original trajectories differ
substantially in their stationary errors
and characteristic time scales, the
rescaled trajectories approach the same
analytically derived function $\mathcal F$.
In particular, the collapse captures the
entire crossover from the critical
$\sqrt{t}$ growth to the stationary regime,
rather than only the limiting power laws.
The time rescaling employed here also
provides a consistency test of the predicted
exponent $q=2$.

The metric factors entering
Eq.~\eqref{eq:rfm_critical_collapse}
are not arbitrary parameters.
Our theory predicts the same values on
both sides of the transition, determined directly by the
microscopic model parameters.
For the $\tanh$ activation and
$\psi_1=1/2$ at the interpolation threshold considered here,
\begin{equation}
D_\pm^{\rm th}=\varepsilon_0D_{\mathrm R}^*\simeq1.559,
\qquad
g_\pm^{\rm th}=g_{\mathrm R}\simeq1.696.
\label{eq:rfm_critical_metric_predictions}
\end{equation}

The numerical estimates of the stationary
amplitudes are
\begin{equation}
\begin{aligned}
D_-&=1.597^{+0.014}_{-0.015},\\
D_+&=1.636^{+0.016}_{-0.015},
\end{aligned}
\end{equation}
corresponding to relative deviations of
$2.4\%$ and $4.9\%$ from the theoretical
prediction, respectively.

The time-rescaling factors can be inferred
from the stationary amplitudes and the
measured critical growth coefficient.
The small-argument behavior of the scaling
function implies
\begin{equation}
g_\pm
=
\frac{4(2-\sqrt{2})^2D_\pm^2\gamma\kappa}
{\pi B^2}.
\label{eq:numerical_time_metric_factor}
\end{equation}
Using the numerical estimates of $D_\pm$
and $B$ gives
\begin{equation}
\begin{aligned}
g_-&=1.661^{+0.147}_{-0.138},\\
g_+&=1.742^{+0.149}_{-0.149},
\end{aligned}
\end{equation}
both consistent with the analytical value
within their reported uncertainties.

The remaining discrepancies in the
stationary amplitudes, particularly on the
over-parameterized side, exceed the
statistical uncertainties estimated by
bootstrap resampling.
These discrepancies may reflect finite-size,
finite-time, or subleading corrections to
the asymptotic critical scaling.
Near interpolation, finite-size corrections
are controlled by $|N-n|=n|\epsilon|$, which
ranges from $75$ to $225$ in our simulations;
the expected relative fluctuations of the
spectral edge, of order
$(n|\epsilon|)^{-2/3}\approx3$--$6\%$, are
comparable to the observed deviations.
Nevertheless, the agreement between the
analytical predictions and numerical
estimates demonstrates that the theory
accounts quantitatively for the
nonuniversal amplitude and time scales,
in addition to the universal critical
behavior.

\textit{Amplitude ratio.---}
Finally, the numerical amplitudes give
\begin{equation}
\frac{D_+}{D_-}
=
1.024^{+0.015}_{-0.013},
\end{equation}
which is close to the universal prediction
$D_+/D_-=1$, although the small residual
deviation is not accounted for by the
reported statistical uncertainties alone.
Together with the collapse onto the same
function $\mathcal F$ on both sides of
interpolation, these results support
the predicted symmetry of the leading
critical generalization-error dynamics.

Taken together, the analytical and numerical results establish two distinct levels of universality in
learning dynamics. At finite $\psi_1$, the reduced equations of the RFM
differ from those of the ILRM, which contain no $\psi_1$, and the two models
admit no common corresponding-state description. Near interpolation, however, they share the critical
exponents, the full time-dependent scaling function, the amplitude
ratio, and the weak-regularization crossover; the random-feature
structure affects only the nonuniversal metric factors and the
corrections to scaling.

\section{Discussion}
\label{sec:discussion}

In this work, we developed a dynamical mean-field theory for multi-pass
SGD training of nonlinear random feature models. Averaging the dynamical
partition function over the data and the random features reduces the
learning dynamics to closed self-consistent equations for the response
$R$, the correlation $C$, their projections $R_\theta$ and $C_\theta$ onto
the random-feature directions, and the teacher alignment $m$, which
determine the training and generalization errors at all times. With time
and errors measured in their natural units [Sec.~\ref{sec:corresponding_states}], these equations depend on the
microscopic parameters only through five dimensionless combinations,
$\psi_1$, $\alpha$, $\beta$, $\Delta_y$, and $\lambda^*$, together with
the reduced initial variance; models that share them follow identical
reduced learning trajectories (Fig.~\ref{fig:corresponding_state_collapse}), and dynamical Gaussian
equivalence is the special case in which the data enter only through
matched covariances. Near the interpolation threshold, a dominant-balance
analysis of the Laplace-space equations showed that the quartic response
equation of the RFM reduces to the same quadratic form as that of the ILRM
[Eq.~\eqref{eq:common_critical_response}], and that the generalization error
of both models collapses onto the same closed-form scaling function
$\mathcal F$ [Eq.~\eqref{eq:critical_similarity_function_main}], with universal exponents $p=1$, $q=2$, and
$\omega=1/2$, amplitude ratio $D_+/D_-=1$, and regularization entering as
a relevant perturbation through $\lambda^*/\epsilon^2$. All microscopic
differences between the two models are absorbed into two nonuniversal
metric factors, $g_M$ and $D_M^*$, which we computed analytically and
confirmed numerically to within a few percent.

Our results suggest that the natural
coordinates of learning dynamics need
not be the microscopic parameters in
which a model is defined. In the random
feature model, width, sample size,
activation statistics, label noise,
sampling rate, and regularization enter
as distinct microscopic parameters,
yet the dynamical partition function
reorganizes them into a smaller set of
dimensionless control parameters.
When these reduced parameters coincide,
different microscopic realizations
follow the same corresponding-state
dynamics once time and errors are measured
in natural units.
This establishes a stronger notion of
dynamical equivalence than agreement
in asymptotic performance: models
can share not only their final
generalization errors, but also
their entire learning trajectories, including the
weight correlations, the teacher alignment, and the gap
between training and generalization errors.

A complementary form of universality
emerges near the interpolation threshold.
Our asymptotic
dominant-balance analysis, carried out in the spirit of the
renormalization group (RG), shows that the distance
from interpolation, $\epsilon=1-\alpha$,
and regularization act as relevant
perturbations that control the crossover
away from criticality, whereas the additional random-feature
terms either become subleading or
renormalize the nonuniversal metric
factors. Under critical rescaling,
the subleading contributions decay
relative to the common leading dynamics,
producing corrections to scaling.
This demonstrates how microscopic
differences that remain important
away from criticality become
irrelevant to the leading singular dynamics,
placing otherwise distinct learning
models in the same critical
universality class.

Together, these results reveal a hierarchy of universality
in learning dynamics. Corresponding-state equivalence is exact and
global: it holds at all times and for any value of the control
parameters, but only for models governed by the same reduced
equations. Critical universality is asymptotic and local: it holds
only near the interpolation threshold and at long times, but it
extends to models whose reduced equations differ. The first
classification is therefore strictly finer than the second, since a
single critical universality class can contain several distinct
corresponding-state classes, as the RFM and the ILRM illustrate. The
RG picture connects the two levels: the microscopic differences that
separate corresponding-state classes act as irrelevant perturbations
near the critical point.

This perspective also has implications
for training and model comparison.
A change in a microscopic hyperparameter
does not uniquely determine the
resulting dynamics; what matters is
how it changes the reduced control
parameters. Variations in width,
sampling rate, activation statistics,
noise strength, or regularization
can compensate one another when
they preserve the corresponding-state
variables, leaving the dimensionless
learning trajectory unchanged.
Conversely, changing these reduced
parameters can alter the effective
learning time scale, the weight correlations, and the gap
between training and generalization errors.
Corresponding-state scaling thus
provides a principled framework
for transferring learning behavior
across model sizes and data regimes.
Critical scaling, in turn, predicts behavior that does not
depend on these details at all: near interpolation, the generalization
error of any model in this class diverges as $|\epsilon|^{-1}$, grows as
$\sqrt{t}$ at the threshold, and saturates only after a time that
diverges as $\epsilon^{-2}$, while a regularization strength
$\lambda^*\gtrsim\epsilon^2/(4g_M)$ suffices to cut off the divergence.
These ideas could also make knowledge distillation, in which a small
network is trained on the outputs of a large one~\cite{hinton2015distilling},
more systematic. The large network can supply cleaner labels and additional
training examples, which lower $\Delta_y$ and $\alpha$ for the small network.
The reduced equations would then predict how a given small network learns.
Near the interpolation threshold, where label noise is amplified as
$|\epsilon|^{-1}$, cleaner labels would give the largest reduction in error.
Testing this picture requires including the trained large network in
the DMFT, building on solvable models of
distillation~\cite{saglietti2022solvable,ildiz2025high}.

Our analysis relies on the
high-dimensional limit, Gaussian inputs, fixed random features, and
the squared loss. Within this setting, the critical class identified
here is controlled by the square-root closing of the lower spectral
edge; models whose feature spectra extend to zero, such as those with
power-law spectra, are expected to belong to different universality
classes. At finite size, the deviations observed near interpolation
call for a finite-size scaling analysis in the variable $n|\epsilon|$.
Extending this
framework beyond quenched random
features to feature-learning neural
networks will require identifying
the natural control parameters
associated with evolving
representations and determining
whether their additional degrees
of freedom preserve or modify
the critical universality class.

\section*{Data Availability}
The code used to solve the DMFT equations and to perform the simulations, together with the data underlying the figures, is available at \url{https://github.com/Chan-Li/learning-dynamics-universality}.

\section*{AI Use Disclosure}

We acknowledge the use of Claude Opus 5.5 and Opus
5.6 (Anthropic) for assistance with preparing and editing
the draft, writing the plotting code for the schematic in Fig.~\ref{fig:schematic}, and preparing the repository code. The analytical calculations in Sec.~\ref{subsec:numerical_critical_universality} that compared the critical universal scaling functions from numerics to analytical calculation required human-directed AI assistance, and were subsequently validated by hand.  The
authors take full responsibility for the scientific content
and results presented in this work.

\bibliography{rfs_main}

\clearpage
\onecolumngrid

\setcounter{figure}{0}
\renewcommand{\thefigure}{S\arabic{figure}}
\setcounter{equation}{0}
\renewcommand{\theequation}{S\arabic{equation}}
\setcounter{secnumdepth}{3} 
\renewcommand{\thesection}{S\arabic{section}}
\renewcommand{\thesubsection}{\thesection.\Alph{subsection}}
\renewcommand{\thesubsubsection}{\thesubsection.\arabic{subsubsection}}
\makeatletter\renewcommand{\p@subsection}{}\renewcommand{\p@subsubsection}{}\makeatother

\makeatletter
\def\@seccntformat#1{\csname the#1\endcsname\quad}
\makeatother
\setcounter{table}{0}
\setcounter{section}{0}
\makeatletter
\renewcommand{\theHsection}{S\arabic{section}}
\renewcommand{\theHequation}{S\arabic{equation}}
\renewcommand{\theHfigure}{S\arabic{figure}}
\renewcommand{\theHtable}{S\arabic{table}}
\makeatother

\phantomsection
\pdfbookmark[0]{Supplemental Material}{supplement}
\begin{center}
{\large\bfseries Supplemental Material for\\
\textit{Universality and Equivalence Classes in Machine Learning Dynamics}\par}
\vspace{1em}
Chan Li$^{1}$ and Nigel Goldenfeld$^{1,2}$\par
\vspace{0.5em}
{\small\itshape
$^{1}$Department of Physics, University of California San Diego, 9500 Gilman Drive, La Jolla, California 92093, USA\\
$^{2}$Hal\i c\i o\u{g}lu Data Science Institute, University of California San Diego, 9500 Gilman Drive, La Jolla, California 92093, USA\par}
\end{center}
\begin{quote}
\small
This Supplemental Material provides the technical derivations underlying
the main text. Section~S1 defines the model and constructs the dynamical
partition function for multi-pass SGD training. Section~S2 performs the
quenched average over the data and the random features and derives the
saddle-point equations. Section~S3 presents the resulting effective
single-site dynamics, the closed DMFT equations, and the training and
generalization errors. Section~S4 identifies the natural scales of the
dynamics, derives the reduced corresponding-state equations, and analyzes their
small-$\psi_1$ limit. Section~S5
analyzes the critical behavior near the interpolation threshold: the
response functions, the generalization-error kernels, the scaling
function, and the effect of regularization. Section~S6 describes the numerical
solution of the DMFT equations, the finite-size simulations, and the analysis of the
critical simulations.
\end{quote}

\addtocontents{toc}{\string\tocshowsm}
\tableofcontents

\section{Model and Dynamical Partition Function}
\label{sm:model}

\subsection{Model Setting}

We consider a nonlinear random feature model trained on a dataset
$\{(\mathbf{x}^{\mu},y^{\mu})\}_{\mu=1}^{n}$, where
$\mathbf{x}^{\mu}\in \mathbb{R}^{d}$ are independent high-dimensional
inputs and $y^{\mu}$ are generated from a teacher function. The random
feature model takes the form
\begin{equation}
    f(\mathbf{x}^{\mu},t)
    =
    \frac{1}{\sqrt{N}}
    \sum_{k=1}^{N}
    a_k(t)\,
    \sigma\left(
        \frac{\langle \boldsymbol{\theta}_k,\mathbf{x}^{\mu}\rangle}
        {\sqrt{d}}
    \right),
\end{equation}
where $\boldsymbol{\theta}_k\in\mathbb{R}^{d}$ are quenched random feature
vectors, $a_k(t)$ are the trainable readout weights, and $\sigma$ is the
activation function. The inputs are drawn independently as
$\mathbf x^\mu\sim\mathcal N(0,I_d)$, and the feature directions
$\boldsymbol\theta_k$ are drawn independently from $\mathcal N(0,I_d)$ and held
fixed during training. Throughout this Supplemental Material, we use the
proportional high-dimensional limit
\begin{equation}
    d,N,n\to\infty,
    \qquad
    \psi_1=\frac{N}{d},
    \qquad
    \psi_2=\frac{n}{d},
    \qquad
    \alpha=\frac{\psi_1}{\psi_2}=\frac{N}{n},
\end{equation}
with $\psi_1$ and $\psi_2$ fixed.

The labels are generated as
\begin{equation}
    y^{\mu}
    =
    f^{\mathrm{tar}}(\mathbf{x}^{\mu})+\zeta^{\mu}
    =
    \frac{1}{\sqrt{d}}\langle \boldsymbol{\beta}_\star,\mathbf{x}^{\mu}\rangle
    +
    f^{\mathrm{NL}}(\mathbf{x}^{\mu})
    +
    \zeta^{\mu},
\end{equation}
where $\boldsymbol{\beta}_\star$ defines the linear signal and
$f^{\mathrm{NL}}$ denotes the nonlinear component of the teacher. We assume that the linear signal has a well-defined high-dimensional limit,
\begin{equation}
    \frac{1}{d}\|\boldsymbol{\beta}_\star\|^2 \to F_1^2 .
\end{equation}
The nonlinear component of the teacher is taken to be centered, isotropic, and
orthogonal to all linear observables:
\begin{equation}
    \mathbb{E}\left[f^{\mathrm{NL}}(\mathbf{x})\right]=0,
    \qquad
    \mathbb{E}\left[
        x_i f^{\mathrm{NL}}(\mathbf{x})
    \right]=0 ,
    \qquad
    i=1,\ldots,d .
\end{equation}
Its covariance depends only on the overlap between two inputs,
\begin{equation}
    \mathbb{E}\left[
        f^{\mathrm{NL}}(\mathbf{x}^{\mu})
        f^{\mathrm{NL}}(\mathbf{x}^{\nu})
    \right]
    =
    V^{\mathrm{NL}}\left(
        \frac{
        \langle \mathbf{x}^{\mu},\mathbf{x}^{\nu}\rangle
        }{d}
    \right).
\end{equation}
In particular, the diagonal part gives the variance of the nonlinear teacher,
\begin{equation}
    V^{\mathrm{NL}}(1)
    =
    \mathbb{E}\left[
        f^{\mathrm{NL}}(\mathbf{x})^2
    \right]
    \to F_\star^2 .
\end{equation}
For independent high-dimensional samples, the off-diagonal overlaps
$\langle \mathbf{x}^{\mu},\mathbf{x}^{\nu}\rangle/d$ are small for
$\mu\neq \nu$. In the present analysis, we keep only the diagonal contribution
of this covariance, namely
\begin{equation}
    \mathbb{E}\left[
        f^{\mathrm{NL}}(\mathbf{x}^{\mu})
        f^{\mathrm{NL}}(\mathbf{x}^{\nu})
    \right]
    \simeq
    F_\star^2 \delta_{\mu\nu}.
\end{equation}
Thus the nonlinear component contributes as an effective sample-wise noise in
the dynamical mean-field theory.

The additive label noise satisfies
\begin{equation}
    \mathbb{E}[\zeta^{\mu}]=0,
    \qquad
    \mathbb{E}[\zeta^{\mu}\zeta^{\nu}]
    =
    \tau^2 \delta_{\mu\nu}.
\end{equation}
Combining the nonlinear teacher component and the additive noise, we define
\begin{equation}
    \tilde{\zeta}^{\mu}
    =
    f^{\mathrm{NL}}(\mathbf{x}^{\mu})
    +
    \zeta^{\mu},
\end{equation}
whose covariance is, under the diagonal approximation,
\begin{equation}
    \mathbb{E}\left[
        \tilde{\zeta}^{\mu}
        \tilde{\zeta}^{\nu}
    \right]
    =
    \left(F_\star^2+\tau^2\right)\delta_{\mu\nu}.
\end{equation}
Thus the nonlinear part of the teacher acts as an effective noise, and at
the level of the linear signal observed by the random features the effective
teacher is
\begin{equation}
    y^{\mu}
    =
    \frac{1}{\sqrt{d}}\langle \boldsymbol{\beta}_\star,\mathbf{x}^{\mu}\rangle
    +
    \tilde{\zeta}^{\mu}.
    \label{sm:eq:effective_teacher}
\end{equation}
The total label variance is $\sigma_y^2=F_1^2+F_\star^2+\tau^2$.

The readout weights are trained by stochastic gradient descent on the
regularized square loss. We represent minibatch sampling by stochastic
indicators $\gamma^{\mu}(t)\in\{0,1\}$, where $\gamma^{\mu}(t)=1$ if sample $\mu$ is
selected at time $t$ and $\gamma^{\mu}(t)=0$ otherwise. The continuous-time
dynamics are written as
\begin{equation}
    \partial_t a_k(t)
    =
    \sum_{\mu=1}^{n}
    \gamma^{\mu}(t)
    \left[
        y^{\mu}
        -
        \frac{1}{\sqrt{N}}
        \sum_{l=1}^{N}
        a_l(t)
        \sigma\left(
            \frac{
            \langle \boldsymbol{\theta}_l,\mathbf{x}^{\mu}\rangle}
            {\sqrt{d}}
        \right)
    \right]
    \frac{1}{\sqrt{N}}
    \sigma\left(
        \frac{
        \langle \boldsymbol{\theta}_k,\mathbf{x}^{\mu}\rangle}
        {\sqrt{d}}
    \right)
    -
    \lambda a_k(t).
    \label{sm:eq:sgd}
\end{equation}
Here $\lambda$ is the strength of the $\ell_2$ regularization. The full-batch
gradient descent is recovered by setting $\gamma^{\mu}(t)=1$ for all $\mu$ and $t$.

Finally, the activation function enters the theory only through its low-order
Gaussian statistics. For simplicity we take centered activations,
$\mathbb E[\sigma(z)]=0$ for $z\sim\mathcal{N}(0,1)$, and define
\begin{equation}
    \mu_1=\mathbb{E}[z\sigma(z)],
    \qquad
    \mu_\star^2
    =
    \mathbb{E}[\sigma(z)^2]-\mu_1^2,
    \qquad
    \kappa=\mu_1^2+\mu_\star^2.
\end{equation}
The parameter $\mu_1$ measures the projection of the random feature onto the
linear signal, while $\mu_\star^2$ measures the variance of the orthogonal
nonlinear component of the feature map.
The initial readout weights $a_k(0)$ are centered, independent of the
training data and the random-feature directions, and have a finite second
moment $\mathbb E[a_k(0)^2]=C(0,0)$.

\subsection{Dynamical Partition Function}

We now construct the dynamical partition function associated with the
stochastic gradient dynamics of the random feature model. In this subsection,
we first set the regularization strength to zero, $\lambda=0$, and reintroduce
it later as an additional linear damping term.

Setting $\lambda=0$ in Eq.~\eqref{sm:eq:sgd} and using the effective label
representation of Eq.~\eqref{sm:eq:effective_teacher}, the Martin--Siggia--Rose dynamical action is
\begin{equation}
\begin{aligned}
S_{\mathrm{dyn}}
=
\sum_{k=1}^{N}
\int_0^\infty dt\,
i\hat a_k(t)
\bigg\{
    -\partial_t a_k(t)
    +
    \sum_{\mu=1}^{n}
    \gamma^\mu(t)
    \left[
        y^\mu
        -
        \frac{1}{\sqrt{N}}
        \sum_{l=1}^{N}
        a_l(t)
        \sigma\left(
            \frac{
            \langle \boldsymbol{\theta}_l,\mathbf{x}^{\mu}\rangle}
            {\sqrt d}
        \right)
    \right]
    \frac{1}{\sqrt{N}}
    \sigma\left(
        \frac{
        \langle \boldsymbol{\theta}_k,\mathbf{x}^{\mu}\rangle}
        {\sqrt d}
    \right)
\bigg\}.
\end{aligned}
\end{equation}
Equivalently, defining the sample-dependent fields
\begin{equation}
\begin{aligned}
    h^\mu(t)
    &=
    \frac{1}{\sqrt{N}}
    \sum_{k=1}^{N}
    a_k(t)
    \sigma\left(
        \frac{
        \langle \boldsymbol{\theta}_k,\mathbf{x}^{\mu}\rangle}
        {\sqrt d}
    \right),
    \\
    \hat h^\mu(t)
    &=
    \frac{1}{\sqrt{N}}
    \sum_{k=1}^{N}
    i\hat a_k(t)
    \sigma\left(
        \frac{
        \langle \boldsymbol{\theta}_k,\mathbf{x}^{\mu}\rangle}
        {\sqrt d}
    \right),
\end{aligned}
\end{equation}
the action can be written compactly as
\begin{equation}
\begin{aligned}
S_{\mathrm{dyn}}
=
\sum_{k=1}^{N}
\int_0^\infty dt\,
i\hat a_k(t)
\left[-\partial_t a_k(t)\right]
+
\sum_{\mu=1}^{n}
\int_0^\infty dt\,
\gamma^\mu(t)
\left[
    y^\mu-h^\mu(t)
\right]
\hat h^\mu(t).
\end{aligned}
\end{equation}

The corresponding dynamical partition function is
\begin{equation}
\begin{aligned}
Z[\mathbf{j},\hat{\mathbf{j}}]
=
\left\langle
\int
\mathcal{D}\mathbf{a}\,
\mathcal{D}\hat{\mathbf{a}}\,
\exp
\left[
    S_{\mathrm{dyn}}
    +
    S_{\mathrm{src}}
\right]
\right\rangle_{\mathrm{data},\boldsymbol\Theta},
\end{aligned}
\end{equation}
where ``data'' denotes the training inputs $\mathbf{x}^{\mu}$, the effective
label noise $\tilde{\zeta}^{\mu}$, and the sampling histories $\gamma^\mu(t)$,
and $\boldsymbol\Theta$ is the random-feature matrix with rows
$\boldsymbol\theta_k^\top$. The source term is
\begin{equation}
S_{\mathrm{src}}
=
\sum_{k=1}^{N}
\int_0^\infty dt\,
\hat j_k(t)a_k(t)
+
\sum_{k=1}^{N}
\int_0^\infty dt\,
j_k(t)i\hat a_k(t).
\end{equation}
Functional derivatives with respect to the source fields generate dynamical
correlation and response functions of the readout weights. Because the
action at $\hat{\mathbf j}=0$ merely enforces the equation of motion,
$Z[\mathbf j,\mathbf 0]=1$ for every $\mathbf j$ and every realization of the
disorder.

This form is the starting point for the quenched average over the data and
the random features in Sec.~\ref{sm:saddle}.

\section{Quenched Average and Saddle-Point Equations}
\label{sm:saddle}

\subsection{Quenched Average over Data and Random Features}

\subsubsection{Dynamical Observables}

We first characterize the local fields that enter the single-sample
interaction in the dynamical action. For each training sample $\mu$, we define
\begin{equation}
\begin{aligned}
h^\mu(t)
&=
\frac{1}{\sqrt N}
\sum_{k=1}^{N}
a_k(t)
\sigma\left(
\frac{
\langle \boldsymbol{\theta}_k,\mathbf{x}^{\mu}\rangle
}{\sqrt d}
\right),
\\
\hat h^\mu(t)
&=
\frac{1}{\sqrt N}
\sum_{k=1}^{N}
i\hat a_k(t)
\sigma\left(
\frac{
\langle \boldsymbol{\theta}_k,\mathbf{x}^{\mu}\rangle
}{\sqrt d}
\right).
\end{aligned}
\end{equation}
The label $y^\mu$ is given by Eq.~\eqref{sm:eq:effective_teacher}.

To keep the correlations induced by the random feature directions explicit, we
introduce the projected fields
\begin{equation}
    u_r(t)
    =
    \frac{1}{\sqrt d}
    \sum_{k=1}^{N}
    a_k(t)\theta_{kr},
    \qquad
    \hat u_r(t)
    =
    \frac{1}{\sqrt d}
    \sum_{k=1}^{N}
    i\hat a_k(t)\theta_{kr},
    \qquad
    r=1,\ldots,d .
\end{equation}
These fields encode the projections of the dynamical variables and response
variables along the random-feature directions.

We define the $\theta$-weighted dynamical quantities
\begin{equation}
\begin{aligned}
Q_{1,\theta}(t,t')
&=
\frac{1}{N}
\sum_{r=1}^{d}
u_r(t)u_r(t'),
\\
Q_{2,\theta}(t,t')
&=
\frac{1}{N}
\sum_{r=1}^{d}
u_r(t)\hat u_r(t'),
\\
Q_{3,\theta}(t,t')
&=
\frac{1}{N}
\sum_{r=1}^{d}
\hat u_r(t)\hat u_r(t').
\end{aligned}
\label{sm:eq:Q_theta}
\end{equation}
Equivalently, using the random-feature Gram matrix
\begin{equation}
    G_{kl}
    =
    \frac{
    \langle \boldsymbol{\theta}_k,\boldsymbol{\theta}_l\rangle
    }{d},
\end{equation}
these quantities can be written as
\begin{equation}
\begin{aligned}
Q_{1,\theta}(t,t')
&=
\frac{1}{N}
\sum_{k,l=1}^{N}
a_k(t)G_{kl}a_l(t'),
\\
Q_{2,\theta}(t,t')
&=
\frac{1}{N}
\sum_{k,l=1}^{N}
a_k(t)G_{kl}i\hat a_l(t'),
\\
Q_{3,\theta}(t,t')
&=
\frac{1}{N}
\sum_{k,l=1}^{N}
i\hat a_k(t)G_{kl}i\hat a_l(t').
\end{aligned}
\end{equation}
We keep these $\theta$-weighted quantities explicitly and do not impose the
isotropic closure $G_{kl}\simeq \delta_{kl}$.

For comparison, we also define the corresponding coefficient-space quantities
\begin{equation}
\begin{aligned}
Q_1(t,t')
&=
\frac{1}{N}
\sum_{k=1}^{N}
a_k(t)a_k(t'),
\\
Q_2(t,t')
&=
\frac{1}{N}
\sum_{k=1}^{N}
a_k(t)i\hat a_k(t'),
\\
Q_3(t,t')
&=
\frac{1}{N}
\sum_{k=1}^{N}
i\hat a_k(t)i\hat a_k(t').
\end{aligned}
\label{sm:eq:Q_coef}
\end{equation}

The alignment with the teacher direction is described by
\begin{equation}
    s_k
    =
    \mu_1
    \frac{
    \langle \boldsymbol{\beta}_\star,\boldsymbol{\theta}_k\rangle
    }{\sqrt d},
\end{equation}
and by the two quantities
\begin{equation}
\begin{aligned}
Q_4(t)
&=
\frac{1}{N}
\sum_{k=1}^{N}
a_k(t)s_k,
\\
Q_5(t)
&=
\frac{1}{N}
\sum_{k=1}^{N}
i\hat a_k(t)s_k.
\end{aligned}
\end{equation}
Equivalently, using the projected fields, these can be written as
\begin{equation}
\begin{aligned}
Q_4(t)
&=
\frac{\mu_1}{N}
\sum_{r=1}^{d}
\beta_{\star,r} u_r(t),
\\
Q_5(t)
&=
\frac{\mu_1}{N}
\sum_{r=1}^{d}
\beta_{\star,r} \hat u_r(t).
\end{aligned}
\end{equation}
The norm of the signal projection is
\begin{equation}
    \frac{\|\mathbf s\|^2}{N}
    =
    \frac{1}{N}
    \sum_{k=1}^{N}
    s_k^2 .
\end{equation}
With the convention
$\|\boldsymbol{\beta}_\star\|^2/d\to F_1^2$, this converges to
\begin{equation}
    \frac{\|\mathbf s\|^2}{N}
    \to
    \mu_1^2 F_1^2 .
\end{equation}

We now compute the statistics of the local fields. Since the
activation is centered, the local fields have zero mean:
\begin{equation}
    \mathbb E[h^\mu(t)]=0,
    \qquad
    \mathbb E[\hat h^\mu(t)]=0,
    \qquad
    \mathbb E[y^\mu]=0 .
\end{equation}
We also take $V^{\mathrm{NL}}(0)=0$, so that different samples are asymptotically
independent in the high-dimensional limit. Hence the connected covariances are
diagonal in the sample indices.

Using the Gaussian statistics of the activation defined in
Sec.~\ref{sm:model}.A, the covariances of the model local fields are
\begin{equation}
\begin{aligned}
\mathbb E\left[h^\mu(t_1)h^\nu(t_2)\right]
&=
\delta_{\mu\nu}
\left[
\mu_1^2 Q_{1,\theta}(t_1,t_2)
+
\mu_\star^2 Q_1(t_1,t_2)
\right],
\\
\mathbb E\left[\hat h^\mu(t_1)\hat h^\nu(t_2)\right]
&=
\delta_{\mu\nu}
\left[
\mu_1^2 Q_{3,\theta}(t_1,t_2)
+
\mu_\star^2 Q_3(t_1,t_2)
\right],
\\
\mathbb E\left[h^\mu(t_1)\hat h^\nu(t_2)\right]
&=
\delta_{\mu\nu}
\left[
\mu_1^2 Q_{2,\theta}(t_1,t_2)
+
\mu_\star^2 Q_2(t_1,t_2)
\right].
\end{aligned}
\end{equation}

The label covariance is
\begin{equation}
\begin{aligned}
\mathbb E\left[y^\mu y^\nu\right]
&=
\delta_{\mu\nu}
\left(
F_1^2+\tau^2
\right)
+
V^{\mathrm{NL}}\left(
\frac{
\langle \mathbf{x}^{\mu},\mathbf{x}^{\nu}\rangle
}{d}
\right).
\end{aligned}
\end{equation}
Under the diagonal high-dimensional approximation, this becomes
\begin{equation}
    \mathbb E\left[y^\mu y^\nu\right]
    \simeq
    \delta_{\mu\nu}
    \left(
    \sigma_y^2
    \right).
\end{equation}

Finally, the mixed covariances between the local fields and the label are
\begin{equation}
\begin{aligned}
\mathbb E\left[h^\mu(t)y^\nu\right]
&=
\delta_{\mu\nu}\sqrt{\psi_1}\,Q_4(t),
\\
\mathbb E\left[\hat h^\mu(t)y^\nu\right]
&=
\delta_{\mu\nu}\sqrt{\psi_1}\,Q_5(t),
\end{aligned}
\end{equation}
where $\psi_1=N/d$. The factor $\sqrt{\psi_1}$ follows from the combination of
the $1/\sqrt N$ normalization in $h^\mu(t)$ and the definition
$s_k=\mu_1\langle\boldsymbol{\beta}_\star,\boldsymbol{\theta}_k\rangle/\sqrt d$.

Thus, conditioned on the dynamical variables, the fields
\(\{h^\mu(t),\hat h^\mu(t),y^\mu\}\) form a zero-mean Gaussian process whose
covariance is parameterized by
\[
Q_1,Q_2,Q_3,
\qquad
Q_{1,\theta},Q_{2,\theta},Q_{3,\theta},
\qquad
Q_4,Q_5,
\qquad
\|\mathbf s\|^2/N .
\]
These quantities will later be constrained by the saddle-point equations of
the dynamical mean-field theory.

This Gaussian description is justified as follows. At fixed trajectories,
$h^\mu(t)$ and $\hat h^\mu(t)$ are normalized sums of $N$ random features
$\sigma(\langle\boldsymbol\theta_k,\mathbf x^\mu\rangle/\sqrt d)$ with weakly
correlated summands, so that their joint statistics over $\mathbf x^\mu$
approach a Gaussian process in the high-dimensional limit; this is the
dynamical counterpart of the Gaussian equivalence property of random
features. The label contains the linear teacher, which is exactly Gaussian,
and the nonlinear residual $f^{\mathrm{NL}}$, which is orthogonal to all linear
observables and enters only through its variance $F_\star^2$. We therefore
treat $\{h^\mu,\hat h^\mu,y^\mu\}$ as jointly Gaussian with the covariances
above.

\subsubsection{Quenched Average over Data}

We now perform the quenched average over the training data, while keeping the
random feature directions $\{\boldsymbol{\theta}_k\}_{k=1}^N$ and the
dynamical variables fixed. The sample-dependent part of the dynamical action is
\begin{equation}
    \sum_{\mu=1}^{n}
    \int_0^\infty dt\,
    \gamma^\mu(t)
    \left[
        y^\mu-h^\mu(t)
    \right]\hat h^\mu(t).
\end{equation}
Here \(\gamma^\mu(t)\in\{0,1\}\) is the stochastic indicator specifying whether
sample \(\mu\) is selected at time \(t\). We assume that it is independent of
the data and has mean
\begin{equation}
    \mathbb{E}\left[\gamma^\mu(t)\right]=\gamma .
\end{equation}
Averaging over the stochastic indicator therefore renormalizes the response
local field in the sample interaction as
\begin{equation}
    \hat h^\mu(t)
    \longrightarrow
    \gamma \hat h^\mu(t).
\end{equation}
This replacement keeps only the mean of $\gamma^\mu(t)$. Its fluctuations,
$\langle\gamma^\mu(t)\gamma^\mu(t')\rangle-\gamma^2=\gamma(1-\gamma)\delta_{tt'}$, act
only at equal times and give corrections of relative order $\eta$, where $\eta$ is the SGD learning
rate, which describe
SGD sampling noise; they vanish in the continuous-time limit $\eta\to0$
considered here.
Thus, for each sample, we may write the averaged interaction as
\begin{equation}
    -\int_0^\infty dt\, A^\mu(t)B^\mu(t),
\end{equation}
where
\begin{equation}
    A^\mu(t)=h^\mu(t)-y^\mu,
    \qquad
    B^\mu(t)=\gamma \hat h^\mu(t).
\end{equation}

In the high-dimensional limit, different training samples become
asymptotically independent. More explicitly, the input vectors
\(\mathbf{x}^{\mu}\) and \(\mathbf{x}^{\nu}\) are independent for
\(\mu\neq\nu\), and their normalized overlap
\(\langle \mathbf{x}^{\mu},\mathbf{x}^{\nu}\rangle/d\) vanishes
as \(d\to\infty\). Together with the assumption
\(V^{\mathrm{NL}}(0)=0\) for the nonlinear teacher covariance, this implies that the
connected covariances between local fields associated with different samples
vanish:
\begin{equation}
    \mathbb E\left[
    h^\mu(t)h^\nu(t')
    \right]
    =
    \mathbb E\left[
    h^\mu(t)\hat h^\nu(t')
    \right]
    =
    \mathbb E\left[
    \hat h^\mu(t)\hat h^\nu(t')
    \right]
    =
    \mathbb E\left[
    y^\mu y^\nu
    \right]
    =
    0,
    \qquad
    \mu\neq\nu .
\end{equation}
Therefore the Gaussian average over the data factorizes over samples. It is
sufficient to compute the average for one representative sample and then raise
the result to the \(n\)-th power.

For one representative sample, the fields \(A(t)\) and \(B(t)\) form a
jointly Gaussian process with zero mean. We define
\begin{equation}
\begin{aligned}
K_1(t,t')
&=
\mu_1^2 Q_{1,\theta}(t,t')
+
\mu_\star^2 Q_1(t,t'),
\\
K_2(t,t')
&=
\mu_1^2 Q_{2,\theta}(t,t')
+
\mu_\star^2 Q_2(t,t'),
\\
K_3(t,t')
&=
\mu_1^2 Q_{3,\theta}(t,t')
+
\mu_\star^2 Q_3(t,t').
\end{aligned}
\label{sm:eq:K_kernels}
\end{equation}
At the saddle point, $K_1$ and $K_2$ reduce to the local-field covariances
of Eqs.~(25) and (27) in the main text.
The relevant local-field covariances are
\begin{equation}
\begin{aligned}
\mathbb E\left[h(t)h(t')\right]
&=
K_1(t,t'),
\\
\mathbb E\left[h(t)\hat h(t')\right]
&=
K_2(t,t'),
\\
\mathbb E\left[\hat h(t)\hat h(t')\right]
&=
K_3(t,t'),
\\
\mathbb E\left[h(t)y\right]
&=
\sqrt{\psi_1}\,Q_4(t),
\\
\mathbb E\left[\hat h(t)y\right]
&=
\sqrt{\psi_1}\,Q_5(t),
\\
\mathbb E\left[y^2\right]
&=
\sigma_y^2 .
\end{aligned}
\end{equation}

Since \(A(t)=h(t)-y\) and \(B(t)=\gamma\hat h(t)\), their covariance kernels
are
\begin{equation}
\begin{aligned}
\Sigma_{AA}(t,t')
&=
\mathbb E\left[A(t)A(t')\right]
\\
&=
K_1(t,t')
-
\sqrt{\psi_1}\,Q_4(t)
-
\sqrt{\psi_1}\,Q_4(t')
+
\sigma_y^2,
\\[0.5em]
\Sigma_{BB}(t,t')
&=
\mathbb E\left[B(t)B(t')\right]
\\
&=
\gamma^2 K_3(t,t'),
\\[0.5em]
\Sigma_{AB}(t,t')
&=
\mathbb E\left[A(t)B(t')\right]
\\
&=
\gamma
\left[
K_2(t,t')
-
\sqrt{\psi_1}\,Q_5(t')
\right],
\\[0.5em]
\Sigma_{BA}(t,t')
&=
\mathbb E\left[B(t)A(t')\right]
\\
&=
\gamma
\left[
K_2(t',t)
-
\sqrt{\psi_1}\,Q_5(t)
\right].
\end{aligned}
\end{equation}
The factors of \(\gamma\) appear because each \(B\) field contains one factor
of the averaged stochastic indicator.

The single-sample Gaussian average is then
\begin{equation}
\left\langle
\exp\left(
-\int_0^\infty dt\,A(t)B(t)
\right)
\right\rangle_{\mathrm{data}}
=
\frac{1}{\sqrt{\det \mathcal M}},
\end{equation}
where the block kernel is ordered as \((B,A)\):
\begin{equation}
\mathcal M
=
\begin{pmatrix}
\mathcal M_{BA} & \mathcal M_{BB}
\\
\mathcal M_{AA} & \mathcal M_{AB}
\end{pmatrix}
=
\begin{pmatrix}
\delta+\Sigma_{BA} & \Sigma_{BB}
\\
\Sigma_{AA} & \delta+\Sigma_{AB}
\end{pmatrix}.
\end{equation}
Here \(\delta\) denotes the identity kernel in time. This is the block
operator $\mathcal M$ of Eq.~(32) in the main text; its lower-left block is
the residual covariance $\mathcal E$ of an independent example. Explicitly,
\begin{equation}
\begin{aligned}
\mathcal M_{BA}(t,t')
&=
\delta(t,t')
+
\gamma
\left[
K_2(t',t)
-
\sqrt{\psi_1}\,Q_5(t)
\right],
\\
\mathcal M_{BB}(t,t')
&=
\gamma^2 K_3(t,t'),
\\
\mathcal M_{AA}(t,t')
&=
K_1(t,t')
-
\sqrt{\psi_1}\,Q_4(t)
-
\sqrt{\psi_1}\,Q_4(t')
+
\sigma_y^2,
\\
\mathcal M_{AB}(t,t')
&=
\delta(t,t')
+
\gamma
\left[
K_2(t,t')
-
\sqrt{\psi_1}\,Q_5(t')
\right].
\end{aligned}
\label{sm:eq:M_blocks}
\end{equation}

Equivalently, in matrix notation over time,
\begin{equation}
 {
\mathcal M
=
\begin{pmatrix}
\delta
+
\gamma K_2^{\top}
-
\gamma\sqrt{\psi_1}\,Q_5\mathbf 1^{\top}
&
\gamma^2 K_3
\\
K_1
-
\sqrt{\psi_1}\,Q_4\mathbf 1^{\top}
-
\sqrt{\psi_1}\,\mathbf 1 Q_4^{\top}
+
\sigma_y^2
\mathbf 1\mathbf 1^{\top}
&
\delta
+
\gamma K_2
-
\gamma\sqrt{\psi_1}\,\mathbf 1 Q_5^{\top}
\end{pmatrix}.
}
\end{equation}
Here \(\mathbf 1\) denotes the constant function in time, so that
\begin{equation}
    \left(Q_5\mathbf 1^\top\right)(t,t')=Q_5(t),
    \qquad
    \left(\mathbf 1 Q_5^\top\right)(t,t')=Q_5(t').
\end{equation}

Since the \(n\) samples are asymptotically independent, the full data average
is the product of the single-sample averages:
\begin{equation}
\begin{aligned}
&\left\langle
\exp\left[
-\sum_{\mu=1}^{n}
\int_0^\infty dt\,A^\mu(t)B^\mu(t)
\right]
\right\rangle_{\mathrm{data}}
\\
&\qquad =
\prod_{\mu=1}^{n}
\left\langle
\exp\left[
-\int_0^\infty dt\,A^\mu(t)B^\mu(t)
\right]
\right\rangle_{\mathrm{data}}
\\
&\qquad =
\left(\det\mathcal M\right)^{-n/2}.
\end{aligned}
\end{equation}
Thus the data-averaged contribution to the effective action is
\begin{equation}
    S_{\mathrm{data}}
    =
    -\frac{n}{2}
    \operatorname{Tr}\log \mathcal M .
\end{equation}
Using \(N=\psi_1 d\) and \(n=\psi_2 d\), its contribution to the action density
normalized by \(N\) is
\begin{equation}
    -\frac{\psi_2}{2\psi_1}
    \operatorname{Tr}\log \mathcal M .
\end{equation}
\subsubsection{Average over Random Features}

After the quenched average over the data, the dependence on the random feature
directions remains through the projected fields
\begin{equation}
    u_r(t)
    =
    \frac{1}{\sqrt d}
    \sum_{k=1}^{N}
    a_k(t)\theta_{kr},
    \qquad
    \hat u_r(t)
    =
    \frac{1}{\sqrt d}
    \sum_{k=1}^{N}
    i\hat a_k(t)\theta_{kr}.
\end{equation}
These definitions are imposed by inserting the functional identities
\begin{equation}
\begin{aligned}
1
=
\int
\mathcal D\boldsymbol u\,
\mathcal D\boldsymbol\rho\,
\exp
\left\{
\sum_{r=1}^{d}
\int dt\,
\rho_r(t)
\left[
u_r(t)
-
\frac{1}{\sqrt d}
\sum_{k=1}^{N}
a_k(t)\theta_{kr}
\right]
\right\},
\end{aligned}
\end{equation}
and
\begin{equation}
\begin{aligned}
1
=
\int
\mathcal D\hat{\boldsymbol u}\,
\mathcal D\hat{\boldsymbol\rho}\,
\exp
\left\{
\sum_{r=1}^{d}
\int dt\,
\hat\rho_r(t)
\left[
\hat u_r(t)
-
\frac{1}{\sqrt d}
\sum_{k=1}^{N}
i\hat a_k(t)\theta_{kr}
\right]
\right\}.
\end{aligned}
\end{equation}
The factors of \(i\) from the Fourier representation of the delta function
have been absorbed into the auxiliary fields
\(\rho_r(t)\) and \(\hat\rho_r(t)\). Thus these fields are only used to
enforce the definitions of \(u_r\) and \(\hat u_r\).

The corresponding constraint action is
\begin{equation}
\begin{aligned}
S_{\mathrm{constr}}
=
&
\sum_{r=1}^{d}
\int dt\,
\left[
\rho_r(t)u_r(t)
+
\hat\rho_r(t)\hat u_r(t)
\right]
\\
&-
\frac{1}{\sqrt d}
\sum_{k=1}^{N}
\sum_{r=1}^{d}
\theta_{kr}
\int dt\,
\left[
a_k(t)\rho_r(t)
+
i\hat a_k(t)\hat\rho_r(t)
\right].
\end{aligned}
\end{equation}
The only explicit dependence on the random features is in the second line.
For each \(k,r\), define
\begin{equation}
    \Xi_{kr}
    =
    \int dt\,
    \left[
    a_k(t)\rho_r(t)
    +
    i\hat a_k(t)\hat\rho_r(t)
    \right].
\end{equation}
The \(\theta\)-dependent part of the action is then
\begin{equation}
    -
    \frac{1}{\sqrt d}
    \sum_{k=1}^{N}
    \sum_{r=1}^{d}
    \theta_{kr}\Xi_{kr}.
\end{equation}
Since the $\theta_{kr}$ are independent standard Gaussian variables, the
average is exact:
\begin{equation}
\left\langle
\exp\left[
-
\frac{1}{\sqrt d}
\sum_{r=1}^{d}
\theta_{kr}\Xi_{kr}
\right]
\right\rangle_{\boldsymbol\theta_k}
=
\exp\left[
\frac{1}{2d}
\sum_{r=1}^{d}
\Xi_{kr}^2
\right].
\end{equation}
Using independence over the feature index \(k\), we obtain
\begin{equation}
\begin{aligned}
\left\langle
\exp(S_{\mathrm{constr}})
\right\rangle_{\boldsymbol\Theta}
=
\exp\bigg[
&
\sum_{r=1}^{d}
\int dt\,
\left[
\rho_r(t)u_r(t)
+
\hat\rho_r(t)\hat u_r(t)
\right]
\\
&+
\frac{1}{2d}
\sum_{k=1}^{N}
\sum_{r=1}^{d}
\left(
\int dt\,
\left[
a_k(t)\rho_r(t)
+
i\hat a_k(t)\hat\rho_r(t)
\right]
\right)^2
\bigg].
\end{aligned}
\end{equation}

Expanding the square and using the coefficient-space quantities
$Q_1,Q_2,Q_3$ of Eq.~\eqref{sm:eq:Q_coef}, together with \(\psi_1=N/d\), the random-feature average gives
\begin{equation}
\begin{aligned}
S_{\Theta}
=
&
\sum_{r=1}^{d}
\int dt\,
\left[
\rho_r(t)u_r(t)
+
\hat\rho_r(t)\hat u_r(t)
\right]
\\
&+
\frac{\psi_1}{2}
\sum_{r=1}^{d}
\int dt\,dt'\,
\bigg[
Q_1(t,t')\rho_r(t)\rho_r(t')
+
Q_3(t,t')\hat\rho_r(t)\hat\rho_r(t')
\\
&\hspace{3.5cm}
+
Q_2(t,t')\rho_r(t)\hat\rho_r(t')
+
Q_2(t',t)\hat\rho_r(t)\rho_r(t')
\bigg].
\end{aligned}
\end{equation}

It is useful to write this in block notation. Define
\begin{equation}
    \mathbf u_r(t)
    =
    \begin{pmatrix}
    u_r(t)
    \\
    \hat u_r(t)
    \end{pmatrix},
    \qquad
    \boldsymbol\rho_r(t)
    =
    \begin{pmatrix}
    \rho_r(t)
    \\
    \hat\rho_r(t)
    \end{pmatrix},
\end{equation}
and
\begin{equation}
\mathcal Q(t,t')
=
\begin{pmatrix}
Q_1(t,t') & Q_2(t,t')
\\
Q_2(t',t) & Q_3(t,t')
\end{pmatrix}.
\label{sm:eq:calQ}
\end{equation}
Then
\begin{equation}
S_{\Theta}
=
\sum_{r=1}^{d}
\int dt\,
\boldsymbol\rho_r(t)^{\top}\mathbf u_r(t)
+
\frac{\psi_1}{2}
\sum_{r=1}^{d}
\int dt\,dt'\,
\boldsymbol\rho_r(t)^{\top}
\mathcal Q(t,t')
\boldsymbol\rho_r(t').
\end{equation}

We next integrate out the auxiliary fields \(\boldsymbol\rho_r\). For each coordinate
\(r\), completing the square gives
\begin{equation}
\begin{aligned}
&
\frac{\psi_1}{2}
\boldsymbol\rho_r^{\top}\mathcal Q\boldsymbol\rho_r
+
\boldsymbol\rho_r^{\top}\mathbf u_r
\\
&=
\frac{\psi_1}{2}
\left(
\boldsymbol\rho_r
+
\frac{1}{\psi_1}\mathcal Q^{-1}\mathbf u_r
\right)^{\top}
\mathcal Q
\left(
\boldsymbol\rho_r
+
\frac{1}{\psi_1}\mathcal Q^{-1}\mathbf u_r
\right)
-
\frac{1}{2\psi_1}
\mathbf u_r^{\top}\mathcal Q^{-1}\mathbf u_r .
\end{aligned}
\end{equation}
Thus, up to normalization constants independent of the dynamical fields,
\begin{equation}
\begin{aligned}
\int
\mathcal D\boldsymbol\rho_r\,
\exp(S_{\Theta,r})
\propto
\left[
\det(-\psi_1\mathcal Q)
\right]^{-1/2}
\exp\left[
-
\frac{1}{2\psi_1}
\int dt\,dt'\,
\mathbf u_r(t)^{\top}
\mathcal Q^{-1}(t,t')
\mathbf u_r(t')
\right].
\end{aligned}
\end{equation}
Multiplying over \(r=1,\ldots,d\), the random-feature average generates the
effective Gaussian weight
\begin{equation}
 {
\begin{aligned}
\exp(S_{\Theta}^{\mathrm{eff}})
\propto
\left[
\det(-\psi_1\mathcal Q)
\right]^{-d/2}
\exp\left[
-
\frac{1}{2\psi_1}
\sum_{r=1}^{d}
\int dt\,dt'\,
\mathbf u_r(t)^{\top}
\mathcal Q^{-1}(t,t')
\mathbf u_r(t')
\right].
\end{aligned}
\label{sm:eq:theta_weight}
}
\end{equation}
The sign inside the determinant depends on the contour convention for the
auxiliary Fourier fields and contributes only to the normalization of the path
integral.

At this stage the projected fields \(u_r,\hat u_r\) have not been integrated
out. Instead, the random-feature average has produced an effective Gaussian
weight for them, whose covariance is controlled by the coefficient-space
kernel \(\mathcal Q\). The dependence of the data-averaged action on the
projected fields is retained through
\(\mathcal Q_\theta\), \(Q_4\), and \(Q_5\), which will be fixed by the
saddle-point equations.
\subsubsection{Dynamical Partition Function after Quenched Average}

We now collect the contributions obtained after the quenched averages over the
training data and the random feature directions. With $\mathcal Q$ the
coefficient-space block kernel of Eq.~\eqref{sm:eq:calQ}, we define the
projected-field block kernel
\begin{equation}
\mathcal Q_\theta(t,t')
=
\begin{pmatrix}
Q_{1,\theta}(t,t') & Q_{2,\theta}(t,t')
\\
Q_{2,\theta}(t',t) & Q_{3,\theta}(t,t')
\end{pmatrix},
\end{equation}
with $Q_{1,\theta},Q_{2,\theta},Q_{3,\theta}$ given in
Eq.~\eqref{sm:eq:Q_theta}. We also write the alignment variables in vector form,
\begin{equation}
\mathbf m(t)
=
\begin{pmatrix}
Q_4(t)
\\
Q_5(t)
\end{pmatrix},
\qquad
\hat{\mathbf m}(t)
=
\begin{pmatrix}
\hat Q_4(t)
\\
\hat Q_5(t)
\end{pmatrix}.
\end{equation}

From the data average, the local-field contribution is
\begin{equation}
    S_{\mathrm{data}}
    =
    -\frac{n}{2}\operatorname{Tr}\log\mathcal M .
\end{equation}
Using $n/N=\psi_2/\psi_1$, we have
\begin{equation}
    \frac{1}{N}S_{\mathrm{data}}
    =
    -\frac{\psi_2}{2\psi_1}
    \operatorname{Tr}\log\mathcal M .
\end{equation}
Here \(\mathcal M\) is the block kernel obtained from the single-sample
Gaussian average over the fields
\[
A(t)=h(t)-y,
\qquad
B(t)=\gamma\hat h(t).
\]

From the effective Gaussian weight of Eq.~\eqref{sm:eq:theta_weight},
the determinant part contributes
\begin{equation}
    -\frac{1}{2\psi_1}
    \operatorname{Tr}\log(-\psi_1\mathcal Q)
\end{equation}
to the action density normalized by \(N\). The sign inside the logarithm
depends on the contour convention for the auxiliary Fourier fields and does
not affect the saddle-point equations.

We now impose the definitions of the projected-field quantities
\(Q_{1,\theta}\), \(Q_{2,\theta}\), and \(Q_{3,\theta}\) through conjugate
fields $\hat Q_{1,\theta},\hat Q_{2,\theta},\hat Q_{3,\theta}$:
\begin{equation}
\begin{aligned}
S_{Q,\theta}
=
&
-N
\int dt\,dt'\,
\bigg[
Q_{1,\theta}(t,t')\hat Q_{1,\theta}(t,t')
+
Q_{2,\theta}(t,t')\hat Q_{2,\theta}(t,t')
\\
&\hspace{4.2cm}
+
Q_{3,\theta}(t,t')\hat Q_{3,\theta}(t,t')
\bigg]
\\
&+
\sum_{r=1}^{d}
\int dt\,dt'\,
\bigg[
\hat Q_{1,\theta}(t,t')u_r(t)u_r(t')
+
\hat Q_{2,\theta}(t,t')u_r(t)\hat u_r(t')
\\
&\hspace{4.2cm}
+
\hat Q_{3,\theta}(t,t')\hat u_r(t)\hat u_r(t')
\bigg].
\end{aligned}
\end{equation}

Similarly, the alignment variables are imposed through
\begin{equation}
\begin{aligned}
S_m
=
&
-N
\int dt\,
\left[
Q_4(t)\hat Q_4(t)
+
Q_5(t)\hat Q_5(t)
\right]
\\
&+
\mu_1
\sum_{r=1}^{d}
\int dt\,
\beta_{\star,r}
\left[
\hat Q_4(t)u_r(t)
+
\hat Q_5(t)\hat u_r(t)
\right].
\end{aligned}
\end{equation}

Combining the quadratic term generated by the random-feature average with
\(S_{Q,\theta}\) and \(S_m\), the part of the action involving the projected
fields \(\mathbf u_r=(u_r,\hat u_r)^\top\) is
\begin{equation}
\begin{aligned}
S_u
=
&
-\frac{1}{2\psi_1}
\sum_{r=1}^{d}
\int dt\,dt'\,
\mathbf u_r(t)^\top
\mathcal Q^{-1}(t,t')
\mathbf u_r(t')
\\
&+
\sum_{r=1}^{d}
\int dt\,dt'\,
\bigg[
\hat Q_{1,\theta}(t,t')u_r(t)u_r(t')
+
\hat Q_{2,\theta}(t,t')u_r(t)\hat u_r(t')
\\
&\hspace{4.2cm}
+
\hat Q_{3,\theta}(t,t')\hat u_r(t)\hat u_r(t')
\bigg]
\\
&+
\mu_1
\sum_{r=1}^{d}
\int dt\,
\beta_{\star,r}
\left[
\hat Q_4(t)u_r(t)
+
\hat Q_5(t)\hat u_r(t)
\right].
\end{aligned}
\end{equation}
To write this Gaussian integral in block form, define
\begin{equation}
\mathcal B[\hat{\mathcal Q}_\theta](t,t')
=
\begin{pmatrix}
2\hat Q_{1,\theta}(t,t') & \hat Q_{2,\theta}(t,t')
\\
\hat Q_{2,\theta}(t',t) & 2\hat Q_{3,\theta}(t,t')
\end{pmatrix}.
\end{equation}
Then
\begin{equation}
S_u
=
-\frac{1}{2}
\sum_{r=1}^{d}
\int dt\,dt'\,
\mathbf u_r(t)^\top
\mathcal K(t,t')
\mathbf u_r(t')
+
\sum_{r=1}^{d}
\int dt\,
J_r(t)^\top \mathbf u_r(t),
\end{equation}
where
\begin{equation}
 {
\mathcal K
=
\frac{1}{\psi_1}\mathcal Q^{-1}
-
\mathcal B[\hat{\mathcal Q}_\theta],
}
\label{sm:eq:calK}
\end{equation}
and
\begin{equation}
    J_r(t)
    =
    \mu_1\beta_{\star,r}\hat{\mathbf m}(t).
\end{equation}

The projected fields can now be integrated out. Since the integral is Gaussian,
for each coordinate \(r\),
\begin{equation}
\begin{aligned}
\int\mathcal D \mathbf u_r\,
\exp\left[
-\frac{1}{2}\mathbf u_r^\top\mathcal K \mathbf u_r
+
J_r^\top \mathbf u_r
\right]
\propto
\left(\det\mathcal K\right)^{-1/2}
\exp\left[
\frac{1}{2}
J_r^\top\mathcal K^{-1}J_r
\right].
\end{aligned}
\end{equation}
Multiplying over \(r=1,\ldots,d\), using
\begin{equation}
    \frac{1}{d}
    \sum_{r=1}^{d}
    \beta_{\star,r}^2
    \to
    F_1^2,
\end{equation}
and \(N=\psi_1 d\), we obtain
\begin{equation}
 {
\frac{1}{N}\log Z_u
=
-\frac{1}{2\psi_1}
\operatorname{Tr}\log\mathcal K
+
\frac{\mu_1^2F_1^2}{2\psi_1}
\int dt\,dt'\,
\hat{\mathbf m}(t)^\top
\mathcal K^{-1}(t,t')
\hat{\mathbf m}(t').
}
\end{equation}

We also impose the coefficient-space quantities \(Q_1,Q_2,Q_3\) through
conjugate fields \(\hat Q_1,\hat Q_2,\hat Q_3\):
\begin{equation}
\begin{aligned}
S_Q
=
&
-N
\int dt\,dt'\,
\bigg[
Q_1(t,t')\hat Q_1(t,t')
+
Q_2(t,t')\hat Q_2(t,t')
+
Q_3(t,t')\hat Q_3(t,t')
\bigg]
\\
&+
\sum_{k=1}^{N}
\int dt\,dt'\,
\bigg[
\hat Q_1(t,t')a_k(t)a_k(t')
+
\hat Q_2(t,t')a_k(t)i\hat a_k(t')
\\
&\hspace{4.2cm}
+
\hat Q_3(t,t')i\hat a_k(t)i\hat a_k(t')
\bigg].
\end{aligned}
\end{equation}

The remaining integral over the coefficient variables factorizes over the
feature index \(k\). This gives a single-site partition function
\begin{equation}
Z_a[\hat{\mathcal Q}]
=
\int
\mathcal D a\,
\mathcal D\hat a\,
\exp\left(
S_a[a,\hat a]
\right),
\end{equation}
with
\begin{equation}
\begin{aligned}
S_a[a,\hat a]
=
&
-\int_0^\infty dt\,
i\hat a(t)\left[\partial_t+\lambda\right]a(t)
\\
&+
\int_0^\infty dt\,dt'\,
\bigg[
\hat Q_1(t,t')a(t)a(t')
+
\hat Q_2(t,t')a(t)i\hat a(t')
+
\hat Q_3(t,t')i\hat a(t)i\hat a(t')
\bigg].
\end{aligned}
\end{equation}
Collecting all terms, the dynamical partition function after the quenched
average takes the saddle-point form
\begin{equation}
Z[\mathbf 0,\mathbf 0]
=
\int
\mathcal D\mathcal Q\,
\mathcal D\hat{\mathcal Q}\,
\mathcal D\mathcal Q_\theta\,
\mathcal D\hat{\mathcal Q}_\theta\,
\mathcal D\mathbf m\,
\mathcal D\hat{\mathbf m}\,
\exp\left[
N \Phi
\right],
\end{equation}
where the action density is
\begin{equation}
 {
\begin{aligned}
\Phi
=&
-\int dt\,dt'\,
\left[
Q_1(t,t')\hat Q_1(t,t')
+
Q_2(t,t')\hat Q_2(t,t')
+
Q_3(t,t')\hat Q_3(t,t')
\right]
\\
&-
\int dt\,dt'\,
\left[
Q_{1,\theta}(t,t')\hat Q_{1,\theta}(t,t')
+
Q_{2,\theta}(t,t')\hat Q_{2,\theta}(t,t')
+
Q_{3,\theta}(t,t')\hat Q_{3,\theta}(t,t')
\right]
\\
&-
\int dt\,
\left[
Q_4(t)\hat Q_4(t)
+
Q_5(t)\hat Q_5(t)
\right]
\\
&-
\frac{\psi_2}{2\psi_1}
\operatorname{Tr}\log\mathcal M
-
\frac{1}{2\psi_1}
\operatorname{Tr}\log(-\psi_1\mathcal Q)
-
\frac{1}{2\psi_1}
\operatorname{Tr}\log\mathcal K
\\
&+
\frac{\mu_1^2F_1^2}{2\psi_1}
\int dt\,dt'\,
\hat{\mathbf m}(t)^\top
\mathcal K^{-1}(t,t')
\hat{\mathbf m}(t')
+
\log Z_a[\hat{\mathcal Q}] .
\end{aligned}
\label{sm:eq:Phi}
}
\end{equation}
with $\mathcal K$ given in Eq.~\eqref{sm:eq:calK}. All traces are over both time and the two-component block indices. In
the main text, $\mathcal Q$ collectively denotes all order parameters
$(\mathcal Q,\mathcal Q_\theta,\mathbf m)$ introduced here, and $\hat{\mathcal Q}$
their conjugates. This
quenched-averaged action is the starting point for deriving the saddle-point
equations of the dynamical mean-field theory.
\subsection{Saddle-Point Analysis}

We now derive the saddle-point equations from the action density $\Phi$ of
Eq.~\eqref{sm:eq:Phi}, with the local-field kernels $K_1,K_2,K_3$ of
Eq.~\eqref{sm:eq:K_kernels}, the data kernel $\mathcal M$ of
Eq.~\eqref{sm:eq:M_blocks}, and the projected-field kernel $\mathcal K$ of
Eq.~\eqref{sm:eq:calK}. Saddle-point values of the order parameters are denoted
by a superscript $\star$.

\subsubsection{Observable Saddle-Point Equations}

We first vary the action with respect to the conjugate fields. These variations
identify the saddle-point values of the order parameters with the
corresponding observables under the effective single-site measures.

For the coefficient-space variables, we define the single-site average
\begin{equation}
\left\langle \mathcal O[a,\hat a]\right\rangle_{\mathrm{eff}}
=
\frac{1}{Z_a^\star}
\int
\mathcal D a\,
\mathcal D\hat a\,
\mathcal O[a,\hat a]\,
\exp\left(S_a^\star[a,\hat a]\right),
\label{sm:eq:eff_average}
\end{equation}
where $S_a^\star$ is the single-site action $S_a$ evaluated at the saddle-point
values of the conjugate fields. Varying the action with respect to
\(\hat Q_1,\hat Q_2,\hat Q_3\) and evaluating at the saddle point gives
\begin{equation}
\begin{aligned}
Q_1^\star(t,t')
&=
\left\langle a(t)a(t')\right\rangle_{\mathrm{eff}},
\\
Q_2^\star(t,t')
&=
\left\langle a(t)\,i\hat a(t')\right\rangle_{\mathrm{eff}},
\\
Q_3^\star(t,t')
&=
\left\langle i\hat a(t)\,i\hat a(t')\right\rangle_{\mathrm{eff}}.
\end{aligned}
\end{equation}
Thus the coefficient-space saddle-point values are determined by the
correlation and response observables of the effective single-site dynamics.

Next we define
\begin{equation}
\boldsymbol\varphi^\star(t)
=
\int dt'\,
\left(\mathcal K^\star\right)^{-1}(t,t')
\hat{\mathbf m}^\star(t'),
\qquad
\boldsymbol\varphi^\star(t)
=
\begin{pmatrix}
\varphi_1^\star(t)
\\
\varphi_2^\star(t)
\end{pmatrix}.
\end{equation}
Varying the action with respect to
\(\hat Q_{1,\theta},\hat Q_{2,\theta},\hat Q_{3,\theta}\) and evaluating at the
saddle point gives
\begin{equation}
\begin{aligned}
Q_{1,\theta}^\star(t,t')
&=
\frac{1}{\psi_1}
\left[
\left(\mathcal K^\star\right)^{-1}
\right]_{11}(t,t')
+
\frac{\mu_1^2F_1^2}{\psi_1}
\varphi_1^\star(t)\varphi_1^\star(t'),
\\
Q_{2,\theta}^\star(t,t')
&=
\frac{1}{\psi_1}
\left[
\left(\mathcal K^\star\right)^{-1}
\right]_{12}(t,t')
+
\frac{\mu_1^2F_1^2}{\psi_1}
\varphi_1^\star(t)\varphi_2^\star(t'),
\\
Q_{3,\theta}^\star(t,t')
&=
\frac{1}{\psi_1}
\left[
\left(\mathcal K^\star\right)^{-1}
\right]_{22}(t,t')
+
\frac{\mu_1^2F_1^2}{\psi_1}
\varphi_2^\star(t)\varphi_2^\star(t').
\end{aligned}
\label{sm:eq:Qtheta_saddle}
\end{equation}
These are the second moments of the projected fields $u_r,\hat u_r$ under
their Gaussian weight, whose average we denote by $\langle\cdot\rangle_u$.
The factors of \(2\) in the diagonal entries of \(\mathcal B[\hat{\mathcal Q}_\theta]\)
are canceled by the corresponding diagonal variations, while the off-diagonal
sector is counted only once. Similarly, varying with respect to the alignment
conjugate fields gives
\begin{equation}
\mathbf m^\star(t)
=
\frac{\mu_1^2F_1^2}{\psi_1}
\boldsymbol\varphi^\star(t),
\qquad\text{i.e.,}\qquad
Q_4^\star(t)
=
\frac{\mu_1^2F_1^2}{\psi_1}
\varphi_1^\star(t),
\quad
Q_5^\star(t)
=
\frac{\mu_1^2F_1^2}{\psi_1}
\varphi_2^\star(t).
\label{sm:eq:m_saddle}
\end{equation}

\subsubsection{Physical Order Parameters and Causality Constraints}

The physical order parameters are not arbitrary pre-saddle fields; they are
names for the saddle-point values of the \(Q\)-fields:
\begin{equation}
C\equiv Q_1^\star,
\qquad
R\equiv Q_2^\star,
\qquad
C_\theta\equiv Q_{1,\theta}^\star,
\qquad
R_\theta\equiv Q_{2,\theta}^\star,
\qquad
m\equiv Q_4^\star .
\label{sm:eq:physical_op}
\end{equation}
Equivalently,
\begin{equation}
\begin{aligned}
C(t,t')
&=
\frac{1}{N}
\sum_{k=1}^{N}
\left\langle a_k(t)a_k(t')\right\rangle,
\qquad
&
R(t,t')
&=
\frac{1}{N}
\sum_{k=1}^{N}
\left\langle a_k(t)\,i\hat a_k(t')\right\rangle,
\\
C_\theta(t,t')
&=
\frac{1}{N}
\sum_{k,l=1}^{N}
\left\langle a_k(t)G_{kl}a_l(t')\right\rangle,
\qquad
&
R_\theta(t,t')
&=
\frac{1}{N}
\sum_{k,l=1}^{N}
\left\langle a_k(t)G_{kl}\,i\hat a_l(t')\right\rangle,
\\
m(t)
&=
\frac{1}{N}
\sum_{k=1}^{N}
\left\langle a_k(t)\right\rangle s_k ,
\end{aligned}
\end{equation}
where $\langle\cdot\rangle$ denotes the disorder-averaged dynamical
measure. Here \(C\) measures the two-time correlation of the readout weights,
while \(R\) is the linear response function: it measures how the readout weight
at time \(t\) responds to an infinitesimal perturbation applied at time \(t'\).
The projected functions \(C_\theta\) and \(R_\theta\) retain the correlations
induced by the random-feature Gram matrix \(G\) and are in general distinct from
\(C\) and \(R\). The alignment \(m\) measures how much of the linear teacher has
been learned at time \(t\).

At the physical MSR saddle point, with zero external response sources,
pure response observables vanish as a consequence of the normalization
$Z[\mathbf j,\mathbf 0]=1$:
\begin{equation}
Q_3^\star=0,
\qquad
Q_{3,\theta}^\star=0,
\qquad
Q_5^\star=0 .
\label{sm:eq:causality}
\end{equation}
The coefficient-space block kernel and its inverse are then
\begin{equation}
\mathcal Q^\star
=
\begin{pmatrix}
C & R
\\
R^\top & 0
\end{pmatrix},
\qquad
\left(\mathcal Q^\star\right)^{-1}
=
\begin{pmatrix}
0 & R^{-\top}
\\
R^{-1} & -A_R
\end{pmatrix},
\qquad
A_R=R^{-1}CR^{-\top},
\label{sm:eq:Qstar}
\end{equation}
where $R$ is assumed invertible as an It\^o retarded operator, and similarly
$\mathcal Q_\theta^\star$ has entries $C_\theta$, $R_\theta$, $R_\theta^\top$, and
$0$.

At the physical saddle, the local-field covariance kernels reduce to
\begin{equation}
K_1^\star
=
\mu_1^2 C_\theta
+
\mu_\star^2 C,
\qquad
K_2^\star
=
\mu_1^2 R_\theta
+
\mu_\star^2 R,
\qquad
K_3^\star=0 .
\end{equation}
We define the memory kernel
\begin{equation}
\mathcal H
=
\delta
+
\gamma
\left(
\mu_1^2 R_\theta
+
\mu_\star^2 R
\right),
\label{sm:eq:H}
\end{equation}
and the residual covariance
\begin{equation}
\mathcal E
=
\mu_1^2 C_\theta
+
\mu_\star^2 C
-
\sqrt{\psi_1}\,m\mathbf 1^\top
-
\sqrt{\psi_1}\,\mathbf 1m^\top
+
\sigma_y^2\,\mathbf 1\mathbf 1^\top ,
\label{sm:eq:E}
\end{equation}
where $\mathbf 1(t)=1$. The physical data kernel and its inverse are
\begin{equation}
\mathcal M^\star
=
\begin{pmatrix}
\mathcal H^\top & 0
\\
\mathcal E & \mathcal H
\end{pmatrix},
\qquad
(\mathcal M^\star)^{-1}
=
\begin{pmatrix}
\mathcal H^{-\top} & 0
\\
-\Omega & \mathcal H^{-1}
\end{pmatrix},
\qquad
\Omega
=
\mathcal H^{-1}\mathcal E\mathcal H^{-\top}.
\label{sm:eq:Omega}
\end{equation}
This is Eq.~(34) of the main text. Since $\mathcal E$ is symmetric, so is the
training residual covariance $\Omega$, $\Omega^\top=\Omega$.

Finally, since \(Q_5^\star=0\), Eq.~\eqref{sm:eq:m_saddle} gives
\(\varphi_2^\star=0\) and
\begin{equation}
m(t)
=
\frac{\mu_1^2F_1^2}{\psi_1}
\varphi_1^\star(t) .
\end{equation}
Although \(K_3^\star=0\), the conjugate fields \(\hat Q_3^\star\) and
\(\hat Q_{3,\theta}^\star\) must be obtained by varying with respect to \(Q_3\)
and \(Q_{3,\theta}\) before imposing the causality constraint. This is why
\(\Omega\) appears in the response-response conjugate fields.

\subsubsection{Conjugate Saddle-Point Equations}

We now derive the saddle-point equations for the conjugate fields. The data
contribution to the action density is
\(\Phi_{\mathrm{data}}=-(\psi_2/2\psi_1)\operatorname{Tr}\log\mathcal M\).
Using
\(\delta\operatorname{Tr}\log\mathcal M
=\operatorname{Tr}\left[\mathcal M^{-1}\delta\mathcal M\right]\)
and evaluating the variation at the physical saddle, one obtains
\begin{equation}
\begin{aligned}
\left.
\frac{\delta \operatorname{Tr}\log\mathcal M}{\delta K_1(t,t')}
\right|_{\star}
&=0,
\qquad
\left.
\frac{\delta \operatorname{Tr}\log\mathcal M}{\delta K_2(t,t')}
\right|_{\star}
=
2\gamma\,\mathcal H^{-1}(t',t),
\qquad
\left.
\frac{\delta \operatorname{Tr}\log\mathcal M}{\delta K_3(t,t')}
\right|_{\star}
=
-\gamma^2\,\Omega(t,t').
\end{aligned}
\end{equation}
Similarly, since \(Q_4\) enters only through the lower-left block \(\mathcal E\),
while \(Q_5\) enters the response blocks of \(\mathcal M\),
\begin{equation}
\left.
\frac{\delta \operatorname{Tr}\log\mathcal M}{\delta Q_4(t)}
\right|_{\star}
=
0,
\qquad
\left.
\frac{\delta \operatorname{Tr}\log\mathcal M}{\delta Q_5(t)}
\right|_{\star}
=
-2\gamma\sqrt{\psi_1}
\int dt'\,
\mathcal H^{-1}(t,t').
\end{equation}
Therefore the projected and alignment conjugate fields at the saddle point are
\begin{equation}
\begin{aligned}
\hat Q_{1,\theta}^\star
&=0,
\qquad
&
\hat Q_{2,\theta}^\star
&=
-\frac{\psi_2\gamma\mu_1^2}{\psi_1}
\mathcal H^{-\top},
\qquad
&
\hat Q_{3,\theta}^\star
&=
\frac{\psi_2\gamma^2\mu_1^2}{2\psi_1}
\Omega,
\\
\hat Q_4^\star
&=0,
\qquad
&
\hat Q_5^\star(t)
&=
\frac{\psi_2\gamma}{\sqrt{\psi_1}}
\int dt'\,
\mathcal H^{-1}(t,t').
\end{aligned}
\label{sm:eq:conj_theta}
\end{equation}

We next compute the coefficient-space conjugate fields. A direct block
multiplication gives
\begin{equation}
(\mathcal Q^\star)^{-1}
\mathcal Q_\theta^\star
(\mathcal Q^\star)^{-1}
-
(\mathcal Q^\star)^{-1}
=
\begin{pmatrix}
0
&
R^{-\top}R_\theta^\top R^{-\top}
-
R^{-\top}
\\
R^{-1}R_\theta R^{-1}
-
R^{-1}
&
R^{-1}C_\theta R^{-\top}
-
A_R R_\theta^\top R^{-\top}
-
R^{-1}R_\theta A_R
+
A_R
\end{pmatrix}.
\end{equation}
The off-diagonal order parameter \(Q_2\) appears twice in the block kernel, once
as \(Q_2\) and once as \(Q_2^\top\). Therefore, when varying with respect to
\(Q_2\), the two off-diagonal contributions cancel the factor \(1/2\) appearing
in the block-trace expression, whereas the diagonal response-response sector
\(Q_3\) keeps the factor \(1/2\). Combining the entropy contribution with the
data variation gives
\begin{equation}
\begin{aligned}
\hat Q_1^\star
&=0,
\\
\hat Q_2^\star
&=
-
\frac{\psi_2\gamma\mu_\star^2}{\psi_1}
\mathcal H^{-\top}
+
\frac{1}{\psi_1}
\left(
R^{-\top}R_\theta^\top R^{-\top}
-
R^{-\top}
\right),
\\
\hat Q_3^\star
&=
\frac{\psi_2\gamma^2\mu_\star^2}{2\psi_1}
\Omega
+
\frac{1}{2\psi_1}
\left(
R^{-1}C_\theta R^{-\top}
-
A_R R_\theta^\top R^{-\top}
-
R^{-1}R_\theta A_R
+
A_R
\right).
\end{aligned}
\label{sm:eq:conj_coef}
\end{equation}
All products and inverses are understood as time-convolution operators, with
$X^{-\top}\equiv(X^{-1})^\top$.

\textit{Projected response, alignment, and projected correlation.---}
Since $\hat Q_{1,\theta}^\star=0$, the kernel $\mathcal K^\star$ has the block
form
\begin{equation}
\mathcal K^\star=\begin{pmatrix}0&X\\ Y&Z\end{pmatrix},
\qquad
Y=X^\top=\frac{1}{\psi_1}\left(R^{-1}+\psi_2\gamma\mu_1^2\mathcal H^{-1}\right),
\qquad
Z=-\frac{1}{\psi_1}A_R-2\hat Q_{3,\theta}^\star ,
\end{equation}
whose inverse is
\begin{equation}
(\mathcal K^\star)^{-1}=\begin{pmatrix}-Y^{-1}ZX^{-1}&Y^{-1}\\ X^{-1}&0\end{pmatrix}.
\end{equation}
The condition $[(\mathcal K^\star)^{-1}]_{22}=0$, required by
$Q_{3,\theta}^\star=0$ in Eq.~\eqref{sm:eq:Qtheta_saddle}, therefore holds
automatically.
(i) From $R_\theta=\psi_1^{-1}[(\mathcal K^\star)^{-1}]_{12}=\psi_1^{-1}Y^{-1}$ we
obtain $R_\theta^{-1}=R^{-1}+\psi_2\gamma\mu_1^2\mathcal H^{-1}$, i.e.,
\begin{equation}
R_\theta=R-\psi_2\gamma\mu_1^2R\mathcal H^{-1}R_\theta=RP,
\qquad
P=\delta-\psi_2\gamma\mu_1^2\mathcal H^{-1}R_\theta ,
\label{sm:eq:Rtheta}
\end{equation}
which is Eqs.~(54) and (55) of the main text.
(ii) With $\hat Q_4^\star=0$,
$\varphi_1^\star=[(\mathcal K^\star)^{-1}]_{12}\hat Q_5^\star=\psi_1R_\theta\hat Q_5^\star$,
so that
\begin{equation}
m(t)=\frac{\mu_1^2F_1^2\psi_2\gamma}{\sqrt{\psi_1}}\int_0^t ds\,R_\theta(t,s)\int_0^s ds'\,\mathcal H^{-1}(s,s'),
\label{sm:eq:m_dmft}
\end{equation}
which is Eq.~(56) of the main text; the integration limits follow from
causality of $R_\theta$ and $\mathcal H^{-1}$.
(iii) Using $Y^{-1}=\psi_1R_\theta$, $X^{-1}=\psi_1R_\theta^\top$, and
$R_\theta A_R R_\theta^\top=PCP^\top$ (the response kernels commute, so that
$R_\theta R^{-1}=R^{-1}R_\theta=P$), the first line of
Eq.~\eqref{sm:eq:Qtheta_saddle} gives
\begin{equation}
C_\theta=PCP^\top+\psi_2\gamma^2\mu_1^2R_\theta\Omega R_\theta^\top+\frac{\psi_1}{\mu_1^2F_1^2}mm^\top ,
\label{sm:eq:Ctheta}
\end{equation}
which is Eq.~(58) of the main text.

\subsubsection{Effective Single-Site Process}

We now evaluate the quenched-averaged dynamical partition function at the
physical saddle point. In the large-\(N\) limit,
\(Z[\mathbf 0,\mathbf 0]
\simeq\exp(N\Phi^\star)\), where \(\Phi^\star\) is the action density
at the saddle point. At this point, all non-single-site contributions to the
action either vanish by causality or reduce to normalization constants, so the
nontrivial dynamics is entirely encoded in the effective single-site action
\begin{equation}
S_{\mathrm{eff}}^\star[a,\hat a]
=
-\int_0^\infty dt\,
i\hat a(t)
\left(\partial_t+\lambda\right)
a(t)
+
\int_0^\infty dt\,dt'\,
\hat Q_2^\star(t,t')a(t)\,i\hat a(t')
+
\int_0^\infty dt\,dt'\,
\hat Q_3^\star(t,t')\,i\hat a(t)\,i\hat a(t') ,
\label{sm:eq:Seff}
\end{equation}
and averages over it are the averages $\langle\cdot\rangle_{\mathrm{eff}}$ of
Eq.~\eqref{sm:eq:eff_average}.

The conjugate kernels in Eq.~\eqref{sm:eq:conj_coef} contain inverse response
operators. We remove them using Eq.~\eqref{sm:eq:Rtheta} in the forms
\begin{equation}
R^{-1}R_\theta = P,
\qquad
R_\theta^\top R^{-\top} = P^\top,
\qquad
R^{-\top}R_\theta^\top
=
\delta
-
\psi_2\gamma\mu_1^2\mathcal H^{-\top}R_\theta^\top .
\end{equation}
The response conjugate kernel then becomes
\begin{equation}
\hat Q_2^\star
=
-
\frac{\psi_2\gamma\kappa}{\psi_1}
\mathcal H^{-\top}
+
\frac{\psi_2^2\gamma^2\mu_1^4}{\psi_1}
\mathcal H^{-\top}R_\theta^\top\mathcal H^{-\top},
\label{sm:eq:Q2hat}
\end{equation}
with $\kappa=\mu_1^2+\mu_\star^2$. For the response-response conjugate kernel, we
introduce the effective noise covariance \(\Sigma\equiv 2\hat Q_3^\star\).
Substituting $C_\theta$ from Eq.~\eqref{sm:eq:Ctheta} into the bracket of
$\hat Q_3^\star$ and using $R^{-1}R_\theta=P$, the four terms involving $C$
combine into $(\delta-P)R^{-1}CR^{-\top}(\delta-P)^\top$, and
$(\delta-P)R^{-1}=\psi_2\gamma\mu_1^2\mathcal H^{-1}P$. The $\Omega$ and $mm^\top$
terms of $C_\theta$ give the second and fourth terms below. This yields
\begin{equation}
\Sigma
=
\frac{\psi_2\gamma^2\mu_\star^2}{\psi_1}\,\Omega
+
\frac{\psi_2\gamma^2\mu_1^2}{\psi_1}\,P\Omega P^\top
+
\frac{\psi_2^2\gamma^2\mu_1^4}{\psi_1}\,
P\mathcal H^{-1}C\mathcal H^{-\top}P^\top
+
\frac{\psi_2^2\gamma^2\mu_1^2F_1^2}{\psi_1}\,
P\mathcal H^{-1}\mathbf 1\mathbf 1^\top\mathcal H^{-\top}P^\top,
\label{sm:eq:Sigma}
\end{equation}
which is Eq.~(60) of the main text.

The effective dynamical operator is
$\mathcal A=(\partial_t+\lambda)\delta-(\hat Q_2^\star)^\top$, which reproduces
Eq.~(44) of the main text, and $\Sigma=2\hat Q_3^\star$ is the noise covariance
of Eq.~(60). Substituting Eqs.~\eqref{sm:eq:Q2hat} and \eqref{sm:eq:Sigma} into
Eq.~\eqref{sm:eq:Seff} gives the effective dynamical partition function at the
physical saddle point:
\begin{equation}
\begin{aligned}
Z_{\mathrm{eff}}^\star
=
\int
\mathcal D a\,
\mathcal D\hat a\,
\exp
\bigg\{
&
-\int_0^\infty dt\,
i\hat a(t)
\left(\partial_t+\lambda\right)
a(t)
-
\frac{\psi_2\gamma\kappa}{\psi_1}
\int_0^\infty dt\,dt'\,
\mathcal H^{-\top}(t,t')a(t)\,i\hat a(t')
\\
&+
\frac{\psi_2^2\gamma^2\mu_1^4}{\psi_1}
\int_0^\infty dt\,dt'\,
\left[
\mathcal H^{-\top}R_\theta^\top\mathcal H^{-\top}
\right](t,t')a(t)\,i\hat a(t')
+
\frac{1}{2}
\int_0^\infty dt\,dt'\,
\Sigma(t,t')\,i\hat a(t)\,i\hat a(t')
\bigg\}.
\end{aligned}
\end{equation}
The physical correlation and response functions are generated by this
effective measure,
\begin{equation}
C(t,t')
=
\left\langle a(t)a(t')\right\rangle_{\mathrm{eff}},
\qquad
R(t,t')
=
\left\langle a(t)\,i\hat a(t')\right\rangle_{\mathrm{eff}},
\qquad
\left\langle i\hat a(t)\,i\hat a(t')\right\rangle_{\mathrm{eff}}
=
0 .
\end{equation}
Together with Eqs.~\eqref{sm:eq:H}--\eqref{sm:eq:Omega},
\eqref{sm:eq:Rtheta}--\eqref{sm:eq:Ctheta}, and \eqref{sm:eq:Sigma}, this
closes the saddle-point problem for
\(C,R,C_\theta,R_\theta,m\).

\section{Effective Dynamics, DMFT Equations, and Errors}
\label{sm:dmft}
\subsection{Effective Langevin Dynamics}

We now rewrite the effective single-site action of Eq.~\eqref{sm:eq:Seff} as
an equivalent Langevin process. Using $\Sigma=2\hat Q_3^\star$, it takes the
form
\begin{equation}
S_{\mathrm{eff}}^\star[a,\hat a]
=
-\int dt\,dt'\,
i\hat a(t)\mathcal A(t,t')a(t')
+
\frac{1}{2}
\int dt\,dt'\,
\Sigma(t,t')\,i\hat a(t)\,i\hat a(t'),
\end{equation}
with the retarded dynamical operator
\begin{equation}
\mathcal A(t,t')
=
\left(\partial_t+\lambda\right)\delta(t,t')
-
\hat Q_2^\star(t',t)
=
\left[
\left(\partial_t+\lambda\right)\delta
+
\frac{\psi_2\gamma\kappa}{\psi_1}\mathcal H^{-1}
-
\frac{\psi_2^2\gamma^2\mu_1^4}{\psi_1}
\mathcal H^{-1}R_\theta\mathcal H^{-1}
\right](t,t'),
\label{sm:eq:A_operator}
\end{equation}
where the second form follows from Eq.~\eqref{sm:eq:Q2hat}, the memory kernel
$\mathcal H$ is given in Eq.~\eqref{sm:eq:H}, and $\Sigma$ in
Eq.~\eqref{sm:eq:Sigma}. Since the response-field term is quadratic, the
effective single-site theory is equivalent to the colored-noise Langevin
equation
\begin{equation}
\int dt'\,
\mathcal A(t,t')a(t')
=
\xi(t),
\qquad
\left\langle \xi(t)\right\rangle_{\mathrm{eff}}=0,
\qquad
\left\langle \xi(t)\xi(t')\right\rangle_{\mathrm{eff}}
=
\Sigma(t,t'),
\label{sm:eq:langevin}
\end{equation}
which is Eq.~(43) of the main text. Explicitly,
\begin{equation}
\begin{aligned}
\left(\partial_t+\lambda\right)a(t)
&+
\frac{\psi_2\gamma\kappa}{\psi_1}
\int dt'\,
\mathcal H^{-1}(t,t')a(t')
\\
&-
\frac{\psi_2^2\gamma^2\mu_1^4}{\psi_1}
\int dt'\,dt''\,dt'''\,
\mathcal H^{-1}(t,t')
R_\theta(t',t'')
\mathcal H^{-1}(t'',t''')
a(t''')
=
\xi(t).
\end{aligned}
\end{equation}
Thus the effective Langevin description replaces the original random-feature
training dynamics by a single effective degree of freedom \(a(t)\), evolving
under a self-consistent retarded operator \(\mathcal A\) and colored noise
covariance \(\Sigma\).

\subsection{Closed DMFT Equations}

We now collect the closed dynamical mean-field equations for the physical order
parameters \(C,R,C_\theta,R_\theta,m\). All products are time-convolution
products.

\textit{Response function.---} The response function is the retarded Green's
function of the effective dynamics,
\begin{equation}
\int ds\,\mathcal A(t_1,s)R(s,t_2)=\delta(t_1,t_2),
\end{equation}
so that
\begin{equation}
\begin{aligned}
\frac{\partial R(t_1,t_2)}{\partial t_1}
=
&
\delta(t_1,t_2)
-
\lambda R(t_1,t_2)
-
\frac{\psi_2\gamma\kappa}{\psi_1}
\int ds\,
\mathcal H^{-1}(t_1,s)R(s,t_2)
\\
&+
\frac{\psi_2^2\gamma^2\mu_1^4}{\psi_1}
\int ds\,ds'\,ds''\,
\mathcal H^{-1}(t_1,s)
R_\theta(s,s')
\mathcal H^{-1}(s',s'')
R(s'',t_2).
\end{aligned}
\label{sm:eq:R_dyn}
\end{equation}
Causality requires $R(t_1,t_2)=0$ for $t_1<t_2$; under the It\^o
discretization $R(t,t)=0$, while $R(t^+,t)=1$.

\textit{Correlation function.---} Solving Eq.~\eqref{sm:eq:langevin} for a
readout weight initialized at $a(0)$, independent of the noise, gives
\begin{equation}
C(t_1,t_2)=C(0,0)R(t_1,0)R(t_2,0)+[R\Sigma R^\top](t_1,t_2),
\end{equation}
which satisfies
\begin{equation}
\begin{aligned}
\frac{\partial C(t_1,t_2)}{\partial t_1}
=
&
-\lambda C(t_1,t_2)
-
\frac{\psi_2\gamma\kappa}{\psi_1}
\int ds\,
\mathcal H^{-1}(t_1,s)C(s,t_2)
\\
&+
\frac{\psi_2^2\gamma^2\mu_1^4}{\psi_1}
\int ds\,ds'\,ds''\,
\mathcal H^{-1}(t_1,s)
R_\theta(s,s')
\mathcal H^{-1}(s',s'')
C(s'',t_2)
+
\int ds\,
\Sigma(t_1,s)R(t_2,s),
\end{aligned}
\label{sm:eq:C_dyn}
\end{equation}
with the boundary condition $C(t,0)=C(0,t)=C(0,0)R(t,0)$ for $t>0$. By
symmetry, \(C(t_1,t_2)=C(t_2,t_1)\), so the equation for
\(\partial C(t_1,t_2)/\partial t_2\) follows by exchanging \(t_1\) and \(t_2\).

\textit{Remaining equations.---} The system is closed by the saddle-point
relations derived in Sec.~\ref{sm:saddle}.B:
\begin{itemize}
\item the memory kernel $\mathcal H$, Eq.~\eqref{sm:eq:H} [main text, Eq.~(34)];
\item the projected response $R_\theta=RP$, Eq.~\eqref{sm:eq:Rtheta} [main text, Eqs.~(54) and (55)];
\item the teacher alignment $m$, Eq.~\eqref{sm:eq:m_dmft} [main text, Eq.~(56)];
\item the projected correlation $C_\theta$, Eq.~\eqref{sm:eq:Ctheta} [main text, Eq.~(58)];
\item the residual covariances $\mathcal E$ and $\Omega$, Eqs.~\eqref{sm:eq:E} and \eqref{sm:eq:Omega};
\item the noise covariance $\Sigma$, Eq.~\eqref{sm:eq:Sigma} [main text, Eq.~(60)].
\end{itemize}
Using Eq.~\eqref{sm:eq:m_dmft},
$P\mathcal H^{-1}\mathbf 1=\mathcal H^{-1}(\mathbf 1-\sqrt{\psi_1}\,m/F_1^2)$, so
the last term of $\Sigma$ can equivalently be written in terms of the alignment
$m$. The system has a triangular structure: the response sector
$(R,R_\theta,\mathcal H)$ does not involve the correlations and can be solved
first; the alignment $m$ then follows from $R_\theta$ and $\mathcal H$; finally,
the correlation sector $(C,C_\theta,\Sigma,\mathcal E,\Omega)$ is determined
self-consistently.

\subsection{Training Error and Generalization Error}
\label{sm:errors}

In this subsection, we compute the training error and the generalization error
from the physical saddle-point order parameters. Both errors measure the
squared residual between the model output and the target label, but they differ
in an important way. The generalization error is evaluated on an independent
test sample, which has not entered the training dynamics. By contrast, the
training error is evaluated on one of the training samples, and therefore its
residual field is correlated with the dynamical measure generated during
training. As a result, the training error is dressed by the response kernel
arising from the data average.

\subsubsection{Training Error}

Since all training samples are statistically equivalent, we may evaluate the
training residual on one representative sample \(\mu\),
\(A(t)=f(\mathbf x^\mu,t)-y^\mu\), with the associated response field
\(B(t)=\gamma\hat h^\mu(t)\). For this sample, the interaction in the MSR action
is \(-\int dt\,A(t)B(t)\). Thus the training error is not simply the bare
covariance of \(A\); it is the covariance of \(A\) under the tilted Gaussian
measure generated by this interaction.

Write $X=(B,A)^\top$ with covariance
$\Sigma_X=\begin{pmatrix}\Sigma_{BB}&\Sigma_{BA}\\ \Sigma_{AB}&\Sigma_{AA}\end{pmatrix}$
and $-\int dt\,A(t)B(t)=-\tfrac12X^\top TX$, with
$T=\begin{pmatrix}0&\delta\\ \delta&0\end{pmatrix}$. The covariance of $X$ under
the tilted Gaussian weight is
\begin{equation}
(\Sigma_X^{-1}+T)^{-1}=(\delta+\Sigma_XT)^{-1}\Sigma_X=\mathcal M^{-1}\Sigma_X ,
\end{equation}
where $\mathcal M=\delta+\Sigma_XT$ is the block operator of
Eq.~\eqref{sm:eq:M_blocks}. At the physical saddle, $\Sigma_{BB}=0$,
$\Sigma_{AB}=\mathcal H-\delta$, $\Sigma_{AA}=\mathcal E$, and $\mathcal M^{-1}$ is
given by Eq.~\eqref{sm:eq:Omega}. The $AA$ block is therefore
\begin{equation}
-\Omega(\mathcal H^\top-\delta)+\mathcal H^{-1}\mathcal E=\Omega ,
\end{equation}
using $\Omega\mathcal H^\top=\mathcal H^{-1}\mathcal E$. Hence the two-time
training residual covariance is $\Omega=\mathcal H^{-1}\mathcal E\mathcal H^{-\top}$
[main text, Eq.~(63)], and the training error is its equal-time value,
\begin{equation}
\varepsilon_{\mathrm{tr}}(t)
=
\Omega(t,t)
=
\int ds\,ds'\,
\mathcal H^{-1}(t,s)
\mathcal E(s,s')
\mathcal H^{-1}(t,s').
\label{sm:eq:eps_tr}
\end{equation}
This expression shows that the training error is the residual covariance
\(\mathcal E\) dressed by the inverse memory kernel on both sides. This dressing
appears because the same sample used to evaluate the error has also entered the
training dynamics.

\subsubsection{Generalization Error}

The generalization error is evaluated on an independent test sample
$(\mathbf x^0,y^0)$. Since this sample is not part of the training set, it
does not couple back into the dynamical measure, and the generalization error is
the undressed residual variance,
\begin{equation}
\varepsilon_g(t)
=
\mathbb E_{\mathbf x^0,y^0}\left\{\left[f(\mathbf x^0,t)-y^0\right]^2\right\}
=
\mathcal E(t,t)
=
\mu_1^2C_\theta(t,t)
+
\mu_\star^2C(t,t)
-
2\sqrt{\psi_1}m(t)
+
\sigma_y^2 .
\label{sm:eq:eps_g}
\end{equation}
The first two terms are the variance of the model output, decomposed into the
signal-aligned and residual activation sectors. The third term is the overlap
between the learned predictor and the teacher signal. The final term is the
total label variance defined in Sec.~\ref{sm:model}.A. Equivalently, with
\(\beta=\mu_1^2/\kappa\),
\begin{equation}
\varepsilon_g(t)
=
\kappa
\left[
\beta C_\theta(t,t)
+
(1-\beta)C(t,t)
\right]
-
2\sqrt{\psi_1}m(t)
+
\sigma_y^2 .
\end{equation}
Thus the two errors are controlled by the same physical order parameters
but differ structurally: the training error, \(\varepsilon_{\mathrm{tr}}=\Omega(t,t)\),
is response-dressed because the evaluated sample belongs to the training set,
while the generalization error, \(\varepsilon_g=\mathcal E(t,t)\), is the bare
residual variance on a fresh sample.

\section{Laws of Corresponding States}
\label{sm:corresponding_states}

\subsection{Natural Scales of the Model Dynamics}
\label{sm:natural_scales}

In this subsection, we determine the natural scaling factors from the
effective single-site action of Eq.~\eqref{sm:eq:Seff} at the physical saddle
point. The guiding principle is that every term in the effective action must be
dimensionless. We use $\kappa=\mu_1^2+\mu_\star^2$ and $\alpha=\psi_1/\psi_2$
from Sec.~\ref{sm:model}.A, and the fraction of activation variance carried by
the linear component,
\begin{equation}
\beta=\frac{\mu_1^2}{\kappa},
\qquad
1-\beta=\frac{\mu_\star^2}{\kappa}.
\end{equation}
For the natural amplitude scales below we take $\psi_1>0$, $\beta>0$, and
$F_1^2>0$, so that these scales are nonzero.

\subsubsection{Natural Time Scale}

The time scale follows from the drift term of the effective dynamics,
Eq.~\eqref{sm:eq:A_operator}, in which $\mathcal H^{-1}$ is multiplied by
$\psi_2\gamma\kappa/\psi_1$. The operator $\mathcal H^{-1}$ does not provide an
independent time scale by itself: it always appears inside a time convolution,
which is invariant once the kernel and the time measure are transformed
together. We therefore use the inverse of this coefficient as the unit of time,
\begin{equation}
t_0=\frac{\psi_1}{\psi_2\gamma\kappa}=\frac{\alpha}{\gamma\kappa},
\qquad
t^*=\frac{t}{t_0}.
\label{sm:eq:t0}
\end{equation}
Since the kinetic operator transforms as
$\partial_t+\lambda=t_0^{-1}\left(\partial_{t^*}+\lambda^*\right)$, the
$\ell_2$ regularization becomes
\begin{equation}
\lambda^*
=
\lambda t_0
=
\frac{\alpha\lambda}{\gamma\kappa},
\qquad
\lambda^*t^*=\lambda t .
\end{equation}
Thus regularization introduces the time scale $1/\lambda^*$ in reduced units:
for $\lambda^*t^*\ll1$ the dynamics follows the unregularized evolution, while
for $\lambda^*t^*=O(1)$ the damping becomes order one.

\subsubsection{Response Scale and Reduced Memory Kernel}

The response functions are causal propagators with dimensionless amplitudes,
\begin{equation}
R(t,t')
=
R^*(t^*,t^{\prime *}),
\qquad
R_\theta(t,t')
=
R_\theta^*(t^*,t^{\prime *}).
\end{equation}
Since $\delta(t,t')=t_0^{-1}\delta(t^*,t^{\prime *})$ and
$\gamma\kappa t_0=\alpha$, the memory kernel of Eq.~\eqref{sm:eq:H} becomes
\begin{equation}
\mathcal H(t,t')
=
\frac{1}{t_0}\,
\mathcal H^*(t^*,t^{\prime *}),
\qquad
\mathcal H^*
=
\delta
+
\alpha
\left[
\beta R_\theta^*
+
(1-\beta)R^*
\right].
\label{sm:eq:Hstar}
\end{equation}
The inverse kernel carries the same factor,
$\mathcal H^{-1}(t,t')=t_0^{-1}(\mathcal H^*)^{-1}(t^*,t^{\prime *})$, because
$\int ds\,\mathcal H^{-1}(t,s)\mathcal H(s,t')=\delta(t,t')$ and
$ds=t_0\,ds^*$.

\subsubsection{Alignment, Error, and Correlation Scales}

In the alignment equation~\eqref{sm:eq:m_dmft}, the two time integrals
contribute $t_0^2$ and $\mathcal H^{-1}$ contributes $t_0^{-1}$, leaving
\begin{equation}
m(t)
=
m_0\,m^*(t^*),
\qquad
m_0
=
\frac{\mu_1^2F_1^2\psi_2\gamma}{\sqrt{\psi_1}}\,t_0
=
\sqrt{\psi_1}\beta F_1^2.
\end{equation}
In the generalization error~\eqref{sm:eq:eps_g}, the time-dependent part is
$\kappa[\beta C_\theta+(1-\beta)C]-2\sqrt{\psi_1}m$. The alignment term fixes the
natural error scale, and we measure the correlation terms in the same units:
\begin{equation}
\varepsilon_0
=
\sqrt{\psi_1}\,m_0
=
\psi_1\beta F_1^2,
\qquad
C_0
=
\frac{\varepsilon_0}{\kappa},
\qquad
C(t,t')
=
C_0C^*(t^*,t^{\prime *}),
\qquad
C_\theta(t,t')
=
C_0C_\theta^*(t^*,t^{\prime *}).
\label{sm:eq:eps0}
\end{equation}
The initial condition enters through the reduced initial variance
$C^*(0,0)=\kappa C(0,0)/\varepsilon_0$. The total label variance in these error
units is
\begin{equation}
\Delta_y
=
\frac{\sigma_y^2}{\varepsilon_0}
=
\frac{\sigma_y^2}{\psi_1\beta F_1^2}.
\end{equation}

\subsubsection{Noise and Field Scales}

The noise covariance $\Sigma$ drives $C$ through $R\Sigma R^\top$, which contains
two time integrals. It therefore scales as
\begin{equation}
\Sigma(t,t')
=
\Sigma_0\,\Sigma^*(t^*,t^{\prime *}),
\qquad
\Sigma_0=\frac{C_0}{t_0^2}.
\end{equation}
The effective fields scale as
\begin{equation}
a(t)=a_0\,a^*(t^*),
\qquad
\hat a(t)=\hat a_0\,\hat a^*(t^*),
\qquad
a_0=\sqrt{C_0},
\qquad
\hat a_0=\frac{1}{a_0}.
\end{equation}
With these choices every term of the effective action is invariant: the
kinetic term $\int dt\,i\hat a\,\partial_ta$ is invariant because
$\hat a_0a_0=1$; in the drift terms, each factor $t_0^{-1}$ carried by
$\mathcal H^{-1}$ is canceled by a convolution measure; and the noise term
$\frac12\int dt\,dt'\,\Sigma\,i\hat a\,i\hat a$ is multiplied by
$\Sigma_0\hat a_0^2t_0^2=1$.

The scaling factors are summarized in Table~\ref{sm:tab:scales}.

\begin{table}[h]
\caption{Natural scales of the random feature dynamics.}
\label{sm:tab:scales}
\begin{ruledtabular}
\begin{tabular}{lll}
Quantity & Scaling & Natural scale\\
\hline
time & $t=t_0t^*$ & $t_0=\alpha/(\gamma\kappa)$\\
regularization & $\lambda=\lambda^*/t_0$ & $\lambda^*=\alpha\lambda/(\gamma\kappa)$\\
responses & $R=R^*$, $R_\theta=R_\theta^*$ & $1$\\
memory kernel & $\mathcal H=\mathcal H^*/t_0$ & $\mathcal H^*=\delta+\alpha[\beta R_\theta^*+(1-\beta)R^*]$\\
alignment & $m=m_0m^*$ & $m_0=\sqrt{\psi_1}\beta F_1^2$\\
errors & $\mathcal E=\varepsilon_0\mathcal E^*$, $\Omega=\varepsilon_0\Omega^*$ & $\varepsilon_0=\psi_1\beta F_1^2$\\
correlations & $C=C_0C^*$, $C_\theta=C_0C_\theta^*$ & $C_0=\varepsilon_0/\kappa$\\
label variance & $\sigma_y^2=\varepsilon_0\Delta_y$ & $\Delta_y=\sigma_y^2/\varepsilon_0$\\
noise covariance & $\Sigma=\Sigma_0\Sigma^*$ & $\Sigma_0=C_0/t_0^2$\\
fields & $a=a_0a^*$, $\hat a=\hat a_0\hat a^*$ & $a_0=\sqrt{C_0}=1/\hat a_0$\\
\end{tabular}
\end{ruledtabular}
\end{table}

\subsection{Reduced Corresponding-State Equations}
\label{sm:reduced_equations}

We now rewrite the closed DMFT equations of Sec.~\ref{sm:dmft}.B in the reduced
variables. All products are time convolutions over the intermediate reduced
time.

\textit{Response sector.---} The response function obeys
\begin{equation}
\frac{\partial R^*(t_1^*,t_2^*)}{\partial t_1^*}
=
\delta(t_1^*,t_2^*)
-
\lambda^*R^*(t_1^*,t_2^*)
-
\left[
(\mathcal H^*)^{-1}R^*
\right](t_1^*,t_2^*)
+
\psi_1\beta^2
\left[
(\mathcal H^*)^{-1}
R_\theta^*
(\mathcal H^*)^{-1}
R^*
\right](t_1^*,t_2^*),
\end{equation}
with the same causality condition and It\^o convention as in the original
dynamics, and the projected response satisfies
\begin{equation}
R_\theta^*
=
R^*
-
\psi_1\beta\,
R^*(\mathcal H^*)^{-1}R_\theta^* ,
\label{sm:eq:reduced_Rtheta}
\end{equation}
with $\mathcal H^*$ given in Eq.~\eqref{sm:eq:Hstar}. The coefficient
$\psi_1\beta$ arises from $\psi_2\gamma\mu_1^2t_0=\psi_1\beta$.

\textit{Alignment.---} The reduced alignment is
\begin{equation}
m^*
=
R_\theta^*(\mathcal H^*)^{-1}\mathbf 1,
\end{equation}
where $\mathbf 1(t^*)=1$. After the rescaling, the alignment contains no explicit
dependence on $\mu_1$, $\mu_\star$, $F_1$, $\gamma$, or $\psi_2$.

\textit{Correlation sector.---} The correlation function obeys
\begin{equation}
\begin{aligned}
\frac{\partial C^*(t_1^*,t_2^*)}{\partial t_1^*}
=
&
-\lambda^* C^*(t_1^*,t_2^*)
-
\left[
(\mathcal H^*)^{-1}C^*
\right](t_1^*,t_2^*)
\\
&+
\psi_1\beta^2
\left[
(\mathcal H^*)^{-1}
R_\theta^*
(\mathcal H^*)^{-1}
C^*
\right](t_1^*,t_2^*)
+
\left[
\Sigma^*(R^*)^\top
\right](t_1^*,t_2^*),
\end{aligned}
\end{equation}
with the boundary condition $C^*(t^*,0)=C^*(0,0)R^*(t^*,0)$. The residual
covariances on an unseen and on a training example are
\begin{equation}
\mathcal E^*
\equiv
\frac{\mathcal E}{\varepsilon_0}
=
\beta C_\theta^*
+
(1-\beta)C^*
-
m^*\mathbf 1^\top
-
\mathbf 1(m^*)^\top
+
\Delta_y\mathbf 1\mathbf 1^\top,
\qquad
\Omega^*
\equiv
\frac{\Omega}{\varepsilon_0}
=
(\mathcal H^*)^{-1}
\mathcal E^*
(\mathcal H^*)^{-\top}.
\label{sm:eq:reduced_E}
\end{equation}
With
\begin{equation}
P^*
=
\delta
-
\psi_1\beta
(\mathcal H^*)^{-1}R_\theta^*,
\qquad
\mathbf p^*
\equiv
P^*(\mathcal H^*)^{-1}\mathbf 1
=
(\mathcal H^*)^{-1}\left(\mathbf 1-\psi_1\beta\, m^*\right),
\end{equation}
the reduced noise covariance is
\begin{equation}
\Sigma^*
=
\alpha(1-\beta)\Omega^*
+
\alpha\beta\,
P^* \Omega^* (P^*)^\top
+
\psi_1\beta^2\,
P^*
(\mathcal H^*)^{-1}
C^*
(\mathcal H^*)^{-\top}
(P^*)^\top
+
\mathbf p^*(\mathbf p^*)^\top,
\label{sm:eq:Sigma_star}
\end{equation}
where the four coefficients follow from Eq.~\eqref{sm:eq:Sigma} divided by
$\Sigma_0$. The projected correlation is
\begin{equation}
C_\theta^*
=
P^*C^*(P^*)^\top
+
\psi_1\alpha\beta\,
R_\theta^*\Omega^*(R_\theta^*)^\top
+
\psi_1\,m^*(m^*)^\top .
\label{sm:eq:reduced_Ctheta}
\end{equation}

\textit{Errors.---} At equal times, $\mathcal E^*$ and $\Omega^*$ give the reduced
generalization and training errors,
\begin{equation}
\varepsilon_g^*(t^*)
\equiv
\frac{\varepsilon_g(t)-\sigma_y^2}{\varepsilon_0}
=
\beta C_\theta^*(t^*,t^*)
+
(1-\beta)C^*(t^*,t^*)
-
2m^*(t^*),
\qquad
\varepsilon_{\mathrm{tr}}^*(t^*)
\equiv
\frac{\varepsilon_{\mathrm{tr}}(t)}{\varepsilon_0}
=
\Omega^*(t^*,t^*).
\end{equation}
The generalization error is the undressed residual variance, while the
training error is the same residual covariance dressed by $(\mathcal H^*)^{-1}$.

Thus, after rescaling, the reduced learning dynamics is controlled by the five
dimensionless parameters
\begin{equation}
\psi_1,
\qquad
\alpha,
\qquad
\beta,
\qquad
\Delta_y,
\qquad
\lambda^*,
\end{equation}
together with the reduced initial variance $C^*(0,0)$. In particular,
$\varepsilon_g^*$ and $\varepsilon_{\mathrm{tr}}^*$ are functions of $t^*$ and of
these parameters only. Without explicit regularization, the dependence on
\(\lambda^*\) is absent.

\subsection{Small-\texorpdfstring{$\psi_1$}{psi1} Limit}
\label{sm:small_psi}

We show that, as $\psi_1=N/d\to0$, the reduced DMFT equations of the RFM
(Sec.~\ref{sm:reduced_equations}) converge to those of the ILRM~\cite{li2026broken}.
We first list the ILRM equations. We then decompose the errors of both models into
contributions from the label variance, the teacher, and the initial condition, and
show that each contribution of the RFM converges to its ILRM counterpart. Finally,
we explain the reduction through the spectrum of the random-feature Gram matrix
$\mathbf G$. This supplements Sec.~V.C of the main text.

\textit{ILRM model.---} The ILRM~\cite{li2026broken} is linear regression on
isotropic Gaussian inputs. A student $\mathbf w\in\mathbb R^N$ predicts
$f(\mathbf x,t)=\langle\mathbf w(t),\mathbf x\rangle/\sqrt N$ for inputs
$\mathbf x\sim\mathcal N(0,I_N)$. The $n$ training labels are
$y^\mu=\langle\mathbf w_{\mathrm T},\mathbf x^\mu\rangle/\sqrt N+\zeta^\mu$, with a fixed
teacher $\mathbf w_{\mathrm T}$ and label noise $\zeta^\mu\sim\mathcal N(0,\tau_{\mathrm L}^2)$.
The student is trained with the same SGD as the RFM, Eq.~\eqref{sm:eq:sgd}, with the
features replaced by the inputs,
\begin{equation}
\frac{dw_k}{dt}
=\sum_{\mu=1}^n\gamma^\mu(t)\left[y^\mu-f(\mathbf x^\mu,t)\right]\frac{x_k^\mu}{\sqrt N}
-\lambda w_k+j_k(t),
\end{equation}
where $j_k$ is an external field used to define the response. The ILRM is thus an RFM
with isotropic feature covariance, $\mathbf K=I_N$, and $\alpha=N/n$. It has no
random features and hence no parameter $\psi_1$: its only ratio is $\alpha$, and its
reduced dynamics depends on $\alpha$, $\lambda^*$, and the reduced initial and
teacher variances defined below.

\textit{ILRM variables.---} The DMFT of the ILRM is written in terms of the deviation
of the student from the teacher, $\delta\mathbf w=\mathbf w-\mathbf w_{\mathrm T}$.
Its order parameters are the correlation and response
\begin{equation}
C_{\mathrm L}(t,t')=\frac1N\,\mathbb E\left[\langle\delta\mathbf w(t),\delta\mathbf w(t')\rangle\right],
\qquad
R(t,t')=\frac1N\sum_{k=1}^N\frac{\delta\,\mathbb E[w_k(t)]}{\delta j_k(t')}\bigg|_{\mathbf j=0},
\end{equation}
together with the variances
$v_0=\mathbb E\|\mathbf w(0)\|^2/N$ of the initial student and
$v_{\mathrm T}=\|\mathbf w_{\mathrm T}\|^2/N$ of the teacher, with $\mathbf w(0)$
independent of $\mathbf w_{\mathrm T}$. Since
$f(\mathbf x^0,t)-y^0=\langle\delta\mathbf w(t),\mathbf x^0\rangle/\sqrt N-\zeta^0$ on a test
sample, the test residual covariance is
$\mathcal E_{\mathrm L}(t,t')=C_{\mathrm L}(t,t')+\tau_{\mathrm L}^2$, the counterpart of
$\mathcal E$ in the RFM. The teacher alignment, the counterpart of $m$, is
\begin{equation}
m_{\mathrm L}(t)=\frac1N\,\mathbb E\left[\langle\mathbf w(t),\mathbf w_{\mathrm T}\rangle\right].
\end{equation}
In terms of $m_{\mathrm L}$ and the student correlation
$C_{\mathbf w}(t,t')=N^{-1}\mathbb E[\langle\mathbf w(t),\mathbf w(t')\rangle]$, the test
residual covariance takes the same form as in the RFM,
$\mathcal E_{\mathrm L}=C_{\mathbf w}-m_{\mathrm L}\mathbf 1^\top-\mathbf 1m_{\mathrm L}^\top
+(v_{\mathrm T}+\tau_{\mathrm L}^2)\mathbf 1\mathbf 1^\top$, which equals
$C_{\mathrm L}+\tau_{\mathrm L}^2$ since
$C_{\mathrm L}=C_{\mathbf w}-m_{\mathrm L}\mathbf 1^\top-\mathbf 1m_{\mathrm L}^\top+v_{\mathrm T}\mathbf 1\mathbf 1^\top$. The memory kernel, the training residual covariance, and the
noise covariance are the RFM expressions with $\mathbf K=I_N$:
\begin{equation}
\mathcal H_{\mathrm L}=\delta+\gamma R,
\qquad
\Omega_{\mathrm L}=\mathcal H_{\mathrm L}^{-1}\mathcal E_{\mathrm L}\mathcal H_{\mathrm L}^{-\top},
\qquad
\Sigma_{\mathrm L}=\frac{\gamma^2}{\alpha}\,\Omega_{\mathrm L}.
\end{equation}
The generalization and training errors are $\varepsilon_{g,\mathrm L}(t)=\mathcal E_{\mathrm L}(t,t)$
and $\varepsilon_{\mathrm{tr},\mathrm L}(t)=\Omega_{\mathrm L}(t,t)$.

\textit{Reduced ILRM equations.---} The natural units of the ILRM follow from those of
the RFM with $\kappa=1$: time $t_{0,\mathrm L}=\alpha/\gamma$, so that $t^*=\gamma t/\alpha$ and
$\lambda^*=\alpha\lambda/\gamma$, and the label-noise variance $\tau_{\mathrm L}^2$ as the
error unit. The reduced variables are
\begin{equation}
\begin{gathered}
R^*(t_1^*,t_2^*)=R(t_1,t_2),
\qquad
X_{\mathrm L}^*(t_1^*,t_2^*)=\frac{X_{\mathrm L}(t_1,t_2)}{\tau_{\mathrm L}^2}
\quad(X=C,\,\mathcal E,\,\Omega),
\qquad
\Sigma_{\mathrm L}^*=\frac{t_{0,\mathrm L}^2}{\tau_{\mathrm L}^2}\,\Sigma_{\mathrm L},
\\
m_{\mathrm L}^*=\frac{m_{\mathrm L}}{\tau_{\mathrm L}^2},
\qquad
v_0^*=\frac{v_0}{\tau_{\mathrm L}^2},
\qquad
v_{\mathrm T}^*=\frac{v_{\mathrm T}}{\tau_{\mathrm L}^2},
\end{gathered}
\label{sm:eq:ilrm_reduced_vars}
\end{equation}
and $\mathcal H_{\mathrm L}^*=\delta+\alpha R^*$. The DMFT then closes on $R^*$ and
$C_{\mathrm L}^*$:
\begin{subequations}
\label{sm:eq:ilrm_dmft}
\begin{align}
\partial_{t_1^*}R^*
&=\delta-\lambda^*R^*-(\mathcal H_{\mathrm L}^*)^{-1}R^*,
\qquad
\mathcal H_{\mathrm L}^*=\delta+\alpha R^*,
\label{sm:eq:ilrm_dmft_R}
\\
C_{\mathrm L}^*
&=v_0^*\,\mathbf r_0\mathbf r_0^\top
+v_{\mathrm T}^*\,\mathbf b\,\mathbf b^\top
+R^*\Sigma_{\mathrm L}^*R^{*\top},
\qquad
\mathbf b(t^*)=\mathbf r_0(t^*)+\lambda^*\!\int_0^{t^*}\!du\,R^*(t^*,u),
\label{sm:eq:ilrm_dmft_C}
\\
\mathcal E_{\mathrm L}^*
&=C_{\mathrm L}^*+\mathbf 1\mathbf 1^\top,
\qquad
\Omega_{\mathrm L}^*
=(\mathcal H_{\mathrm L}^*)^{-1}\mathcal E_{\mathrm L}^*(\mathcal H_{\mathrm L}^*)^{-\top},
\label{sm:eq:ilrm_dmft_E}
\\
\Sigma_{\mathrm L}^*
&=\alpha\,\Omega_{\mathrm L}^* ,
\label{sm:eq:ilrm_dmft_Sigma}
\\
m_{\mathrm L}^*
&=v_{\mathrm T}^*\,R^*(\mathcal H_{\mathrm L}^*)^{-1}\mathbf 1 ,
\label{sm:eq:ilrm_dmft_m}
\end{align}
\end{subequations}
where $\mathbf r_0(t^*)\equiv R^*(t^*,0)$, and $\mathbf r_0\mathbf r_0^\top$ and
$\mathbf b\mathbf b^\top$ are outer products, not convolutions. The vector $\mathbf b$
carries the teacher through the initial offset and the regularization: the deviation
$\delta\mathbf w$ starts at $\mathbf w(0)-\mathbf w_{\mathrm T}$ and is driven by
$-\lambda\mathbf w_{\mathrm T}$. The alignment follows from
$\mathbb E[\mathbf w(t)]=\mathbf w_{\mathrm T}[1-\mathbf b(t^*)]$, so that
$m_{\mathrm L}^*=v_{\mathrm T}^*(\mathbf 1-\mathbf b)$; in Laplace space,
$1/s-\widetilde{\mathbf b}=r/(s\chi)$ by the response equation, with $r=\widetilde R^*(s)$,
$z=s+\lambda^*$, and $\chi=1+\alpha r$, which gives
Eq.~\eqref{sm:eq:ilrm_dmft_m}. This is the RFM alignment
$m^*=R_\theta^*(\mathcal H^*)^{-1}\mathbf 1$ with $R_\theta^*\to R^*$ and the teacher
variance as prefactor. The response equation is the reduced form of
Eq.~\eqref{sm:eq:ilrm_response}. The reduced errors are
$\varepsilon_{g,\mathrm L}/\tau_{\mathrm L}^2=\mathcal E_{\mathrm L}^*(t^*,t^*)$ and
$\varepsilon_{\mathrm{tr},\mathrm L}/\tau_{\mathrm L}^2=\Omega_{\mathrm L}^*(t^*,t^*)$.
Eliminating $C_{\mathrm L}^*$ and $\Sigma_{\mathrm L}^*$ gives the error equation,
Eq.~\eqref{sm:eq:ilrm_error_reduced}. For $v_{\mathrm T}^*=0$,
Eq.~\eqref{sm:eq:ilrm_dmft_C} is the solution of
\begin{equation}
\partial_{t_1^*}C_{\mathrm L}^*=-\lambda^*C_{\mathrm L}^*-(\mathcal H_{\mathrm L}^*)^{-1}C_{\mathrm L}^*
+\Sigma_{\mathrm L}^*R^{*\top},
\qquad
C_{\mathrm L}^*(t^*,0)=v_0^*R^*(t^*,0).
\end{equation}
Compared with the RFM, the ILRM has no projected response, projection factor,
or projected correlation.

\textit{Source decomposition.---} Both models share a structure that we use for
the comparison. The response sector, including the time dependence of the
alignment, contains no source. The correlation sector is linear and driven by three
sources: the label variance, the teacher, and the initial variance. We attach an
amplitude to each, $a_y$, $a_{\mathrm T}$, and $a_0$, and write
$\hat{\mathbf m}=R^*(\mathcal H_{\mathrm L}^*)^{-1}\mathbf 1$ for the ILRM alignment per
unit teacher.

For the RFM, the reduced correlation sector of Sec.~\ref{sm:reduced_equations} reads, in
integrated form,
\begin{equation}
\begin{aligned}
C^*&=a_0\mathbf r_0\mathbf r_0^\top+R^*\Sigma^*R^{*\top},
\qquad
C_\theta^*=P^*C^*P^{*\top}+\psi_1\alpha\beta R_\theta^*\Omega^*R_\theta^{*\top}
+a_{\mathrm T}\psi_1m^*m^{*\top},
\\
\mathcal E^*&=\beta C_\theta^*+(1-\beta)C^*
-a_{\mathrm T}(m^*\mathbf 1^\top+\mathbf 1m^{*\top})+a_y\mathbf 1\mathbf 1^\top,
\qquad
\Omega^*=(\mathcal H^*)^{-1}\mathcal E^*(\mathcal H^*)^{-\top},
\\
\Sigma^*&=\alpha(1-\beta)\Omega^*+\alpha\beta P^*\Omega^*P^{*\top}
+\psi_1\beta^2P^*(\mathcal H^*)^{-1}C^*(\mathcal H^*)^{-\top}P^{*\top}
+a_{\mathrm T}\mathbf p^*\mathbf p^{*\top},
\end{aligned}
\label{sm:eq:rfm_sources}
\end{equation}
with $m^*=R_\theta^*(\mathcal H^*)^{-1}\mathbf 1$, the outer product
$\mathbf r_0\mathbf r_0^\top$ as above, and the physical amplitudes
$(a_y,a_{\mathrm T},a_0)=(\Delta_y,1,C^*(0,0))$, in units of $\varepsilon_0$.

For the ILRM, we use the student correlation
$C_{\mathbf w}^*=C_{\mathrm L}^*+m_{\mathrm L}^*\mathbf 1^\top+\mathbf 1m_{\mathrm L}^{*\top}
-v_{\mathrm T}^*\mathbf 1\mathbf 1^\top$, the reduced form of $C_{\mathbf w}$. Since
$m_{\mathrm L}^*=v_{\mathrm T}^*(\mathbf 1-\mathbf b)=v_{\mathrm T}^*\hat{\mathbf m}$, the teacher
term of Eq.~\eqref{sm:eq:ilrm_dmft_C} is
$v_{\mathrm T}^*\mathbf b\mathbf b^\top=v_{\mathrm T}^*(\mathbf 1\mathbf 1^\top
-\hat{\mathbf m}\mathbf 1^\top-\mathbf 1\hat{\mathbf m}^\top+\hat{\mathbf m}\hat{\mathbf m}^\top)$.
Equations~\eqref{sm:eq:ilrm_dmft} then take the form
\begin{equation}
\begin{aligned}
C_{\mathbf w}^*&=a_0\mathbf r_0\mathbf r_0^\top+R^*\Sigma_{\mathrm L}^*R^{*\top}
+a_{\mathrm T}\hat{\mathbf m}\hat{\mathbf m}^\top,
\qquad
\mathcal E_{\mathrm L}^*=C_{\mathbf w}^*
-a_{\mathrm T}(\hat{\mathbf m}\mathbf 1^\top+\mathbf 1\hat{\mathbf m}^\top)+a_y\mathbf 1\mathbf 1^\top,
\\
\Omega_{\mathrm L}^*&=(\mathcal H_{\mathrm L}^*)^{-1}\mathcal E_{\mathrm L}^*(\mathcal H_{\mathrm L}^*)^{-\top},
\qquad
\Sigma_{\mathrm L}^*=\alpha\Omega_{\mathrm L}^*,
\end{aligned}
\label{sm:eq:ilrm_sources}
\end{equation}
with the physical amplitudes
$(a_y,a_{\mathrm T},a_0)=(v_{\mathrm T}+\tau_{\mathrm L}^2,\,v_{\mathrm T},\,v_0)/e$ in an
error unit $e$; the choice $e=\tau_{\mathrm L}^2$ recovers Eq.~\eqref{sm:eq:ilrm_dmft}.
Here $a_y$ multiplies the total label variance, which includes the teacher.

By linearity, the test residual covariance of either model decomposes exactly as
\begin{equation}
\mathcal E=a_y\,\mathcal E_y+a_{\mathrm T}\,\mathcal E_{\mathrm T}+a_0\,\mathcal E_0 ,
\label{sm:eq:kernel_decomposition}
\end{equation}
where the label, teacher, and initial-condition kernels $\mathcal E_y$,
$\mathcal E_{\mathrm T}$, and $\mathcal E_0$ are the solutions with a single unit
source, $(a_y,a_{\mathrm T},a_0)=(1,0,0)$, $(0,1,0)$, and $(0,0,1)$. The same holds for
$\Omega$, $C$, $\Sigma$, and, for the RFM, $C_\theta$. The kernels do not depend on the amplitudes; for the RFM
they depend only on $\psi_1$, $\alpha$, $\beta$, and $\lambda^*$, and for the ILRM only
on $\alpha$ and $\lambda^*$. We now take $\psi_1\to0$ in the RFM kernels at fixed
reduced times and fixed $\alpha$, $\beta$, and $\lambda^*$. Because the kernels do not
involve $\Delta_y$, no assumption on the source amplitudes is needed.

\textit{Step 1: response sector.---} By Eq.~\eqref{sm:eq:reduced_Rtheta},
$R_\theta^*-R^*=-\psi_1\beta R^*(\mathcal H^*)^{-1}R_\theta^*\to0$. Hence
\begin{equation}
R_\theta^*\to R^*,
\qquad
\mathcal H^*\to\delta+\alpha R^*,
\qquad
P^*\to\delta,
\qquad
\mathbf p^*\to(\delta+\alpha R^*)^{-1}\mathbf 1,
\end{equation}
and the $\psi_1\beta^2$ term of the response equation vanishes. The RFM response
equation becomes Eq.~\eqref{sm:eq:ilrm_dmft_R}, with
$\mathcal H^*\to\mathcal H_{\mathrm L}^*$.

\textit{Step 2: alignment.---} The alignment tends to
$m^*\to R^*(\delta+\alpha R^*)^{-1}\mathbf 1=\hat{\mathbf m}$, the ILRM alignment per
unit teacher. Its stationary value depends on the regime: for $\lambda^*=0$, it is
$1-zr|_{z\to0}$, which equals $1$ for $\alpha<1$, where the teacher is fully learned,
and $1/\alpha$ for $\alpha>1$, where only its projection onto the span of the data is
learned. In $C^*$, the teacher term of the noise covariance gives
$a_{\mathrm T}R^*\mathbf p^*\mathbf p^{*\top}R^{*\top}\to a_{\mathrm T}\hat{\mathbf m}\hat{\mathbf m}^\top$.

\textit{Step 3: correlation sector.---} In Eq.~\eqref{sm:eq:rfm_sources}, every
term of $C_\theta^*$ other than $P^*C^*P^{*\top}$ carries a factor $\psi_1$, so
$C_\theta^*\to C^*$, and the projected correlation becomes redundant, as the projected
response did. Then $\mathcal E^*\to C^*-a_{\mathrm T}(\hat{\mathbf m}\mathbf 1^\top
+\mathbf 1\hat{\mathbf m}^\top)+a_y\mathbf 1\mathbf 1^\top$. In $\Sigma^*$, $P^*\to\delta$
combines the first two terms into $\alpha\Omega^*$ and the $\psi_1\beta^2$ term
vanishes, so $R^*\Sigma^*R^{*\top}\to\alpha R^*\Omega^*R^{*\top}
+a_{\mathrm T}\hat{\mathbf m}\hat{\mathbf m}^\top$ and
$C^*\to a_0\mathbf r_0\mathbf r_0^\top+\alpha R^*\Omega^*R^{*\top}+a_{\mathrm T}\hat{\mathbf m}\hat{\mathbf m}^\top$.
This is Eq.~\eqref{sm:eq:ilrm_sources} under the identification
$C^*\leftrightarrow C_{\mathbf w}^*$, $\mathcal E^*\leftrightarrow\mathcal E_{\mathrm L}^*$,
$\Omega^*\leftrightarrow\Omega_{\mathrm L}^*$, and $\alpha\Omega^*\leftrightarrow\Sigma_{\mathrm L}^*$,
for arbitrary amplitudes.

\textit{Equivalence of the kernels.---} Each RFM kernel therefore converges to its
ILRM counterpart,
\begin{equation}
\mathcal E_y\to\mathcal E_y^{\mathrm L},
\qquad
\mathcal E_{\mathrm T}\to\mathcal E_{\mathrm T}^{\mathrm L},
\qquad
\mathcal E_0\to\mathcal E_0^{\mathrm L},
\label{sm:eq:kernel_limits}
\end{equation}
with relative corrections of order $\psi_1$, and likewise for $\Omega$. Matching the
physical amplitudes in the unit $e=\varepsilon_0$,
\begin{equation}
v_{\mathrm T}+\tau_{\mathrm L}^2=\sigma_y^2,
\qquad
v_{\mathrm T}=\varepsilon_0,
\qquad
v_0=\varepsilon_0C^*(0,0),
\label{sm:eq:small_psi_map}
\end{equation}
the RFM is equivalent, kernel by kernel, to an ILRM whose teacher is the learnable part
of the linear teacher, with variance $\varepsilon_0$, and whose label noise is the
unlearnable remainder, $\tau_{\mathrm L}^2=\sigma_y^2-\varepsilon_0$, with time measured
in units of $t_0=\alpha/(\gamma\kappa)$. This holds for every set of microscopic
parameters and at any fixed $\alpha$, and it retains the teacher signal and its
regime-dependent alignment. The teacher variance $\varepsilon_0$ agrees with the
learnable signal of the Gaussian covariate model of Sec.~IV of the main text in the
same limit [Eq.~\eqref{sm:eq:learnable_signal} below]. The correspondence is summarized
in Table~\ref{sm:tab:small_psi}.

\textit{Leading order of the total error.---} The three kernels enter the
generalization error $\varepsilon_g=\varepsilon_0\mathcal E^*(t^*,t^*)$ with the weights
$\sigma_y^2$, $\varepsilon_0$, and $\varepsilon_0C^*(0,0)$. Since $\sigma_y^2$ contains the
linear teacher itself,
\begin{equation}
\frac{\varepsilon_0}{\sigma_y^2}=\Delta_y^{-1}=\frac{\psi_1\beta F_1^2}{F_1^2+\tau^2+F_\star^2}
\le\psi_1\beta .
\end{equation}
The teacher contribution is thus at most of the same order as the $O(\psi_1)$
correction to the label contribution, and at leading order in $\psi_1$ the
generalization error is
$\varepsilon_g/\sigma_y^2=\mathcal E_y^{\mathrm L}(t^*,t^*)
+(v_0/\sigma_y^2)\,\mathcal E_0^{\mathrm L}(t^*,t^*)+O(\psi_1)$. This is the
statement of Sec.~V.C of the main text: at leading order, the RFM behaves as an ILRM
whose effective signal-to-noise ratio
$v_{\mathrm T}/\tau_{\mathrm L}^2=\varepsilon_0/(\sigma_y^2-\varepsilon_0)\le\psi_1\beta/(1-\psi_1\beta)$,
for $\psi_1\beta<1$, vanishes. The linear teacher itself is fixed, but the features span only a
fraction $\psi_1$ of the input space, so most of it cannot be represented by the
student and acts as label noise, together with $\tau^2$ and $F_\star^2$. The kernel-level
equivalence of Eq.~\eqref{sm:eq:kernel_limits} is stronger: it also identifies the
teacher contribution, which is subleading in the total error but can be isolated
through its linear dependence on the teacher amplitude. The RFM at $\psi_1\to0$
therefore belongs to the corresponding-state class of the ILRM, and RFMs at small
$\psi_1$ occupy its $v_{\mathrm T}^*\to0$ edge. The limit is taken at fixed $\alpha$; near
interpolation, the convergence of the critical amplitudes is consistent with
$g_{\mathrm R}\to1$ (Sec.~\ref{sm:critical}).

\begin{table*}[t]
\caption{Term-by-term comparison of the reduced RFM correlation sector,
Eq.~\eqref{sm:eq:rfm_sources}, with that of the ILRM, Eq.~\eqref{sm:eq:ilrm_sources}, for
arbitrary source amplitudes $a_y$, $a_{\mathrm T}$, and $a_0$. Second column: RFM at
finite $\psi_1$. Third column: the same equations as $\psi_1\to0$. Fourth column: the
ILRM. The third and fourth columns coincide under $C^*\leftrightarrow C_{\mathbf w}^*$,
$\mathcal E^*\leftrightarrow\mathcal E_{\mathrm L}^*$, $\Omega^*\leftrightarrow\Omega_{\mathrm L}^*$,
and $\alpha\Omega^*\leftrightarrow\Sigma_{\mathrm L}^*$, so every kernel of
Eq.~\eqref{sm:eq:kernel_decomposition} converges. The teacher term
$a_{\mathrm T}\mathbf p^*\mathbf p^{*\top}$ of $\Sigma^*$ has no counterpart in
$\Sigma_{\mathrm L}^*$: since $R^*\mathbf p^*\mathbf p^{*\top}R^{*\top}\to\hat{\mathbf m}\hat{\mathbf m}^\top$,
it enters the ILRM directly as the term $a_{\mathrm T}\hat{\mathbf m}\hat{\mathbf m}^\top$ of
$C_{\mathbf w}^*$, as in the correlation row. The last row gives the physical
amplitudes, matched by Eq.~\eqref{sm:eq:small_psi_map}. Rows marked ``---'' have no ILRM
counterpart; they become redundant in the limit. Products are time convolutions,
except the outer products $\mathbf r_0\mathbf r_0^\top$, $m^*m^{*\top}$,
$\hat{\mathbf m}\hat{\mathbf m}^\top$, and $\mathbf p^*\mathbf p^{*\top}$.}
\label{sm:tab:small_psi}
\begin{ruledtabular}
\footnotesize
\renewcommand{\arraystretch}{1.4}
\begin{tabular}{llll}
Quantity & RFM, finite $\psi_1$ & RFM, $\psi_1\to0$ & ILRM\\
\hline
response
& $\partial R^*=\delta-\lambda^*R^*-\mathcal H^{*-1}R^*$
& $\partial R^*=\delta-\lambda^*R^*-\mathcal H^{*-1}R^*$
& $\partial R^*=\delta-\lambda^*R^*-\mathcal H_{\mathrm L}^{*-1}R^*$\\
& $\quad+\psi_1\beta^2\mathcal H^{*-1}R_\theta^*\mathcal H^{*-1}R^*$ & & \\
memory kernel
& $\mathcal H^*=\delta+\alpha[\beta R_\theta^*+(1-\beta)R^*]$
& $\mathcal H^*=\delta+\alpha R^*$
& $\mathcal H_{\mathrm L}^*=\delta+\alpha R^*$\\
projected response
& $R_\theta^*=R^*-\psi_1\beta R^*\mathcal H^{*-1}R_\theta^*$
& $R_\theta^*=R^*$
& ---\\
alignment per unit teacher
& $m^*=R_\theta^*\mathcal H^{*-1}\mathbf 1$
& $m^*=R^*\mathcal H^{*-1}\mathbf 1$
& $\hat{\mathbf m}=R^*\mathcal H_{\mathrm L}^{*-1}\mathbf 1$\\
correlation
& $C^*=a_0\mathbf r_0\mathbf r_0^\top+R^*\Sigma^*R^{*\top}$
& $C^*=a_0\mathbf r_0\mathbf r_0^\top+\alpha R^*\Omega^*R^{*\top}$
& $C_{\mathbf w}^*=a_0\mathbf r_0\mathbf r_0^\top+R^*\Sigma_{\mathrm L}^*R^{*\top}$\\
& & $\quad+a_{\mathrm T}m^*m^{*\top}$ & $\quad+a_{\mathrm T}\hat{\mathbf m}\hat{\mathbf m}^\top$\\
projected correlation
& $C_\theta^*=P^*C^*P^{*\top}+\psi_1\alpha\beta R_\theta^*\Omega^*R_\theta^{*\top}$
& $C_\theta^*=C^*$
& ---\\
& $\quad+a_{\mathrm T}\psi_1m^*m^{*\top}$ & & \\
test residual
& $\mathcal E^*=\beta C_\theta^*+(1-\beta)C^*$
& $\mathcal E^*=C^*-a_{\mathrm T}(m^*\mathbf 1^\top+\mathbf 1m^{*\top})$
& $\mathcal E_{\mathrm L}^*=C_{\mathbf w}^*-a_{\mathrm T}(\hat{\mathbf m}\mathbf 1^\top+\mathbf 1\hat{\mathbf m}^\top)$\\
& $\quad-a_{\mathrm T}(m^*\mathbf 1^\top+\mathbf 1m^{*\top})+a_y\mathbf 1\mathbf 1^\top$
& $\quad+a_y\mathbf 1\mathbf 1^\top$
& $\quad+a_y\mathbf 1\mathbf 1^\top$\\
training residual
& $\Omega^*=\mathcal H^{*-1}\mathcal E^*\mathcal H^{*-\top}$
& $\Omega^*=\mathcal H^{*-1}\mathcal E^*\mathcal H^{*-\top}$
& $\Omega_{\mathrm L}^*=\mathcal H_{\mathrm L}^{*-1}\mathcal E_{\mathrm L}^*\mathcal H_{\mathrm L}^{*-\top}$\\
noise covariance
& $\Sigma^*=\alpha(1-\beta)\Omega^*+\alpha\beta P^*\Omega^*P^{*\top}$
& $\Sigma^*=\alpha\Omega^*+a_{\mathrm T}\mathbf p^*\mathbf p^{*\top}$
& $\Sigma_{\mathrm L}^*=\alpha\Omega_{\mathrm L}^*$\\
& $\quad+\psi_1\beta^2P^*\mathcal H^{*-1}C^*\mathcal H^{*-\top}P^{*\top}+a_{\mathrm T}\mathbf p^*\mathbf p^{*\top}$
& & \\
amplitudes $(a_y,a_{\mathrm T},a_0)$
& $(\Delta_y,\,1,\,C^*(0,0))$
& $(\Delta_y,\,1,\,C^*(0,0))$
& $(v_{\mathrm T}+\tau_{\mathrm L}^2,\,v_{\mathrm T},\,v_0)/e$\\
\end{tabular}
\end{ruledtabular}
\end{table*}

\textit{Spectral interpretation.---} The reduction has a geometric origin in
the spectrum of $\mathbf G$. Under Gaussian
equivalence~\cite{mei2022generalization,hu2023universality,goldt2022gaussian},
the features at fixed
$\boldsymbol\Theta$ have covariance $\mathbf K=\mu_1^2\mathbf G+\mu_\star^2I_N$,
whose eigenvalues, in units of $\kappa$, are
\begin{equation}
k(\nu)=\frac{\mu_1^2\nu+\mu_\star^2}{\kappa}=1-\beta+\beta\nu ,
\label{sm:eq:mode_stiffness}
\end{equation}
where $\nu$ runs over the eigenvalues of $\mathbf G$. Since
$G_{kl}=\langle\boldsymbol\theta_k,\boldsymbol\theta_l\rangle/d$ with
$\boldsymbol\theta_k\sim\mathcal N(0,I_d)$, these follow the Marchenko--Pastur
law~\cite{marchenko1967distribution} with ratio $\psi_1$,
\begin{equation}
\rho_{\psi_1}(\nu)
=\frac{\sqrt{(\nu_+-\nu)(\nu-\nu_-)}}{2\pi\psi_1\nu},
\qquad
\nu_\pm=(1\pm\sqrt{\psi_1})^2,
\label{sm:eq:MP}
\end{equation}
plus an atom of weight $1-\psi_1^{-1}$ at $\nu=0$ when $\psi_1>1$, with
$\langle\nu\rangle=1$ and $\langle\nu^2\rangle-\langle\nu\rangle^2=\psi_1$.

In Laplace space, with the notation of Sec.~\ref{sm:response_scaling}
($z=s+\lambda^*$, $r=\widetilde R^*$, $r_\theta=\widetilde R_\theta^*$,
$\chi=\widetilde{\mathcal H}^*$), each eigenmode of $\mathbf K$ relaxes with its own
stiffness $k(\nu)$, as in the mode-by-mode analysis of linear
models~\cite{lecun1991eigenvalues,krogh1992generalization,advani2020high}, and the modes are coupled only through the common memory
kernel $\chi$:
\begin{equation}
r_\nu=\frac{1}{z+k(\nu)/\chi},
\qquad
r=\langle r_\nu\rangle,
\qquad
r_\theta=\langle\nu\,r_\nu\rangle,
\qquad
\chi=1+\alpha\langle k(\nu)\,r_\nu\rangle,
\label{sm:eq:mode_response}
\end{equation}
where $\langle\cdot\rangle$ is the average over $\rho_{\psi_1}$. The last relation
is $\chi=1+\alpha[(1-\beta)r+\beta r_\theta]$, the second line of
Eq.~\eqref{sm:eq:rfm_laplace_system}. Averaging $zr_\nu=1-k(\nu)r_\nu/\chi$ gives
$zr=1-[(1-\beta)r+\beta r_\theta]/\chi$, which is the first line once the third line
is used. The third line follows from the spectrum. Writing $r_\nu=(\chi/\beta)/(\nu-w)$ with
$w=-(z\chi+1-\beta)/\beta$, and $g(w)=\langle(\nu-w)^{-1}\rangle$ for the
Stieltjes transform of $\rho_{\psi_1}$, we have $r=(\chi/\beta)g$ and
$r_\theta=(\chi/\beta)(1+wg)$. The Marchenko--Pastur equation,
\begin{equation}
\psi_1wg^2-(1-\psi_1-w)g+1=0
\quad\Longleftrightarrow\quad
(1+wg)(1+\psi_1g)=g,
\end{equation}
then reads $r_\theta(1+\psi_1\beta r/\chi)=r$, which is the projected-response
relation. The RFM response sector is therefore that of a linear model whose mode
stiffnesses are distributed according to the Marchenko--Pastur law. The
parameters that distinguish it from the ILRM measure the width of this
distribution,
\begin{equation}
\frac{\langle k^2\rangle-\langle k\rangle^2}{\langle k\rangle^2}=\psi_1\beta^2,
\qquad
\frac{\langle k\nu\rangle-\langle k\rangle\langle\nu\rangle}{\langle k\rangle\langle\nu\rangle}=\psi_1\beta ,
\label{sm:eq:spectral_width}
\end{equation}
which are the coefficients $\psi_1\beta^2$ and $\psi_1\beta$ in the reduced
response equations.

As $\psi_1\to0$, the support $[\nu_-,\nu_+]$ shrinks to $\nu=1$ with width
$4\sqrt{\psi_1}$. All modes then have the same stiffness $k=1$, the feature
covariance becomes isotropic, $\mathbf K\to\kappa I_N$, and
Eq.~\eqref{sm:eq:mode_response} gives $r_\theta=r$ and $\chi=1+\alpha r$, so that
$\alpha zr^2+(z+\epsilon)r-1=0$ with $\epsilon=1-\alpha$, the ILRM response equation. The leading
correction is set by the spectral width:
$r_\theta-r=\langle(\nu-1)r_\nu\rangle\simeq\psi_1\,\partial_\nu r_\nu|_{\nu=1}
=-\psi_1\beta r^2/\chi$, in agreement with the projected-response relation at
first order in $\psi_1$.

The teacher signal has a geometric origin as well. It differs from the ILRM in
where the teacher lives: in the ILRM, the teacher $\mathbf w_{\mathrm T}$ lies in the
same $N$-dimensional space as the student, whereas in the RFM the linear teacher
$\boldsymbol\beta_\star$ lies in the $d$-dimensional input space. Every feature
$\sigma(\langle\boldsymbol\theta_k,\mathbf x\rangle/\sqrt d)$ depends on the input only
through its projection onto $V=\mathrm{span}\{\boldsymbol\theta_1,\dots,\boldsymbol\theta_N\}$.
Decomposing $\boldsymbol\beta_\star=P_V\boldsymbol\beta_\star+P_\perp\boldsymbol\beta_\star$,
the component $\langle P_\perp\boldsymbol\beta_\star,\mathbf x\rangle$ is, for Gaussian
inputs, independent of $P_V\mathbf x$ and hence of all features: whatever the
readout, this part of the teacher cannot be represented by the student and acts as
label noise. Since $V$ is a uniformly random subspace,
$\|P_V\boldsymbol\beta_\star\|^2/\|\boldsymbol\beta_\star\|^2\to\psi_1$ for $\psi_1<1$, so
the features see only a variance $\psi_1F_1^2$ of the linear teacher. The nonlinear
feature noise $\mu_\star^2$ further reduces the learnable part to [Eq.~(68) of the
main text]
\begin{equation}
\frac{\mathbf s^\top\mathbf K^{-1}\mathbf s}{d}
=\psi_1F_1^2\left\langle\frac{\beta\nu}{k(\nu)}\right\rangle
\;\xrightarrow{\;\psi_1\to0\;}\;
\psi_1\beta F_1^2=\varepsilon_0 ,
\label{sm:eq:learnable_signal}
\end{equation}
which is the ILRM teacher variance of Eq.~\eqref{sm:eq:small_psi_map}. As
$\psi_1\to0$ at a fixed teacher, the number of parameters is unchanged, but $V$
occupies a vanishing fraction of the input space: the labels keep their full
variance $\sigma_y^2$, while the representable part is a fraction
$\varepsilon_0/\sigma_y^2=\Delta_y^{-1}\le\psi_1\beta$ of it. Rescaling $F_1^2$ does not
change the bound $\psi_1\beta$, since the represented and unrepresented parts scale
together. This is
why the teacher contribution is subleading in the total error. At the same time, $N\ll d$ random directions are
nearly orthogonal, $\mathbf G\to I_N$: the spread of the mode stiffnesses vanishes,
which removes the anisotropy of the RFM. Consistently, near
interpolation the time metric factor of Eq.~\eqref{sm:eq:gR} satisfies
$g_{\mathrm R}\to1=g_{\mathrm L}$, and the quartic of Eq.~\eqref{sm:eq:rfm_quartic}
reduces to the ILRM quadratic.

\section{Critical Scaling near the Interpolation Threshold}
\label{sm:critical}

\subsection{Critical Scaling of the Response Functions}
\label{sm:response_scaling}

\subsubsection{Response Equations in Laplace Space}

\textit{ILRM.---} We begin with the response function of the isotropic linear
regression model (ILRM). As derived in Ref.~\cite{li2026broken}, it satisfies
\begin{equation}
\frac{\partial R(t_1,t_2)}{\partial t_1}
=
\delta(t_1,t_2)-\lambda R(t_1,t_2)
-\frac{\gamma}{\alpha}
\left[(\delta+\gamma R)^{-1}R\right](t_1,t_2),
\label{sm:eq:ilrm_response}
\end{equation}
where $\alpha$ is the ratio of model parameters to training samples, $\gamma$ is
the sampling probability, and $\lambda$ is the regularization strength. The
natural units of the ILRM are $t^*=\gamma t/\alpha$ and
$\lambda^*=\alpha\lambda/\gamma$. With $R(t_1,t_2)=R^*(t_1^*,t_2^*)$,
$\delta(t_1,t_2)=(\gamma/\alpha)\delta(t_1^*,t_2^*)$, and
$\delta+\gamma R=(\gamma/\alpha)(\delta+\alpha R^*)$, Eq.~\eqref{sm:eq:ilrm_response}
becomes
\begin{equation}
\frac{\partial R^*}{\partial t_1^*}
=
\delta-\lambda^*R^*
-\left(\delta+\alpha R^*\right)^{-1}R^*.
\end{equation}
\textit{RFM.---} For the random feature model (RFM), the reduced response
equations are those of Sec.~\ref{sm:reduced_equations}, with the reduced memory
kernel $\mathcal H^*$ of Eq.~\eqref{sm:eq:Hstar}.

\textit{Laplace transform.---} The retarded solutions depend only on the
elapsed reduced time, and we use the unilateral Laplace transform
$\widetilde R^*(s)=\int_0^\infty dt^*\,e^{-st^*}R^*(t^*)$, under which time
convolutions become products. Following the main text, we write
\begin{equation}
\epsilon=1-\alpha,
\qquad
z=s+\lambda^*,
\qquad
r_M(z)=\widetilde R_M^*(z-\lambda^*),
\end{equation}
with $M\in\{\mathrm L,\mathrm R\}$ labeling the ILRM and the RFM. Each model
is measured in its own natural units.

For the ILRM, the Laplace transform gives
$zr_{\mathrm L}=1-r_{\mathrm L}/(1+\alpha r_{\mathrm L})$, or, after
multiplying by $1+\alpha r_{\mathrm L}$,
\begin{equation}
\alpha zr_{\mathrm L}^2+(z+\epsilon)r_{\mathrm L}-1=0 .
\label{sm:eq:ilrm_quadratic}
\end{equation}

For the RFM, writing $r=r_{\mathrm R}(z)$, $r_\theta=\widetilde R_\theta^*(s)$,
and $\chi=\widetilde{\mathcal H}^*(s)$, the Laplace transforms of the reduced
response equations are
\begin{equation}
\begin{aligned}
zr
&=1-\frac{r}{\chi}
+\psi_1\beta^2\frac{r_\theta r}{\chi^2},
\\
\chi
&=1+\alpha\left[
\beta r_\theta+(1-\beta)r
\right],
\\
r_\theta
&=r-\psi_1\beta\frac{rr_\theta}{\chi}.
\end{aligned}
\label{sm:eq:rfm_laplace_system}
\end{equation}
We now eliminate $r_\theta$ and $\chi$. The third equation gives
\begin{equation}
r_\theta
=\frac{r}{1+\psi_1\beta r/\chi},
\qquad
r-r_\theta=\psi_1\beta\frac{rr_\theta}{\chi}.
\label{sm:eq:rtheta_laplace}
\end{equation}
Using the second relation in the first line of
Eq.~\eqref{sm:eq:rfm_laplace_system},
$zr=1-[(1-\beta)r+\beta r_\theta]/\chi=1-(\chi-1)/(\alpha\chi)$, so that
\begin{equation}
\frac{1}{\chi}
=\epsilon+\alpha zr .
\label{sm:eq:inverse_chi}
\end{equation}
Substituting Eq.~\eqref{sm:eq:inverse_chi} into Eq.~\eqref{sm:eq:rtheta_laplace}
gives $r_\theta=r/[1+\psi_1\beta r(\epsilon+\alpha zr)]$, and the first line of
Eq.~\eqref{sm:eq:rfm_laplace_system},
$1-zr=[(1-\beta)r+\beta r_\theta]/\chi$, becomes
\begin{equation}
1-zr
=r(\epsilon+\alpha zr)
\left[
1-\beta+
\frac{\beta}{
1+\psi_1\beta r(\epsilon+\alpha zr)
}
\right].
\end{equation}
Multiplying by $1+\psi_1\beta r(\epsilon+\alpha zr)$ and writing
$X\equiv\alpha zr^2+\epsilon r$, we obtain the closed quartic equation
\begin{equation}
0=\psi_1\beta(1-\beta)X^2+(1-\psi_1\beta)X-1+zr\left(1+\psi_1\beta X\right),
\label{sm:eq:rfm_quartic_compact}
\end{equation}
which is Eq.~(102) of the main text. Expanding in powers of $r$,
\begin{equation}
c_4r^4+c_3r^3+c_2r^2+c_1r-1=0,
\label{sm:eq:rfm_quartic}
\end{equation}
with
\begin{equation}
\begin{aligned}
c_4={}&\psi_1\beta(1-\beta)\alpha^2z^2,
\qquad
c_3=\psi_1\beta\alpha z\left[z+2(1-\beta)\epsilon\right],
\\
c_2={}&\alpha z(1-\psi_1\beta)
+\psi_1\beta z\epsilon
+\psi_1\beta(1-\beta)\epsilon^2,
\qquad
c_1=z+\epsilon(1-\psi_1\beta).
\end{aligned}
\label{sm:eq:rfm_quartic_coefficients}
\end{equation}
In the limit $\psi_1\to0$, Eq.~\eqref{sm:eq:rfm_quartic} reduces to the ILRM
quadratic~\eqref{sm:eq:ilrm_quadratic}.

\subsubsection{Critical Behavior of the Response Functions}

We consider the joint limit $\epsilon\to0$ and $z\to0^+$, for a generic RFM
with $0<\beta<1$ and $\psi_1>0$.

\textit{ILRM.---} Equation~\eqref{sm:eq:ilrm_quadratic} can be written as
\begin{equation}
\alpha zr_{\mathrm L}^2+\epsilon r_{\mathrm L}
=1-zr_{\mathrm L}.
\label{sm:eq:ilrm_balance}
\end{equation}
At $\epsilon=0$, the positive solution diverges as $z\to0^+$, and the quadratic
term dominates since $\alpha zr^2/(zr)=\alpha r\to\infty$; hence
$\alpha zr_{\mathrm L}^2\sim1$ and $r_{\mathrm L}\sim(\alpha z)^{-1/2}$, a
square-root singularity. Away from the critical point, the term
$\epsilon r_{\mathrm L}$ competes with $\alpha zr_{\mathrm L}^2$, and the
crossover occurs when both are of order unity,
\begin{equation}
|\epsilon|r_{\mathrm L}=O(1),
\qquad
zr_{\mathrm L}^2=O(1),
\qquad\Longrightarrow\qquad
r_{\mathrm L}=O(|\epsilon|^{-1}),
\qquad
z=O(\epsilon^2).
\end{equation}
Then $zr_{\mathrm L}=O(|\epsilon|)$ is subleading on the right-hand side of
Eq.~\eqref{sm:eq:ilrm_balance}, and the leading crossover equation is
$\alpha zr_{\mathrm L}^2+\epsilon r_{\mathrm L}\simeq1$.

\textit{RFM at $\epsilon=0$.---} At $\alpha=1$, Eq.~\eqref{sm:eq:rfm_quartic}
reduces to
\begin{equation}
\psi_1\beta(1-\beta)z^2r^4
+\psi_1\beta z^2r^3
+(1-\psi_1\beta)zr^2
+zr-1=0.
\end{equation}
Suppose $r\sim z^{-\vartheta}$. The four response-dependent terms then scale as
$z^{2-4\vartheta}$, $z^{2-3\vartheta}$, $z^{1-2\vartheta}$, and $z^{1-\vartheta}$. For $0<\beta<1$ and
$\psi_1>0$, the quartic coefficient is positive. If $\vartheta>1/2$, the quartic term
diverges and cannot be balanced; if $\vartheta<1/2$, all response-dependent terms
vanish, leaving the constant $-1$. Therefore $r\sim z^{-1/2}$, with
$z^2r^4$ and $zr^2$ of order unity and $z^2r^3$, $zr$ of order $z^{1/2}$. The
leading equation at the critical point is
$\psi_1\beta(1-\beta)z^2r^4+(1-\psi_1\beta)zr^2-1\simeq0$.

\textit{RFM crossover.---} Away from the critical point, we assume
$z=O(|\epsilon|^a)$ and $r=O(|\epsilon|^b)$ with $a>0$ and $b<0$. The terms of
Eq.~\eqref{sm:eq:rfm_quartic} scale as
\begin{equation}
\begin{aligned}
&z^2r^4: |\epsilon|^{2a+4b},
\quad
\epsilon zr^3: |\epsilon|^{1+a+3b},
\quad
z^2r^3: |\epsilon|^{2a+3b},
\quad
zr^2: |\epsilon|^{a+2b},
\\
&\epsilon zr^2: |\epsilon|^{1+a+2b},
\quad
\epsilon^2r^2: |\epsilon|^{2+2b},
\quad
\epsilon r: |\epsilon|^{1+b},
\quad
zr: |\epsilon|^{a+b}.
\end{aligned}
\end{equation}
Since $b<0$, the terms $z^2r^3$, $\epsilon zr^2$, and $zr$ are always smaller
than $z^2r^4$, $zr^2$, and $zr^2$, respectively, and cannot determine the
leading balance. The exponents of the remaining terms,
$z^2r^4$, $\epsilon zr^3$, $zr^2$, $\epsilon^2r^2$, $\epsilon r$, are
$2v$, $u+v$, $v$, $2u$, $u$, with $u=1+b$ and $v=a+2b$. A nondegenerate crossover,
in which both the $\epsilon$-dependent and the $z$-dependent contributions
balance the constant term, requires $u=v=0$, i.e., $a=2$ and $b=-1$:
\begin{equation}
z=O(\epsilon^2),
\qquad
r=O(|\epsilon|^{-1}).
\end{equation}
Under this scaling, the five candidate terms are $O(1)$, whereas $z^2r^3$,
$\epsilon zr^2$, and $zr$ are $O(|\epsilon|)$. In the compact form
\eqref{sm:eq:rfm_quartic_compact}, this means $X=O(1)$ while the last term
$zr(1+\psi_1\beta X)$ is subleading, so that
\begin{equation}
0\simeq
\psi_1\beta(1-\beta)
\left(\alpha zr^2+\epsilon r\right)^2
+(1-\psi_1\beta)
\left(\alpha zr^2+\epsilon r\right)-1 .
\label{sm:eq:rfm_critical_quartic}
\end{equation}
The physical branch therefore satisfies
\begin{equation}
\alpha zr_{\mathrm R}^2+\epsilon r_{\mathrm R}\simeq g_{\mathrm R},
\qquad
 g_{\mathrm R}
=\frac{
2
}{
1-\psi_1\beta+
\sqrt{(1-\psi_1\beta)^2+
4\psi_1\beta(1-\beta)}
},
\label{sm:eq:gR}
\end{equation}
where $g_{\mathrm R}$ is the positive root of
$\psi_1\beta(1-\beta)g_{\mathrm R}^2+(1-\psi_1\beta)g_{\mathrm R}-1=0$.

\textit{Common critical response.---} The two models thus share the crossover
scales $z=O(\epsilon^2)$ and $r_M=O(|\epsilon|^{-1})$, and their leading response
equations take the common form
\begin{equation}
\alpha zr_M^2+\epsilon r_M\simeq g_M,
\qquad
 g_{\mathrm L}=1.
\end{equation}
Selecting the physical positive branch gives
\begin{equation}
r_M(z)\simeq
\frac{\sqrt{\epsilon^2+4\alpha g_Mz}-\epsilon}{2\alpha z},
\qquad
 r_{\mathrm R}(z,\epsilon)\simeq g_{\mathrm R}\,r_{\mathrm L}(g_{\mathrm R}z,\epsilon),
\label{sm:eq:critical_response}
\end{equation}
which holds in the joint critical limit with $z/\epsilon^2$ fixed. The
model-dependent factor $g_M$, the time metric factor of the main text, absorbs
all differences between the two models.

\subsubsection{Relevant and Irrelevant Perturbations}
\label{sm:relevant_conditions}

The ILRM and RFM share the same critical response scaling despite the additional
terms in the RFM response equation. In the spirit of the renormalization
group, we now classify additional terms by their scaling dimension. Consider a
generic additional term in the Laplace-space response equation,
\begin{equation}
\delta\mathcal P
=g_{mn\ell}\epsilon^\ell z^m r^n,
\end{equation}
where $m,n,\ell$ are nonnegative integers and $g_{mn\ell}$ approaches a finite,
nonzero constant in the critical limit. Under the crossover scales
$z=O(\epsilon^2)$ and $r=O(|\epsilon|^{-1})$, it scales as
$\delta\mathcal P=O(|\epsilon|^{d_{mn\ell}})$, with
\begin{equation}
d_{mn\ell}=\ell+2m-n .
\end{equation}
Since the leading critical response equation contains terms of order unity, the
sign of $d_{mn\ell}$ determines the relevance of the additional contribution:
\begin{equation}
\begin{array}{ll}
d_{mn\ell}>0: &\text{irrelevant},\\[3pt]
d_{mn\ell}=0: &\text{leading-order (marginal) contribution},\\[3pt]
d_{mn\ell}<0: &\text{relevant perturbation}.
\end{array}
\end{equation}
For $d_{mn\ell}>0$, the additional term vanishes in the joint critical limit and
does not affect the leading response equation.

For $d_{mn\ell}=0$, the additional term contributes at the same order as the
existing leading terms. To examine whether it changes the critical exponents,
we consider $\epsilon r+\alpha zr^2+g_{mn\ell}\epsilon^\ell z^mr^n=1$ with
$\ell+2m-n=0$, and introduce the rescaled variables
\begin{equation}
\bar z=\frac{z}{\epsilon^2},
\qquad
\bar r=|\epsilon|\,r,
\end{equation}
both of order unity in the joint critical limit. Substituting, and using
$\alpha\to1$, gives
\begin{equation}
\operatorname{sgn}(\epsilon)\bar r
+\bar z\bar r^2
+g_{mn\ell}
\operatorname{sgn}(\epsilon)^\ell \bar z^m\bar r^n=1 ,
\end{equation}
which contains no explicit dependence on $|\epsilon|$. Provided its physical
solution approaches a finite, nonzero branch $\bar r_\pm(\bar z)$,
\begin{equation}
r(z,\epsilon)\sim |\epsilon|^{-1}\,\bar r_\pm\!\left(\frac{z}{\epsilon^2}\right).
\end{equation}
Therefore, an additional term with $d_{mn\ell}=0$ can modify the leading scaling
function without changing the crossover exponents, as long as the limiting
physical branch is regular and nondegenerate. If, however, the additional term
cancels the dominant contribution responsible for the balance, previously
subleading terms may determine the crossover. For example, adding $-zr^2$ to
$\epsilon r+zr^2+zr=1$ gives $(\epsilon+z)r=1$, for which the crossover scale
changes from $z\sim\epsilon^2$ to $z\sim|\epsilon|$.

When $d_{mn\ell}<0$, the additional term diverges under the original critical
scaling. Unless it is canceled by other singular terms, the original dominant
balance is no longer self-consistent, and a new leading balance must be
identified. A relevant perturbation does not necessarily produce a different
critical exponent: it may instead shift the critical point, introduce another
crossover scale, or remove the critical singularity altogether. A change of
exponent requires a new dominant balance with a different relation between $z$
and $r$. For example, an additional term $gzr^3$ with $g>0$,
\begin{equation}
\epsilon r+\alpha zr^2+gzr^3\simeq1,
\end{equation}
scales as $gzr^3=O(|\epsilon|^{-1})$ and is therefore relevant. At $\epsilon=0$
the cubic term dominates as $r\to\infty$, giving $gzr^3\sim1$ and
$r\sim z^{-1/3}$, so the critical response exponent changes from $1/2$ to $1/3$.
If the off-critical term $\epsilon r$ is unchanged, the new crossover scales
follow from $|\epsilon|r=O(1)$ and $zr^3=O(1)$, giving $r=O(|\epsilon|^{-1})$ and
$z=O(|\epsilon|^3)$. A nonlinear output activation whose derivative vanishes
at the fitted solution could, in principle, generate such relevant terms;
establishing this requires a separate dynamical analysis and is left for future
work.

Therefore, the relevance of additional terms is determined by their scaling
relative to the original critical balance, rather than by the polynomial order
of the response alone. The preservation of the critical exponents in the ILRM
and RFM shows that additional leading-order contributions can modify
nonuniversal amplitudes without changing the underlying critical scaling.

\subsection{Critical Scaling of the Generalization Error}
\label{sm:rfm_generalization}

The generalization errors of the two models measure the same physical quantity,
the mean squared prediction error on an independent test sample,
$\varepsilon_g(t)=\mathbb E_{\mathbf x^0,y^0}\{[f(\mathbf x^0,t)-y^0]^2\}$. We
construct the two-time error kernels of the ILRM and the RFM in their natural
units, transform them to Laplace space, and compare their leading behavior near
the interpolation threshold.

\subsubsection{Time-Domain Error Kernels}
\label{sm:generalization_time_domain}

\textit{ILRM.---} The ILRM and its variables are defined in
Sec.~\ref{sm:small_psi}: $C_{\mathrm L}$ is the correlation of the deviations of the
student from the teacher, $\tau_{\mathrm L}^2$ is the label-noise variance, $v_0$ and
$v_{\mathrm T}$ are the variances of the initial student and of the teacher, and the
reduced variables, in the ILRM natural units $t^*=\gamma t/\alpha$ and
$\lambda^*=\alpha\lambda/\gamma$ with error unit $\tau_{\mathrm L}^2$, are those of
Eq.~\eqref{sm:eq:ilrm_reduced_vars}. Eliminating $C_{\mathrm L}^*$ and
$\Sigma_{\mathrm L}^*$ from Eq.~\eqref{sm:eq:ilrm_dmft}, the reduced test residual
covariance $\mathcal E_{\mathrm L}^*=C_{\mathrm L}^*+\mathbf 1\mathbf 1^\top$ obeys
\begin{equation}
\begin{aligned}
\mathcal E_{\mathrm L}^*(t_1^*,t_2^*)
={}&1+v_0^*R^*(t_1^*,0)R^*(t_2^*,0)
+v_{\mathrm T}^*
\left[
R^*(t_1^*,0)+\lambda^*\int_0^{t_1^*}du\,R^*(t_1^*,u)
\right]
\left[
R^*(t_2^*,0)+\lambda^*\int_0^{t_2^*}dv\,R^*(t_2^*,v)
\right]
\\
&+\alpha
\left[
R^*(\delta+\alpha R^*)^{-1}
\mathcal E_{\mathrm L}^*
(\delta+\alpha R^{*\top})^{-1}R^{*\top}
\right](t_1^*,t_2^*),
\end{aligned}
\label{sm:eq:ilrm_error_reduced}
\end{equation}
and $\varepsilon_{g,\mathrm L}(t)=\tau_{\mathrm L}^2\mathcal E_{\mathrm L}^*(t^*,t^*)$.

\textit{RFM.---} For the RFM, the reduced residual covariance
$\mathcal E_{\mathrm R}^*$ and the equations that determine it are those of
Sec.~\ref{sm:reduced_equations}, including the factor $P^*$ and the reduced noise
covariance $\Sigma^*$ of Eq.~\eqref{sm:eq:Sigma_star}. The generalization error is
$\varepsilon_{g,\mathrm R}(t)=\varepsilon_0\mathcal E_{\mathrm R}^*(t^*,t^*)$. Each
model is measured in its own natural units, $t_{\mathrm L}^*=\gamma t/\alpha$ and
$t_{\mathrm R}^*=\gamma\kappa t/\alpha$.

\subsubsection{Exact Error Kernels in Laplace Space}
\label{sm:critical_ge}

We use the double Laplace transform
\begin{equation}
\widetilde{\mathcal E}_M^*(s_1,s_2)
=\int_0^\infty dt_1^*\int_0^\infty dt_2^*\,
e^{-s_1t_1^*-s_2t_2^*}\,
\mathcal E_M^*(t_1^*,t_2^*),
\end{equation}
and write, as in Sec.~\ref{sm:response_scaling},
$z_i=s_i+\lambda^*$, $r_i=r_M(z_i)=\widetilde R_M^*(s_i)$, and, for the RFM,
$r_{\theta,i}=\widetilde R_\theta^*(s_i)$ and $\chi_i=\widetilde{\mathcal H}^*(s_i)$,
$i=1,2$.

\textit{ILRM.---} Applying the convolution theorem to
Eq.~\eqref{sm:eq:ilrm_error_reduced} gives
\begin{equation}
\widetilde{\mathcal E}_{\mathrm L}^*
=\frac{1}{s_1s_2}
+\left(v_0^*+v_{\mathrm T}^*\frac{z_1z_2}{s_1s_2}\right)r_1r_2
+\alpha\frac{r_1}{1+\alpha r_1}\frac{r_2}{1+\alpha r_2}\,
\widetilde{\mathcal E}_{\mathrm L}^*,
\end{equation}
so that
\begin{equation}
\widetilde{\mathcal E}_{\mathrm L}^*
=\frac{\mathcal N_{\mathrm L}}{\Lambda_{\mathrm L}},
\qquad
\mathcal N_{\mathrm L}
=\frac{1}{s_1s_2}
+\left(v_0^*+v_{\mathrm T}^*\frac{z_1z_2}{s_1s_2}\right)r_1r_2,
\qquad
\Lambda_{\mathrm L}
=\epsilon+\alpha(z_1r_1+z_2r_2)-\alpha z_1z_2r_1r_2 ,
\label{sm:eq:ilrm_error_laplace}
\end{equation}
[main text, Eqs.~(115) and (116)], where $\Lambda_{\mathrm L}=1-\alpha r_1r_2/[(1+\alpha r_1)(1+\alpha r_2)]$
has been simplified using $r_{\mathrm L}/(1+\alpha r_{\mathrm L})=1-zr_{\mathrm L}$.

\textit{RFM.---} The double Laplace transform of the reduced residual covariance
is
\begin{equation}
\widetilde{\mathcal E}_{\mathrm R}^*
=\beta\widetilde C_\theta^*
+(1-\beta)\widetilde C^*
-\frac{\widetilde m_1^*}{s_2}
-\frac{\widetilde m_2^*}{s_1}
+\frac{\Delta_y}{s_1s_2},
\qquad
\widetilde m_i^*=\frac{r_{\theta,i}}{s_i\chi_i},
\end{equation}
where the alignment follows from $m^*=R_\theta^*(\mathcal H^*)^{-1}\mathbf 1$. The
factor $P^*$ transforms into $1-\psi_1\beta r_\theta/\chi=r_\theta/r$ by
Eq.~\eqref{sm:eq:rtheta_laplace}. The projected-correlation equation then becomes
\begin{equation}
\widetilde C_\theta^*
=\frac{r_{\theta,1}r_{\theta,2}}{r_1r_2}\widetilde C^*
+\psi_1\alpha\beta
\frac{r_{\theta,1}r_{\theta,2}}{\chi_1\chi_2}\,
\widetilde{\mathcal E}_{\mathrm R}^*
+\psi_1\widetilde m_1^*\widetilde m_2^*,
\end{equation}
where we used $\widetilde\Omega^*=\widetilde{\mathcal E}_{\mathrm R}^*/(\chi_1\chi_2)$.
With
\begin{equation}
\Gamma_{12}=1-\beta+\beta\frac{r_{\theta,1}r_{\theta,2}}{r_1r_2},
\qquad
\Pi_{12}=\psi_1\beta^2\frac{r_{\theta,1}r_{\theta,2}}{\chi_1\chi_2},
\qquad
S_{12}=\frac{\Delta_y}{s_1s_2}
-\frac{\widetilde m_1^*}{s_2}
-\frac{\widetilde m_2^*}{s_1}
+\psi_1\beta\widetilde m_1^*\widetilde m_2^*,
\end{equation}
we obtain the first relation,
\begin{equation}
\left(1-\alpha\Pi_{12}\right)\widetilde{\mathcal E}_{\mathrm R}^*
=\Gamma_{12}\widetilde C^*+S_{12}.
\label{sm:eq:rfm_relation1}
\end{equation}
Next, we eliminate the readout correlation using
$C^*=C^*(0,0)R^*R^{*\top}+R^*\Sigma^*R^{*\top}$. The transform of the reduced noise
covariance, Eq.~\eqref{sm:eq:Sigma_star}, is
\begin{equation}
\widetilde\Sigma^*
=\frac{\alpha\Gamma_{12}}{\chi_1\chi_2}\,\widetilde{\mathcal E}_{\mathrm R}^*
+\frac{\Pi_{12}}{r_1r_2}\,\widetilde C^*
+\frac{\widetilde m_1^*\widetilde m_2^*}{r_1r_2},
\end{equation}
which gives the second relation,
\begin{equation}
(1-\Pi_{12})\widetilde C^*
=C^*(0,0)r_1r_2
+\frac{\alpha\Gamma_{12}r_1r_2}{\chi_1\chi_2}\widetilde{\mathcal E}_{\mathrm R}^*
+\widetilde m_1^*\widetilde m_2^* .
\label{sm:eq:rfm_relation2}
\end{equation}
Eliminating $\widetilde C^*$ from Eqs.~\eqref{sm:eq:rfm_relation1} and
\eqref{sm:eq:rfm_relation2} and dividing by $1-\Pi_{12}$ gives
\begin{equation}
\widetilde{\mathcal E}_{\mathrm R}^*
=\frac{\mathcal N_{\mathrm R}}{\Lambda_{\mathrm R}},
\qquad
\begin{aligned}
\mathcal N_{\mathrm R}
&=S_{12}
+\frac{\Gamma_{12}}{1-\Pi_{12}}
\left[C^*(0,0)r_1r_2+\widetilde m_1^*\widetilde m_2^*\right],
\\
\Lambda_{\mathrm R}
&=1-\alpha\Pi_{12}
-\frac{\alpha\Gamma_{12}^2r_1r_2}{(1-\Pi_{12})\chi_1\chi_2},
\end{aligned}
\label{sm:eq:rfm_error_exact}
\end{equation}
which is Eq.~(117) of the main text. By
Eq.~\eqref{sm:eq:inverse_chi}, the expression depends only on $r_i$ and the
reduced parameters.

\textit{Denominator.---} Using $r_\theta/r=1/(1+\psi_1\beta r/\chi)$, one finds
\begin{equation}
1-\Pi_{12}-\Gamma_{12}\frac{r_1}{\chi_1}
=1-\left[1-\beta+\beta\frac{r_{\theta,1}}{r_1}\right]\frac{r_1}{\chi_1}
=z_1r_1,
\label{sm:eq:key_identity}
\end{equation}
where the last equality is the first line of Eq.~\eqref{sm:eq:rfm_laplace_system}
in the form $1-zr=[(1-\beta)r+\beta r_\theta]/\chi$; the same holds with
$1\leftrightarrow2$. Hence
$(1-\Pi_{12})^2-\Gamma_{12}^2r_1r_2/(\chi_1\chi_2)
=(1-\Pi_{12})(z_1r_1+z_2r_2)-z_1z_2r_1r_2$, and with
$1-\alpha\Pi_{12}=\epsilon+\alpha(1-\Pi_{12})$,
\begin{equation}
\Lambda_{\mathrm R}
=\epsilon+\alpha(z_1r_1+z_2r_2)
-\frac{\alpha z_1z_2r_1r_2}{1-\Pi_{12}} ,
\label{sm:eq:LambdaR}
\end{equation}
[main text, Eq.~(119)], which has the same form as $\Lambda_{\mathrm L}$, up to the factor
$(1-\Pi_{12})^{-1}$ in the last term.

\subsubsection{Critical Limit}

We consider the joint critical limit of Sec.~\ref{sm:response_scaling},
\begin{equation}
\epsilon\to0,
\qquad
s_i,\lambda^*=O(\epsilon^2),
\qquad
r_i=O(|\epsilon|^{-1}),
\qquad
z_ir_i=O(|\epsilon|),
\label{sm:eq:critical_limit}
\end{equation}
with $s_i/\epsilon^2$ fixed and positive.

\textit{ILRM.---} The last term of $\Lambda_{\mathrm L}$ is $O(\epsilon^2)$, so
$\Lambda_{\mathrm L}\simeq\epsilon+\alpha(z_1r_1+z_2r_2)$. In the numerator,
the label-noise term $1/(s_1s_2)=O(\epsilon^{-4})$ dominates the initial-weight and
teacher terms, which are $O(\epsilon^{-2})$, so $\mathcal N_{\mathrm L}\simeq1/(s_1s_2)$.

\textit{RFM.---} By Eqs.~\eqref{sm:eq:inverse_chi} and \eqref{sm:eq:gR},
$r_i/\chi_i=\epsilon r_i+\alpha z_ir_i^2\to g_{\mathrm R}$, and the building blocks
approach finite limits,
\begin{equation}
\frac{r_{\theta,i}}{r_i}\to\frac{1}{1+\psi_1\beta g_{\mathrm R}},
\qquad
s_i\widetilde m_i^*\to\frac{g_{\mathrm R}}{1+\psi_1\beta g_{\mathrm R}},
\qquad
1-\Pi_{12}\to g_{\mathrm R}\left[1-\beta+\frac{\beta}{(1+\psi_1\beta g_{\mathrm R})^2}\right]>0,
\qquad
\frac{\Gamma_{12}}{1-\Pi_{12}}\to\frac{1}{g_{\mathrm R}},
\label{sm:eq:rfm_limits}
\end{equation}
where the third limit uses the equation for $g_{\mathrm R}$ below
Eq.~\eqref{sm:eq:gR}. Since $1-\Pi_{12}$ remains finite, the last term of
Eq.~\eqref{sm:eq:LambdaR} is $O(\epsilon^2)$, and both denominators reduce to
\begin{equation}
\Lambda_M\simeq\epsilon+\alpha(z_1r_1+z_2r_2).
\end{equation}
In the RFM numerator, the initial-correlation term $C^*(0,0)r_1r_2$ is
$O(\epsilon^{-2})$, while the remaining terms are $O(\epsilon^{-4})$. Using
Eq.~\eqref{sm:eq:rfm_limits},
\begin{equation}
s_1s_2\mathcal N_{\mathrm R}
\to\Delta_y-\frac{2g_{\mathrm R}}{1+\psi_1\beta g_{\mathrm R}}
+\frac{\psi_1\beta g_{\mathrm R}^2+g_{\mathrm R}}{(1+\psi_1\beta g_{\mathrm R})^2}
=\Delta_y-\frac{g_{\mathrm R}}{1+\psi_1\beta g_{\mathrm R}}
\equiv D_{\mathrm R}^*,
\label{sm:eq:DR}
\end{equation}
the error amplitude. With $\Delta_y=\sigma_y^2/(\psi_1\beta F_1^2)$,
\begin{equation}
D_{\mathrm R}^*
=\frac{1}{\psi_1\beta F_1^2}
\left[\tau^2+F_\star^2+\frac{F_1^2}{1+\psi_1\beta g_{\mathrm R}}\right]>0 ,
\end{equation}
so the leading numerator never vanishes. Both numerators thus take the form
$\mathcal N_M\simeq D_M^*/(s_1s_2)$, with $D_{\mathrm L}^*=1$.

\textit{Common critical kernel.---} Combining the leading numerators and
denominators, and substituting the critical response of
Eq.~\eqref{sm:eq:critical_response},
$\alpha z_ir_i=(\sqrt{\epsilon^2+4\alpha g_Mz_i}-\epsilon)/2$, gives
\begin{equation}
\widetilde{\mathcal E}_M^*(s_1,s_2)
\simeq
\frac{2D_M^*}{
s_1s_2\left[\sqrt{\epsilon^2+4\alpha g_Mz_1}
+\sqrt{\epsilon^2+4\alpha g_Mz_2}\right]},
\label{sm:eq:common_kernel}
\end{equation}
which is Eq.~(124) of the main text. The two models differ
only through the time metric factor $g_M$ and the error amplitude $D_M^*$. At
$\epsilon=\lambda^*=0$, it reduces to
$\widetilde{\mathcal E}_M^*\simeq D_M^*/[s_1s_2\sqrt{\alpha g_M}(\sqrt{s_1}+\sqrt{s_2})]$.

\subsection{Universal Scaling Function and Critical Exponents}
\label{sm:similarity_function}

This section supplements Secs.~VI.C and VI.D of the main text. We keep
$\alpha$ explicit in the nonsingular prefactors, which the main text sets to
$\alpha=1$, and give the steps the main text omits.

\subsubsection{Reduction to the Universal Kernel}

We start from the common critical kernel, Eq.~\eqref{sm:eq:common_kernel}, with
$z_i=s_i+\lambda^*$, in the joint limit of Eq.~\eqref{sm:eq:critical_limit}. We
define the reduced crossover time and the rescaled variables
\begin{equation}
t_{\mathrm c,M}^*=\frac{4\alpha g_M}{\epsilon^2+4\alpha g_M\lambda^*},
\qquad
\bar s_i=t_{\mathrm c,M}^*s_i,
\qquad
u_i=\frac{t_i^*}{t_{\mathrm c,M}^*},
\label{sm:eq:tc_star}
\end{equation}
which reduce to Eqs.~(126) and (147) of the main text at $\alpha=1$. Since
$\epsilon^2+4\alpha g_Mz_i=(\epsilon^2+4\alpha g_M\lambda^*)(1+\bar s_i)$,
\begin{equation}
\widetilde{\mathcal E}_M^*(s_1,s_2)
\simeq
\frac{D_M^*}{\sqrt{\epsilon^2+4\alpha g_M\lambda^*}}\,
(t_{\mathrm c,M}^*)^2\,
\widetilde{\mathcal F}(\bar s_1,\bar s_2),
\qquad
\widetilde{\mathcal F}(\bar s_1,\bar s_2)
=\frac{2}{\bar s_1\bar s_2\left[\sqrt{1+\bar s_1}+\sqrt{1+\bar s_2}\right]}.
\end{equation}
The factor $(t_{\mathrm c,M}^*)^2$ is absorbed by the change of variables in the
inverse transform, so that
\begin{equation}
\mathcal E_M^*(t_1^*,t_2^*)
\simeq
\frac{D_M^*}{\sqrt{\epsilon^2+4\alpha g_M\lambda^*}}\,
\mathcal F\!\left(\frac{t_1^*}{t_{\mathrm c,M}^*},\frac{t_2^*}{t_{\mathrm c,M}^*}\right),
\label{sm:eq:scaling_form}
\end{equation}
where $\mathcal F(u_1,u_2)$ is the inverse double Laplace transform of
$\widetilde{\mathcal F}$. The model enters only through $D_M^*$ and $g_M$, with
$D_{\mathrm L}^*=1$, $g_{\mathrm L}=1$ and $D_{\mathrm R}^*$, $g_{\mathrm R}$
from Eqs.~\eqref{sm:eq:DR} and \eqref{sm:eq:gR}.

\subsubsection{Inverse Transform}

\textit{Laplace identity.---} For a function of $w=u_1+u_2$, the double
Laplace transform reduces to a single integral,
\begin{equation}
\int_0^\infty\!\!du_1\int_0^\infty\!\!du_2\,
e^{-\bar s_1u_1-\bar s_2u_2}f(u_1+u_2)
=\int_0^\infty dw\,f(w)\,
\frac{e^{-\bar s_2w}-e^{-\bar s_1w}}{\bar s_1-\bar s_2}.
\end{equation}
For $f(w)=e^{-w}w^{-3/2}/\sqrt\pi$, we use
$\int_0^\infty dw\,w^{-3/2}(e^{-bw}-e^{-aw})=2\sqrt\pi(\sqrt a-\sqrt b)$ with
$a=1+\bar s_1$ and $b=1+\bar s_2$, which gives
\begin{equation}
\int_0^\infty\!\!du_1\int_0^\infty\!\!du_2\,
e^{-\bar s_1u_1-\bar s_2u_2}\,
\frac{e^{-(u_1+u_2)}}{\sqrt\pi(u_1+u_2)^{3/2}}
=\frac{2(\sqrt a-\sqrt b)}{a-b}
=\frac{2}{\sqrt{1+\bar s_1}+\sqrt{1+\bar s_2}},
\end{equation}
which is Eq.~(130) of the main text. Division by $\bar s_1\bar s_2$ corresponds
to integration over both times, so
\begin{equation}
\mathcal F(u_1,u_2)
=\frac{1}{\sqrt\pi}\int_0^{u_1}\!dv_1\int_0^{u_2}\!dv_2\,
\frac{e^{-(v_1+v_2)}}{(v_1+v_2)^{3/2}} .
\end{equation}

\textit{Equal-time function.---} At $u_1=u_2=u$, we change variables to
$v=v_1+v_2$. The length of the line $v_1+v_2=v$ inside the square
$[0,u]^2$ is $v$ for $v<u$ and $2u-v$ for $u<v<2u$, so
\begin{equation}
\mathcal F(u)
=\frac{1}{\sqrt\pi}\int_0^u dv\,\frac{e^{-v}}{\sqrt v}
+\frac{1}{\sqrt\pi}\int_u^{2u}dv\,\frac{(2u-v)e^{-v}}{v^{3/2}} .
\end{equation}
The first integral is $\sqrt\pi\,\mathrm{erf}(\sqrt u)$. For the second, we use
$\int_u^{2u}dv\,e^{-v}v^{-1/2}=\sqrt\pi\,[\mathrm{erf}(\sqrt{2u})-\mathrm{erf}(\sqrt u)]$
and, integrating by parts,
\begin{equation}
\int_u^{2u}dv\,\frac{e^{-v}}{v^{3/2}}
=\frac{2e^{-u}}{\sqrt u}-\frac{2e^{-2u}}{\sqrt{2u}}
-2\sqrt\pi\left[\mathrm{erf}(\sqrt{2u})-\mathrm{erf}(\sqrt u)\right].
\end{equation}
Collecting terms gives
\begin{equation}
\mathcal F(u)
=\frac{4\sqrt u\,e^{-u}-2\sqrt{2u}\,e^{-2u}}{\sqrt\pi}
+2(1+2u)\,\mathrm{erf}(\sqrt u)
-(1+4u)\,\mathrm{erf}(\sqrt{2u}),
\end{equation}
which is Eq.~(135) of the main text.

\textit{Limiting behavior.---} For $u\to0$, $e^{-(v_1+v_2)}\to1$, and rescaling
$v_i=ux_i$ gives
\begin{equation}
\mathcal F(u)\simeq\sqrt{\frac{u}{\pi}}
\int_0^1\!dx\int_0^1\!dy\,(x+y)^{-3/2}
=\frac{4(2-\sqrt2)}{\sqrt\pi}\sqrt u ,
\end{equation}
where the inner integral is $2[x^{-1/2}-(1+x)^{-1/2}]$. For $u\to\infty$, the
integration region becomes the whole quadrant, and
$\mathcal F(\infty)=\pi^{-1/2}\int_0^\infty dw\,w\,e^{-w}w^{-3/2}=1$. These are the
limits in Eq.~(136) of the main text. The critical exponents $p=1$, $q=2$, and
$\omega=1/2$ and the regularization crossover follow from these limits and
Eq.~\eqref{sm:eq:scaling_form}, as described in Secs.~VI.C and VI.D of the main
text.

\subsubsection{Physical Time and Physical Regularization}

We restore physical units with $t^*=t/t_0$, $\lambda^*=\lambda t_0$, and the
error unit $e_M$, where $t_0=\alpha/(\gamma\kappa_M)$, $e_{\mathrm L}=\tau_{\mathrm L}^2$,
$e_{\mathrm R}=\varepsilon_0$, $\kappa_{\mathrm L}=1$, and $\kappa_{\mathrm R}=\kappa$.
Equation~\eqref{sm:eq:scaling_form} at equal times becomes
\begin{equation}
\varepsilon_{g,M}(t)
\simeq
\frac{e_MD_M^*}{\sqrt{\epsilon^2+4\alpha^2g_M\lambda/(\gamma\kappa_M)}}\,
\mathcal F\!\left(\frac{t}{t_{\mathrm c,M}}\right),
\qquad
\frac{1}{t_{\mathrm c,M}}
=\frac{\gamma\kappa_M\epsilon^2}{4\alpha^2g_M}+\lambda .
\label{sm:eq:physical_scaling}
\end{equation}
For the ILRM and RFM separately,
\begin{equation}
\begin{aligned}
\varepsilon_{g,\mathrm L}(t)
&\simeq
\frac{\tau_{\mathrm L}^2}{\sqrt{\epsilon^2+4\alpha^2\lambda/\gamma}}\,
\mathcal F\!\left(\frac{\gamma\epsilon^2}{4\alpha^2}t+\lambda t\right),
\\
\varepsilon_{g,\mathrm R}(t)
&\simeq
\frac{\varepsilon_0D_{\mathrm R}^*}{\sqrt{\epsilon^2+4\alpha^2g_{\mathrm R}\lambda/(\gamma\kappa)}}\,
\mathcal F\!\left(\frac{\gamma\kappa\epsilon^2}{4\alpha^2g_{\mathrm R}}t+\lambda t\right).
\end{aligned}
\end{equation}
At $\lambda=0$ and $\alpha=1$ in the prefactors, these reduce to Eq.~(154) of the
main text. The physical regularization adds the same rate $\lambda$ to the
crossover rate of both models; at $\epsilon=0$, $t_{\mathrm c,\mathrm L}=t_{\mathrm c,\mathrm R}=\lambda^{-1}$.

\section{Numerical Methods}
\label{sm:numerics}

\subsection{Numerical Solution of the DMFT Equations}

We solve the DMFT equations of Sec.~\ref{sm:dmft} on a uniform time grid
$t_i=i\,\Delta t$ with $\Delta t=\eta$, the SGD learning rate, so that each grid
step corresponds to one SGD update. For Fig.~2 of the main text, $\eta=0.1$ and
the grid has $200$ steps, up to $t=20$. Every two-time kernel ($R$, $R_\theta$,
$C$, $C_\theta$, $\Sigma$, $\mathcal H^{-1}$) is stored as a dense matrix on this
grid, with the measure $\Delta t$ absorbed into the matrix elements, so that time
convolutions become matrix products. Causal kernels are strictly lower
triangular. The It\^o convention, $R(t,t)=0$ and $R(t^+,t)=1$, is imposed by
setting $R(t_{i+1},t_i)=1$. The causal inverse $\mathcal H^{-1}$ is obtained by
direct inversion of the lower-triangular matrix representing $\mathcal H$.

The equations are solved in the order of their triangular structure (Sec.~III
of the main text):
\begin{enumerate}
\item The response $R$ is advanced with an explicit Euler step in $t_1$. At each
pass, $R_\theta$ is obtained from Eq.~\eqref{sm:eq:Rtheta} by an inner fixed-point
iteration, with $\mathcal H^{-1}$ recomputed at each step.
\item The alignment $m$ follows directly from $R_\theta$ and $\mathcal H^{-1}$,
Eq.~\eqref{sm:eq:m_dmft}.
\item The correlation $C$ is advanced with an explicit Euler step, with the
boundary condition $C(t,0)=C(0,0)R(t,0)$, and then symmetrized; $C_\theta$,
$\mathcal E$, $\Omega$, and $\Sigma$ are updated by an inner fixed-point iteration.
\end{enumerate}
Each sector is iterated over the whole trajectory until the summed squared change
between successive iterations falls below $10^{-10}$. The initial values $C(0,0)$,
$C_\theta(0,0)$, and $m(0)$ are taken from the corresponding finite-size
realization. The reduced equations of Sec.~\ref{sm:reduced_equations} are solved
in the same way, with $\Delta t^*=\Delta t/t_0$ and $\lambda^*=\lambda t_0$.

The activation enters only through $\mu_1$ and $\mu_\star$. For
$\sigma=\tanh$, Gauss--Hermite quadrature with $200$ nodes gives
$\mu_1=0.6057$, $\mu_\star^2=0.0274$, and $\kappa=0.3943$. In the simulations,
these coefficients are estimated by Monte Carlo averages over $2\times10^5$
standard Gaussian samples.

\subsection{Finite-Size Simulations}

The simulations implement Eq.~\eqref{sm:eq:sgd} directly. At each update, the
sampling indicators $\gamma^\mu(t)$ are drawn independently for all $n$ training
samples from a Bernoulli distribution with mean $\gamma$, and the readout weights
are updated as $\mathbf a\leftarrow\mathbf a+\eta\,\dot{\mathbf a}$, with
$\dot{\mathbf a}$ the right-hand side of Eq.~\eqref{sm:eq:sgd}. The physical time is $t=\eta\times(\text{number of
updates})$. The initial weights are $a_k(0)\sim\mathcal N(0,1)$, except where the
initial variance is rescaled to match a target $C^*(0,0)$ (Fig.~3 of the main
text). The inputs and feature directions are
$\mathbf x,\boldsymbol\theta_k\sim\mathcal N(0,I_d)$; the linear teacher
$\boldsymbol\beta_\star$ is Gaussian, normalized to $\|\boldsymbol\beta_\star\|^2=dF_1^2$;
the nonlinear residual is $F_\star\mathbf x^\top\mathbf V_{\mathrm{NL}}\mathbf x/d$,
with $\mathbf V_{\mathrm{NL}}$ the traceless part of $(\mathbf Z+\mathbf Z^\top)/2$
for a matrix $\mathbf Z$ of independent standard Gaussian entries; and the label
noise is $\mathcal N(0,\tau^2)$. The generalization error is measured on $10^4$
independent test samples, and the training error on the full training set. All
random quantities are redrawn for each realization. For the Gaussian covariate
model of Fig.~3, the features are replaced according to Eq.~(69) of the main text
and trained with full-batch gradient descent ($\gamma=1$). The simulations of
Fig.~4 were run in single precision on GPUs.

\subsection{Analysis of the Critical Simulations}

For Fig.~4 of the main text, each run with $\alpha\neq1$ is stopped when
the relative change between the mean errors over two consecutive windows of
length $2\times10^4$ falls below $2\times10^{-4}$ at two consecutive checks,
with $10^5\le t\le2.5\times10^6$. The stationary error $\varepsilon_g(\infty)$ of
a run is the mean over its final two windows, and that of a given $\alpha$ is the
mean over its $20$ runs. Runs at $\alpha=1$ are continued to $t=10^6$.

\textit{Divergence exponent and critical point.---} For each trial exponent
$p$ on a grid of $401$ values in $[0.6,1.4]$, a least-squares line is fitted to
$\varepsilon_g(\infty)^{-1/p}$ versus $\alpha$ on each side of the transition,
over $0.955\le\alpha\le0.98$ and $1.02\le\alpha\le1.045$. The $\alpha$-intercepts
give $\alpha_c^-$ and $\alpha_c^+$. The estimate $p_{\mathrm{best}}$ is the value
at which $\alpha_c^+-\alpha_c^-$ changes sign, found by linear interpolation, and
$\alpha_c^{\mathrm{fit}}$ is the common intercept there.

\textit{Growth exponent and amplitude.---} At $\alpha=1$, for each trial
$\omega$ on a grid of $201$ values in $[0.4,0.6]$, the run-averaged error is
fitted to $c_0+c_1t^\omega$ by weighted least squares, with weights
$1/\varepsilon_g$, on $150$ logarithmically spaced times with $t\ge10^3$. The
estimate $\omega_{\mathrm{best}}$ minimizes the root-mean-square relative
residual. The critical growth coefficient $B$ is obtained from a least-squares
fit of $\varepsilon_g(t)=B\sqrt t$ over $10^4\le t\le10^6$.

\textit{Metric factors.---} The stationary amplitudes $D_\pm$ are obtained on
each branch from a least-squares fit through the origin of
$1/\varepsilon_g(\infty)$ versus $|\alpha-1|$, over the fitting windows above,
as $D_\pm=1/|\text{slope}|$. The time metric factors then follow from
Eq.~(164) of the main text, $g_\pm=4(2-\sqrt2)^2D_\pm^2\gamma\kappa/(\pi B^2)$,
with $\kappa$ from Gauss--Hermite quadrature.

\textit{Uncertainties.---} Confidence intervals are obtained by bootstrap
resampling of the independent runs at each $\alpha$, with $5000$ resamples for
$p$, $\alpha_c$, $D_\pm$, $B$, and $g_\pm$, and $1000$ resamples for $\omega$. We
report the median together with the $68\%$ interval between the $16$th and $84$th
percentiles.

\end{document}